\documentclass[11pt,letterpaper]{article}
\usepackage[margin=1in]{geometry}
\usepackage[T1]{fontenc}
\usepackage{lmodern}
\usepackage{amsmath,amssymb,amsthm,mathtools}
\usepackage{microtype}
\usepackage{booktabs,array,tabularx}
\usepackage{enumitem}
\usepackage{xcolor}
\usepackage[numbers,sort&compress]{natbib}
\usepackage[hyphens]{url}
\usepackage[colorlinks=true,breaklinks=true,linkcolor=blue!45!black,citecolor=blue!45!black,urlcolor=blue!45!black]{hyperref}
\hypersetup{
  pdftitle={Deterministic Primality Testing in Nearly Cubic Time under GRH},
  pdfauthor={Chaoyang Qin, Xiaoming Sun},
  pdfsubject={Computational Number Theory; Theoretical Computer Science}
}

\setlist{itemsep=2.5pt,topsep=4pt}
\allowdisplaybreaks[2]

\newtheorem{theorem}{Theorem}[section]
\newtheorem{lemma}[theorem]{Lemma}
\newtheorem{corollary}[theorem]{Corollary}
\newtheorem{proposition}[theorem]{Proposition}
\theoremstyle{definition}
\newtheorem{definition}[theorem]{Definition}
\theoremstyle{remark}
\newtheorem{remark}[theorem]{Remark}

\newcounter{algorithm}
\newenvironment{algbox}[2]{%
  \refstepcounter{algorithm}%
  \begin{table}[!htbp]
  \centering
  \small
  \begin{minipage}{\textwidth}
  \hrule height 0.8pt \vspace{3pt}
  \noindent\textbf{Algorithm~\thealgorithm:} #1\label{#2}\par
  \vspace{2pt}\hrule height 0.4pt \vspace{4pt}
}{%
  \vspace{2pt}\hrule height 0.8pt
  \end{minipage}
  \end{table}
}

\DeclareMathOperator{\Nm}{Nm}
\DeclareMathOperator{\Tr}{Tr}
\DeclareMathOperator{\Li}{Li}
\DeclareMathOperator{\adj}{adj}
\DeclareMathOperator{\diag}{diag}
\DeclareMathOperator{\spec}{spec}
\DeclareMathOperator{\covol}{covol}
\DeclareMathOperator{\ord}{ord}
\DeclareMathOperator{\Gal}{Gal}
\DeclareMathOperator{\GL}{GL}
\DeclareMathOperator{\Mat}{Mat}

\newcommand{\Z}{\mathbb{Z}}
\newcommand{\Q}{\mathbb{Q}}
\newcommand{\F}{\mathbb{F}}
\newcommand{\R}{\mathbb{R}}
\newcommand{\C}{\mathbb{C}}
\newcommand{\calL}{\mathcal{L}}
\newcommand{\calM}{\mathcal{M}}
\newcommand{\calO}{\mathcal{O}}
\newcommand{\calR}{\mathcal{R}}
\newcommand{\calS}{\mathcal{S}}
\newcommand{\calT}{\mathcal{T}}
\newcommand{\fraka}{\mathfrak{a}}
\newcommand{\frakb}{\mathfrak{b}}
\newcommand{\frakB}{\mathfrak{B}}
\newcommand{\frakc}{\mathfrak{c}}
\newcommand{\frakC}{\mathfrak{C}}
\newcommand{\frakD}{\mathfrak{D}}
\newcommand{\frakI}{\mathfrak{I}}
\newcommand{\frakJ}{\mathfrak{J}}
\newcommand{\frakl}{\mathfrak{l}}
\newcommand{\frakp}{\mathfrak{p}}
\newcommand{\frakP}{\mathfrak{P}}
\newcommand{\frakq}{\mathfrak{q}}
\newcommand{\frakW}{\mathfrak{W}}
\newcommand{\softO}{\widetilde{O}}
\newcommand{\Trnorm}[1]{\|#1\|_{\mathrm{Tr}}}
\newcommand{\kcol}{\kappa_{\mathrm{col}}}
\newcommand{\OLR}{\mathcal{O}_{\mathrm{LR}}}
\newcommand{\wmm}{\omega_{\mathrm{MM}}}
\newcommand{\kNS}{k_{\mathrm{NS}}}
\newcommand{\ind}{\mathbf{1}}
\newcommand{\bvec}{\mathbf{1}}
\newcommand{\PRIME}{\texttt{PRIME}}
\newcommand{\COMPOSITE}{\texttt{COMPOSITE}}

\newcolumntype{Y}{>{\raggedright\arraybackslash}X}

\title{Deterministic Primality Testing in Nearly Cubic Time under GRH}
\author{%
Chaoyang Qin\textsuperscript{1,2}\quad
Xiaoming Sun\textsuperscript{1,2}\\[6pt]
\small \textsuperscript{1}State Key Lab of Processors, Institute of Computing Technology,\\
\small Chinese Academy of Sciences, Beijing 100190, China\\[3pt]
\small \textsuperscript{2}School of Computer Science and Technology,\\
\small University of Chinese Academy of Sciences, Beijing 100049, China
}
\date{}

\begin{document}
\maketitle
\vspace{-2em}

\begin{abstract}
Under the generalized Riemann hypothesis for Dirichlet $L$-functions (GRH), Miller's primality test determines whether an $L$-bit integer is prime in $\softO(L^4)$ deterministic bit operations, a bound that has stood as the best known for decades. In this note, we present a deterministic primality test assuming only GRH, running in $O(L^3 e^{O(\sqrt{\ln L\,\ln\ln L})})$ bit operations, which is $o(L^{3+\varepsilon})$ for all fixed $\varepsilon > 0$. Furthermore, when combined with the lattice-reduction algorithm from the recent preprint of Zhou, Wang, and Wang, our framework improves the bound further to $\softO(L^3)$. Both algorithms combine a short Miller test with Frobenius tests in cyclic CM fields.
\end{abstract}

\section{Introduction}
\label{sec:intro}

Half a century ago, Miller~\cite{Miller1976} proved that under the generalized Riemann hypothesis for Dirichlet $L$-functions (GRH), primality can be decided deterministically by checking $O(L^2)$ witnesses, yielding a worst-case bit complexity of $\softO(L^4)$ for an $L$-bit input $N \ge 2$ with quasi-linear integer arithmetic~\cite{vonZurGathenGerhard2013,HarveyVanDerHoeven2021}. Bach~\cite{Bach1990} subsequently made this witness bound explicit, showing that $2(\ln N)^2$ witnesses suffice.

Since then, unconditional deterministic and randomized primality tests have advanced considerably (Table~\ref{tab:comparison} and Section~\ref{sec:related}). Nevertheless, under GRH, the deterministic worst-case complexity bound has, to our knowledge, remained $\softO(L^4)$.

In this paper, we replace the sequence of $O(L^2)$ Miller witnesses with a short Miller prefix followed by Frobenius tests over cyclic CM fields. This reduces the deterministic complexity under GRH to nearly cubic time.

\subsection{Main Results}
\label{sec:results}

We work in the deterministic bit-cost RAM model, where all preprocessing, sieving, memory access, and arithmetic bit operations are charged. We use  $\softO(\cdot)$ to suppress factors polylogarithmic in $L$ (see Section~\ref{sec:notation}). For a positive integer $m$, write $b(m) = \lfloor\log_2 m\rfloor + 1$ for its binary length, and set $L = b(N)$ for the input $N \ge 2$. Here and below, \emph{GRH} stands for the generalized Riemann hypothesis for all Dirichlet $L$-functions, including the Riemann zeta function.\footnote{On November~20, 2026, Alp\"oge released a Lean~4 formalization of the Riemann hypothesis and Dirichlet GRH~\cite{Alpoge2026}; independent kernel verification of the Riemann hypothesis was announced jointly by the Lean FRO and the Mathlib Initiative on November~21, 2026~\cite{LeanFROMathlib2026}, with independent verification records covering Dirichlet GRH as well~\cite{Alpoge2026}. Because peer-reviewed mathematical exposition is still pending---and to keep a uniform comparison with prior conditional results such as Miller's test---we state GRH explicitly as a hypothesis throughout.}

\begin{theorem}[Near-cubic primality testing under GRH]
\label{thm:near-cubic}
Assuming GRH, there exists a uniform deterministic algorithm deciding whether any $L$-bit integer $N \ge 2$ is prime in worst-case bit complexity
\[
 L^3 \exp\!\left(O\!\left(\sqrt{\ln L\,\ln\ln L}\right)\right).
\]
In particular, the algorithm runs in $o(L^{3+\varepsilon})$ bit operations for every fixed $\varepsilon > 0$.
\end{theorem}

\noindent Beyond GRH, the construction relies only on classical matrix multiplication and the Neumaier--Stehl\'e algorithm~\cite{NeumaierStehle2016} with the power-of-two parameterization proved in Appendix~\ref{app:ns}.

The subpolynomial factor $\exp\bigl(O(\sqrt{\ln L\,\ln\ln L})\bigr)$ in Theorem~\ref{thm:near-cubic} comes from the overhead of classical explicit-basis lattice reduction. To isolate the lattice-reduction primitive needed to reach strict $\softO(L^3)$ time, we introduce the following interface. For a nonsingular matrix $B \in \R^{n\times n}$, define its \emph{column condition number} by
\[
 \kcol(B) \coloneqq \inf_{D} \kappa_2(BD),
\]
where $D$ ranges over diagonal matrices with positive diagonal entries and $\kappa_2(\cdot) = \sigma_{\max}(\cdot)/\sigma_{\min}(\cdot)$ is the spectral condition number. Let $\calL(B) \coloneqq \{Bu : u \in \Z^n\}$ denote the lattice generated by the columns of $B$, and let $\lambda_i(\calL(B))$ ($1 \le i \le n$) be its $i$-th successive minimum, namely the smallest radius $r > 0$ such that $\calL(B)$ contains $i$ linearly independent vectors of Euclidean norm at most $r$.

\begin{definition}[Exact lattice-reduction oracle $\OLR$]
\label{def:olr}
Fix constants $c_{\mathrm{LR}}, C_{\mathrm{out}} > 0$. For a given input-height constant $C_{\mathrm{in}} > 0$, we call a deterministic oracle $\OLR$ an \emph{exact lattice-reduction oracle} (with parameters $c_{\mathrm{LR}}, C_{\mathrm{out}}, C_{\mathrm{in}}$) if it satisfies the following: given any nonsingular integer matrix $B \in \Z^{n\times n}$ whose entry bit lengths and $\log_2 \kcol(B)$ are both at most $C_{\mathrm{in}} n\log_2(2n)$, $\OLR$ runs in $O\bigl(n^4 \operatorname{polylog}(2n)\bigr)$ deterministic bit operations (with implied constants depending at most on $C_{\mathrm{in}}$) and outputs a unimodular matrix $U \in \GL_n(\Z)$ such that the reduced basis matrix $C \coloneqq BU$ has unique QR factorization $C = QR$---with $Q \in \R^{n\times n}$ orthogonal and $R \in \R^{n\times n}$ upper triangular with positive diagonal entries $r_i \coloneqq R_{ii} > 0$---satisfying, for all $1 \le i \le n$ and $1 \le i < j \le n$,
\begin{equation}
\label{eq:olr-contract}
 r_i \le 2^{c_{\mathrm{LR}} n}\lambda_i(\calL(B)),
 \qquad
 \frac{r_i}{r_j} \le 2^{c_{\mathrm{LR}} n},
 \qquad
 \log_2 \kcol(C) \le C_{\mathrm{out}} n\log_2(2n).
\end{equation}
Here $c_{\mathrm{LR}}$ and $C_{\mathrm{out}}$ do not depend on $B$, $n$, or $C_{\mathrm{in}}$.
\end{definition}

\begin{theorem}[Soft-cubic primality testing via $\OLR$]
\label{thm:soft-cubic}

Assuming GRH, given upper bounds for $c_{\mathrm{LR}}$ and $C_{\mathrm{out}}$ as in Definition~\ref{def:olr}, there exists an explicitly computable constant $C_{\mathrm{in}} > 0$ depending only on those bounds, such that, given access to an oracle $\OLR$ supporting $C_{\mathrm{in}}$, a uniform deterministic algorithm decides whether an arbitrary $L$-bit integer $N \ge 2$ is prime in worst-case bit complexity $\softO(L^3)$.
\end{theorem}
\noindent The constant $C_{\mathrm{in}}$ is made explicit in Remark~\ref{rem:constants}. The lattice-reduction algorithm of a recent preprint by Zhou, Wang, and Wang~\cite{ZhouWangWang2026}, combined with any normwise-stable subcubic matrix multiplication algorithm ($\wmm < 3$; such as, Strassen's algorithm~\cite{Strassen1969,DemmelDumitriuHoltzKleinberg2007}), realizes $\OLR$ for every fixed $C_{\mathrm{in}} > 0$ (see Appendix~\ref{app:zww}).

\begin{corollary}[Instantiation via \cite{ZhouWangWang2026}]
\label{cor:zww}
Assuming GRH and suppose that Theorems~2, 6, and~7 of Zhou, Wang, and Wang~\cite{ZhouWangWang2026} hold as claimed, then primality of every $L$-bit integer $N \ge 2$ can be decided deterministically in worst-case bit complexity $\softO(L^3)$.
\end{corollary}

\begin{table}[t]
\centering
\small
\caption{Bit complexity of major primality tests for $L$-bit inputs $N$, including preprocessing. ZPP entries give the supremum of expected runtime over all $L$-bit inputs; coRP entries give the worst-case time for one-sided bounded error; deterministic entries give worst-case time.}
\label{tab:comparison}
\begin{tabularx}{\textwidth}{@{}Yllc@{}}
\toprule
Algorithm & Model & Hypotheses / Dependencies & Bit complexity \\
\midrule
Solovay--Strassen~\cite{SolovayStrassen1977}; Rabin~\cite{Rabin1980} & Randomized (coRP) & Unconditional & $\softO(L^2)$ \\
Adleman--Huang~\cite{AdlemanHuang1992} & Randomized (ZPP) & Unconditional & $L^{O(1)}$ \\
Bernstein~\cite{Bernstein2007} + Rabin~\cite{Rabin1980} & Randomized (ZPP) & Unconditional & $L^{4+o(1)}$ \\
Adleman--Pomerance--Rumely~\cite{AdlemanPomeranceRumely1983}; Cohen--Lenstra~\cite{CohenLenstra1984} & Deterministic & Unconditional & $L^{O(\log\log L)}$ \\
Agrawal--Kayal--Saxena~\cite{AgrawalKayalSaxena2004,Fouvry1985} & Deterministic & Unconditional & $\softO(L^{7.5})$ \\
Lenstra--Pomerance~\cite{LenstraPomerance2019} & Deterministic & Unconditional & $\softO(L^6)$ \\
Miller~\cite{Miller1976} & Deterministic & GRH & $\softO(L^4)$ \\
\midrule
\textbf{This work (Theorem~\ref{thm:near-cubic})} & \textbf{Deterministic} & \textbf{GRH} & $L^3\exp\bigl(O(\sqrt{\ln L\ln\ln L})\bigr)$ \\
\textbf{This work (Theorem~\ref{thm:soft-cubic})} & \textbf{Deterministic} & \textbf{GRH + $\OLR$} & $\softO(L^3)$ \\
\textbf{This work (Corollary~\ref{cor:zww})} & \textbf{Deterministic} & \textbf{GRH + \cite{ZhouWangWang2026}} & $\softO(L^3)$ \\
\bottomrule
\end{tabularx}
\end{table}

Table~\ref{tab:comparison} compares our bounds with those of earlier deterministic and randomized primality tests. Both algorithms are uniform and decide primality for every integer $N \ge 2$. All implied constants arising from our constructions, including the trial-division threshold $L_0$, are effective (explicitly computable in principle from the stated parameters); we make no attempt to optimize these constants in the present version.

\subsection{Proof Idea at a Glance}
\label{sec:glance}

The reduction from $\softO(L^4)$ to nearly cubic time rests on the parameter balance summarized in Table~\ref{tab:params}.

\begin{table}[t]
\centering
\small
\caption{Parameter balance at the matching layer ($u = \lceil\log_2 L\rceil$). Shown are the benchmark scales of Theorem~\ref{thm:soft-cubic} ($\kappa_0 = \lfloor\sqrt{L}/u^5\rfloor$); Theorem~\ref{thm:near-cubic} trims $\kappa_0$ to $L^{1/2-\xi}$ with $\xi = \Theta(\sqrt{\ln\ln L/\ln L})$, preserving the same contradiction.}
\label{tab:params}
\begin{tabularx}{\textwidth}{@{}llY@{}}
\toprule
Quantity & Scale at matching layer & Role in the argument \\
\midrule
Miller prefix cap & $\lfloor 16(L/\kappa_0)^2\rfloor = \softO(L)$ & Forces $\omega(N) < \kappa_0$ and $\ln V \ge (\ln N)/\kappa_0 \gg \sqrt{L}$ \\
Split-prime interval & $[X/2, X]$, $X = Lu^{12}$ & Supplies $P_0 = \Theta(X/(d\ln X))$ split primes; $mP_0 = \Theta(Lu^{11})$ \\
Matching degree & $d = 2m$, $m = \Theta((1+\rho)u^4)$ & Balances $m\ln V = \Theta(Lu^4)$ while $d \le 4\sqrt{L}/u$ \\
Multiset weight & $t_{\mathrm{ms}} = \lfloor m\ln V / (2\ln X)\rfloor = \Theta(Lu^3)$ & Satisfies collision bound $2^d\ell^{m-1} X^{2t_{\mathrm{ms}}} < V^d$ \\
Passing-group bounds ($\ln|H_V^-|$) & Lower: $\Omega(Lu^3\ln u)$;\; Upper: $O(Lu^2)$ & Multiset entropy exceeds 2D Minkowski capacity \\
\bottomrule
\end{tabularx}
\end{table}

First, screen out even inputs and perfect powers, then run strong Miller tests before sieving out prime divisors up to $X = Lu^{12}$ (where $u = b(L - 1) = \lceil\log_2 L\rceil$). Suppose an odd, non-perfect-power composite $N$ has $\omega(N) \ge \kappa_0$ distinct prime factors. Then its two smallest prime factors satisfy $p_1 p_2 \le N^{2/\kappa_0}$, and Bach's bound supplies a strong Miller witness of size $O((L/\kappa_0)^2)$. Testing all bases $2 \le a \le \min\bigl(N - 1,\, \lfloor 16(L/\kappa_0)^2\rfloor\bigr)$ takes $\softO(L^3)$ time for $\kappa_0 \approx \sqrt{L}/u^5$ and forces every surviving composite to have $\omega(N) < \kappa_0$. Writing $V = q^{\nu_q} \parallel N$ for its largest prime-power divisor and $R = N/V > 1$, the ratio $\rho \coloneqq \ln R / \ln V$ obeys $1 + \rho = (\ln N)/\ln V \le \omega(N) < \kappa_0$.

Next, double $m = 1, 2, 4, \dots$ up to $\Theta(\kappa_0 u^4)$, setting $d = 2m$. At each level, Bach--Sorenson finds either a factor of $N$ or a prime conductor $\ell \equiv d + 1 \pmod{2d}$ with $(N/\ell) = -1$ and $\ell = O(d^2 L^2)$. This defines a cyclic CM field $K \subset \Q(\zeta_\ell)$ of degree $d$, ring of integers $A = \calO_K$, and Galois generator $\sigma = \sigma_N|_K$ whose $m$-th power is complex conjugation. For each completely split prime $p \in [X/2, X]$ ($p \ne \ell$), Stickelberger's factorization yields a norm-one unit $U_p \in A[1/p]^\times$ satisfying $(U_p) = (\frakp/\bar\frakp)^\theta$ for a nonzero Stickelberger element $\theta \in \calR = \Z[\sigma]/(\sigma^m + 1)$ (where $(\frakp/\bar\frakp)^\theta$ denotes the product of Galois conjugates of $\frakp/\bar\frakp$ weighted by the coefficients of $\theta$). We test the Frobenius congruence $(U_p^E)^N \equiv \sigma(U_p^E) \pmod{NA}$ for a suitable integer exponent $E$ divisible by $2\ell$. Because one test in $A/NA$ costs $\softO(dL^2)$ bit operations, testing all $P_0 = \softO(L/d)$ split primes fits within $\softO(L^3)$.

Now fix a surviving composite $N$. Because $1 + \rho < \kappa_0$, the doubling ladder visits the unique layer with $(1 + \rho)u^4 \le m < 2(1 + \rho)u^4$, where $m\ln V = \Theta(Lu^4)$. The passing norm-one subgroup $H_V^- = \{z \in (A/VA)^\times : z\bar z = 1,\ z^N = \sigma(z)\}$ is $\sigma$-stable, so each tested prime $p$ yields $m$ conjugate prime ideals $\sigma^j\frakp$ ($0 \le j < m$), creating an alphabet of $m P_0 = \Theta(Lu^{11})$ ideals. Form all weight-$t_{\mathrm{ms}}$ multisets over this alphabet with $t_{\mathrm{ms}} = \lfloor m\ln V/(2\ln X)\rfloor = \Theta(Lu^3)$, and pick an ideal class of $K$ containing the most multiset products, together with one reference product $\frakW_*$ in that class. Each multiset product $\frakW_i$ in the class satisfies $\frakW_i/\frakW_* = (x_i)$ for a generator $x_i \in K^\times$, giving a norm-one ratio $z_i = x_i/\bar x_i$. Because complex conjugation commutes with every embedding of a CM field, conjugation-invariant norms prevent collisions among the residues $z_i \bmod VA$ whenever $2^d\ell^{m-1} X^{2t_{\mathrm{ms}}} < V^d$. Mapping $z_i \mapsto (z_i^E)^\theta \bmod VA \in H_V^-$ loses only the class number $h_K$ and the kernel of $E\theta$ (a combined logarithmic loss of $O(L/u^2)$), forcing a lower bound of $\Omega(Lu^3\ln u)$ on $\ln |H_V^-|$. Conversely, modulo $q$ every element of $H_V^-$ is determined by one residue-field coordinate, and a two-dimensional Minkowski box bounds $\ln |H_V^-| = O(\sqrt{\rho m/\nu_q}\,\ln V) = O(Lu^2)$, a contradiction.

The algorithmic challenge is computing $z \bmod NA$ for $z \coloneqq U_p^E$ without expanding the rational coordinates of $U_p$ or $U_p^E$, whose heights can grow exponentially in $d$ and $E$. Both algorithms evaluate the principal polarized ideal $(U_p)^E = zA$ along a short-integer ideal chain, representing each polarized ideal $\frakD$ ($\frakD\bar\frakD = A$) as an integral ideal $\frakB = \frakD\bar a_{\frakD}$ via an embedding-balanced \emph{star element} $a_{\frakD} \in \frakD$ that is a local unit modulo an auxiliary modulus $Q_p$. Because $z \equiv 1 \pmod{Q_p A[1/p]}$ and multiplication by $z$ is a trace isometry, any short vector $x \in zA$ with $\Trnorm{x} < Q_p/2$ reveals $y = x/z \in A$ by coordinatewise centering modulo $Q_p$; exact division by $y$ then yields $z \bmod NA$. In Theorem~\ref{thm:near-cubic}, our power-of-two variant of Neumaier--Stehl\'e's recursive reduction~\cite{NeumaierStehle2016} (Appendix~\ref{app:ns}) costs $d^5 \exp\bigl(O(\sqrt{\ln L\,\ln\ln L})\bigr)$ bit operations per node, so at high degrees ($d^4 > L$) we shorten chains from $O(d)$ to $\exp\bigl(O(\sqrt{\ln L\,\ln\ln L})\bigr)$ steps via a shared smooth modulus and reduce the top degree slightly to $d \le 8 L^{1/2-\xi} u^4$. In Theorem~\ref{thm:soft-cubic}, product nodes are instead reduced by textbook LLL at low degrees ($d^4 \le L$) and by $\OLR$ in $O(d^4\operatorname{polylog}(2d))$ bit operations at high degrees ($d^4 > L$), across $\softO(L)$ nodes per layer, eliminating the subpolynomial factor.

\subsection{Related Work}
\label{sec:related}

Under GRH, subsequent analytic work by Lamzouri, Li, and Soundararajan~\cite{LamzouriLiSoundararajan2015} and Carneiro, Milinovich, Quesada-Herrera, and Ramos~\cite[Theorem~1]{CarneiroEtAl2025} sharpened the asymptotic constant for the least quadratic nonresidue modulo a prime (to $< 0.7615$), while leaving the $\softO(L^4)$ scaling of Miller's test unchanged. Unconditionally, Adleman, Pomerance, and Rumely~\cite{AdlemanPomeranceRumely1983} achieved deterministic time $L^{O(\log\log L)}$ using smooth exponents and Jacobi sums, with a simplified proof and streamlined computation by Cohen and Lenstra~\cite{CohenLenstra1984}. Later, Agrawal, Kayal, and Saxena~\cite{AgrawalKayalSaxena2004} proved $\mathrm{PRIMES} \in \mathrm{P}$ in $\softO(L^{10.5})$ and $\softO(L^{7.5})$ via Fouvry's density theorem~\cite{Fouvry1985}, and Lenstra and Pomerance~\cite{LenstraPomerance2019} reached $\softO(L^6)$ using Gaussian periods. In a recent preprint, Shunia~\cite{Shunia2026} analyzed a single binomial congruence with stated bounds $L^{32+o(1)}$ unconditionally and $L^{6+o(1)}$ under a common zero-free hypothesis for the Dedekind zeta functions of certain cyclotomic and Kummer extensions (where the Kummer extension can be nonabelian, so Dirichlet GRH alone does not discharge it).

For randomized primality testing, Solovay and Strassen~\cite{SolovayStrassen1977} and Rabin~\cite{Rabin1980} gave unconditional $\softO(L^2)$ coRP tests. For zero-error certification, Goldwasser and Kilian~\cite{GoldwasserKilian1999} introduced elliptic-curve primality proving (polynomial expected time for almost all primes unconditionally), Adleman and Huang~\cite{AdlemanHuang1992} placed $\mathrm{PRIMES}$ in $\mathrm{ZPP}$ unconditionally for all inputs via genus-$2$ curves, Atkin and Morain~\cite{AtkinMorain1993,Morain2007} developed fast practical ECPP, and Bernstein~\cite{Bernstein2007} gave an unconditional $L^{4+o(1)}$ Las Vegas primality prover.

Structurally, our counting contradiction follows the paradigm of Agrawal--Kayal--Saxena~\cite{AgrawalKayalSaxena2004} and Lenstra--Pomerance~\cite{LenstraPomerance2019}, where distinct products of tested elements obeying specified powering relations yield a subgroup lower bound that contradicts a capacity upper bound. Testing Frobenius congruences in Galois extension rings likewise descends from Lenstra's Galois-theoretic primality tests~\cite{Lenstra1985} and Grantham's Frobenius pseudoprime framework~\cite{Grantham2001}. While Bernstein~\cite[Theorem~3.2]{Bernstein2007} also employs a weighted two-dimensional Minkowski argument to find colliding powers in primality proving, and Lenstra and Silverberg~\cite[Theorems~1.3 and~1.5]{LenstraSilverberg2019} combine CM lattice powers with an auxiliary modulus for coset recovery, our argument introduces three distinctive features: complex conjugation in a degree-$2m$ cyclic CM field provides an $m$-fold conjugate alphabet of split primes, a two-dimensional Minkowski box bounds the local CM norm-one passing subgroup by $2 V^{2\sqrt{\rho m/\nu_q}}$, and balanced integral representations of polarized Stickelberger units recover the prescribed norm-one generator modulo $NA$ without computing unit groups or regulators.

Our algebraic tools combine Gaussian-period rings~\cite{LenstraPomerance2019,Washington1997}, Stickelberger's Gauss-sum factorization~\cite{Conrad1995,Washington1997}, and integer lattice reduction~\cite{LenstraLenstraLovasz1982,NeumaierStehle2016,ZhouWangWang2026} (echoing CM-lattice generator recovery~\cite{GentrySzydlo2002}). Our analytic bounds build on explicit prime-counting and Chebotarev estimates under GRH~\cite{Bach1990,BachSorenson1996,Davenport2000,GrenieMolteni2019}, taking the gathering of primes with $r - 1 \mid E$ in~\cite{AdlemanPomeranceRumely1983} as a precedent for our fixed-$m_0$ split-prime smooth modulus.

\subsection{Conventions and Organization}
\label{sec:notation}

Every complexity bound written with $\softO(\cdot)$ hides factors polylogarithmic in the input bit length $L$---specifically $(\log_2(2L))^{O(1)}$---even when auxiliary parameters such as $d$ or $H$ appear inside $\softO(\cdot)$; since all algorithmic layers satisfy $d, H = L^{O(1)}$, logarithmic RAM addressing over $\operatorname{poly}(L)$-bit workspaces is absorbed into $\softO(\cdot)$. Throughout, Fraktur letters denote ideals, boldface $\mathbf{1}$ denotes the all-ones column vector in $\R^d$, and $\mathbf{1}_E \in \{0,1\}$ denotes the indicator of a condition $E$.

\paragraph{Deterministic tie-breaking conventions.}
Whenever a procedure scans rows, columns, or integer candidates for a qualifying object, it selects the first qualifying index in fixed ascending order. Nearest-integer rounding $\operatorname{round}(x)$ breaks half-integer ties downward, except inside \texttt{Root} where~\cite[Section~2.1]{ZhouWangWang2026} rounds ties upward.

\paragraph{Organization.}
Section~\ref{sec:cm} sets up cyclic CM period arithmetic, Stickelberger descent, and bit-sliced leaves. Section~\ref{sec:analytic} proves the four GRH analytic lemmas. Section~\ref{sec:counting} proves the capacity bound, norm-collision bound, and matching-layer contradiction. Section~\ref{sec:shared} develops the shared polarized ideal-chain engine, balanced star selection, centered recovery, and Frobenius testing. Sections~\ref{sec:proof-near-cubic} and~\ref{sec:proof-soft-cubic} prove Theorems~\ref{thm:near-cubic} and~\ref{thm:soft-cubic}. Section~\ref{sec:conclusion} concludes with open problems and our AI disclosure. Appendix~\ref{app:ns} details the power-of-two adaptation of Neumaier--Stehl\'e reduction used in Theorem~\ref{thm:near-cubic}, Appendix~\ref{app:costs} gathers the uniform effective cutoff $L_0$ and bit-complexity accounting for both algorithms, and Appendix~\ref{app:zww} verifies Corollary~\ref{cor:zww}.

\section{Cyclic CM Fields, Stickelberger Descent, and Bit-Sliced Leaves}
\label{sec:cm}

This section sets up the cyclic CM fields, Gaussian-period arithmetic, Stickelberger descent, and bit-sliced leaves used by both algorithms. Table~\ref{tab:notation} lists the principal notation used across sections.

\begin{table}[!htbp]
\centering
\small
\caption{Summary of principal notation.}
\label{tab:notation}
\begin{tabularx}{\textwidth}{@{}lY@{}}
\toprule
Symbol & Meaning \\
\midrule
$N,\; L = b(N),\; u = b(L-1)$ & Input integer $N \ge 2$, bit length $L$, and log-length $u = \lceil\log_2 L\rceil$ \\
$\omega(N),\; \kappa_0,\; X = Lu^{12}$ & Number of distinct prime factors of $N$, Miller factor cap, and sieve cap \\
$V = q^{\nu_q} \parallel N,\; R = N/V,\; \rho$ & Largest prime-power divisor of $N$, cofactor $R$, and ratio $\rho = \ln R / \ln V$ \\
$d = 2m = 2^j,\; \ell,\; w = (\ell-1)/d$ & Power-of-two CM degree, conductor $\ell \equiv d+1\pmod{2d}$, and subgroup order \\
$K,\; A = \calO_K,\; \sigma,\; \eta_0,\dots,\eta_{d-1}$ & Cyclic CM field, ring of integers, Galois generator $\sigma_N|_K$, and period basis \\
$\calR,\; \theta \in \calR,\; N_{\mathrm{St}}$ & Quotient $\Z[\sigma]/(\sigma^m+1)$, Stickelberger element, and $|\Nm_{\calR/\Z}(\theta)|$ \\
$p,\; P_0,\; U_p$ & Split prime $p \in [X/2, X]$, split-prime count, and Stickelberger unit in $A[1/p]^\times$ \\
$t_{\mathrm{ms}},\; \mathcal{W}_{t_{\mathrm{ms}}},\; H_V^-$ & Multiset weight, set of weight-$t_{\mathrm{ms}}$ ideal products, and local passing subgroup (Section~\ref{sec:counting}) \\
$Q_p,\; E,\; h_{\mathrm{ch}}$ & Reconstruction modulus ($Q = \ell^t$ or $Q_p \mid Q_0$), test exponent, and chain depth \\
$\frakD;\; \frakB, \frakC, \frakI, \frakJ$ & Polarized fractional ideal ($\frakD\bar\frakD = A$) and scaled integral representatives $\frakD\bar a_{\frakD}$ \\
$a_{\frakD},\; M_{\frakD} \in \{1, p, M_*\}$ & Balanced star element and integer scale ($M_*$: reset scale; $M_{\mathrm{par}} = M_1 M_2$) \\
$\Mat(a),\; H = C_0(d\, b(d\ell) + b(X))$ & Period multiplication matrix of $a \in A$ and uniform ideal-arithmetic height bound \\
$D_{\mathrm{sh}}, B_{\mathrm{sh}}, k_{\mathrm{sh}}, Y_{\mathrm{sm}}, C_{\mathrm{sm}}$ & Shared-modulus auxiliary size, bit scale, prime-factor count of $s$, smoothness bound, and primorial (Lemma~\ref{lem:shared-modulus}) \\
$m_0, Y_{\mathrm{sh}}, Q_0, m_Q, R_{\mathrm{sh}}, F$ & Shared-modulus multiplier, cap, modulus, prime-factor count of $Q_0$, sieve bound, and $F = \sqrt{\ln L\,\ln\ln L}$ \\
\bottomrule
\end{tabularx}
\end{table}

Fix a power of two $d = 2m = 2^j \ge 2$ and an odd prime conductor $\ell$ satisfying
\begin{equation}
\label{eq:conductor-cond}
 \ell \equiv d + 1 \pmod{2d},
\end{equation}
so $w \coloneqq (\ell - 1)/d$ is odd. Let $H_\ell \subset \F_\ell^\times$ be the unique subgroup of order $w$, and define the cyclic subfield $K \coloneqq \Q(\zeta_\ell)^{H_\ell}$ with ring of integers $A \coloneqq \calO_K$. Since $w$ is odd, $-1 \notin H_\ell$, making $K$ a CM field of degree $d$. For any integer $N$ coprime to $\ell$ with $(N/\ell) = -1$, the coset $N H_\ell$ generates $\F_\ell^\times / H_\ell$. Let $\sigma = \sigma_N|_K$ be the resulting generator of $\Gal(K/\Q)$ (where $\sigma_a(\zeta_\ell) = \zeta_\ell^a$), so complex conjugation is $\bar x = \sigma^m(x)$.

\subsection{Integral Period Basis and Fast Arithmetic}
\label{sec:periods}

For $0 \le i < d$, let $C_i = N^i H_\ell \subset \F_\ell^\times$ and define the Gaussian periods $\eta_i \coloneqq \sum_{a \in C_i} \zeta_\ell^a \in A$. Taking $H_\ell$-invariants of the integral basis $\{\zeta_\ell^1, \dots, \zeta_\ell^{\ell-1}\}$ of $\Z[\zeta_\ell]$ shows that $A = \bigoplus_{i=0}^{d-1} \Z\eta_i$~\cite[Chapters~1--2]{Washington1997}. Here $\sigma(\eta_i) = \eta_{i+1 \bmod d}$, $\bar\eta_i = \eta_{i+m \bmod d}$, and $1_A = -\sum_{i=0}^{d-1} \eta_i$.

Define the Hermitian trace pairing $\langle x, y \rangle_{\mathrm{Tr}} \coloneqq \Tr_{K/\Q}(x\bar y) = \sum_{\tau : K \hookrightarrow \C} \tau(x)\overline{\tau(y)}$ and trace norm $\Trnorm{x} \coloneqq \langle x, x \rangle_{\mathrm{Tr}}^{1/2}$. In $\Q(\zeta_\ell)$, $\Tr(\zeta_\ell^a)$ equals $\ell - 1$ if $\ell \mid a$ and $-1$ otherwise. Expanding $\eta_i \bar\eta_j = \sum_{a \in C_i, b \in C_j} \zeta_\ell^{a-b}$ produces $w^2$ terms, of which $w\ind_{i=j}$ have exponent $0 \pmod{\ell}$. Dividing by $[\Q(\zeta_\ell):K] = w$ gives the trace Gram matrix
\begin{equation}
\label{eq:gram-A}
 G_A = \ell I_d - w \bvec\bvec^\top,
 \qquad
 \spec(G_A) = (1, \ell, \dots, \ell),
 \qquad
 |\Delta_K| = \det G_A = \ell^{d-1},
\end{equation}
where eigenvalue $1 = \ell - dw$ holds on $\bvec$ and eigenvalue $\ell$ holds on $\bvec^\perp$. Writing $[x] \in \Z^d$ for the period coordinate vector of $x \in A$ (extended linearly to $K$ and $K \otimes_\Q \R \cong \R^d$), we obtain
\begin{equation}
\label{eq:trace-bounds}
 \|[x]\|_2 \le \Trnorm{x} \le \sqrt{\ell}\,\|[x]\|_2,
 \qquad
 \Trnorm{xy} \le \Trnorm{x}\Trnorm{y},
 \qquad
 \covol_{\mathrm{Tr}}(A) = \ell^{(d-1)/2},
\end{equation}
together with $|\tau(\eta_i)| \le \Trnorm{\eta_i} = \sqrt{\ell - w} < \sqrt{\ell}$ and $|\tau(\eta_i)| \le w < \ell$.

\paragraph{Period multiplication.}
Labeling each $a \in \F_\ell^\times$ by its coset index $i \in \Z/d\Z$ (via $a^w \bmod \ell$) and scanning pairs $(a, 1-a)$ modulo $\ell$ determines the $O(d^2)$ period coordinates of $\eta_0\eta_s$ ($0 \le s < d$) in $\softO(\ell + d^2)$ bit operations; zero-sum terms ($s = m$) contribute $w\cdot 1_A = -w\sum_k \eta_k$. Multiplying $x = \sum_i x_i \eta_i$ and $y = \sum_j y_j \eta_j$ with $B$-bit integer coordinates reduces to $d$ cyclic convolutions of length $d$:
\[
 xy = \sum_{s=0}^{d-1} \sum_{i=0}^{d-1} (x_i y_{i+s})\, \sigma^i(\eta_0 \eta_s).
\]
For $B, \ell = L^{O(1)}$, using Kronecker packing~\cite{vonZurGathenGerhard2013}, one period multiplication costs $\softO(d^2(B + \ln\ell))$ bit operations. For any element $a \in A$, let $\Mat(a) \in \Z^{d\times d}$ denote its period multiplication matrix, defined by $\Mat(a)[x] = [ax]$ for all $x \in A$ (so its $j$-th column is $[a\eta_j]$ for $0 \le j < d$). Forming $\Mat(a)$ by summing $d$ scalar products per entry via shifted table rows costs $\softO(d^3(B + \ln\ell))$ bit operations.

\subsection{Splitting and Polarized Stickelberger Descent}
\label{sec:stickelberger}

For any prime $p \ne \ell$, the automorphism $\sigma_p$ reduces modulo $p$ to the Frobenius map $x \mapsto x^p$ on $\Z[\zeta_\ell]/p\Z[\zeta_\ell]$, which acts on cosets of $H_\ell$ by multiplication by $p H_\ell$. If $p H_\ell$ has order $f$ in $\F_\ell^\times / H_\ell$, then $A/pA \cong \F_{p^f}^{d/f}$. In particular, $p$ \emph{splits completely} in $K$ if and only if $p \bmod \ell \in H_\ell$, in which case $A/pA \cong \F_p^d$. At the conductor prime itself, $\ell A = \frakl^d$ for a unique prime ideal $\frakl$ with $A/\frakl \cong \F_\ell$; reducing $\zeta_\ell \equiv 1$ modulo the unique prime above $\frakl$ in $\Z[\zeta_\ell]$ and contracting to $A$ gives $\eta_i \equiv w \pmod{\frakl}$ for all $i$.

Let $\calR \coloneqq \Z[\sigma]/(\sigma^m + 1) \cong \Z[\zeta_d]$, and use exponential group-ring notation $x^{\sum n_j \sigma^j} = \prod_j \sigma^j(x)^{n_j}$.

\begin{theorem}[Polarized Stickelberger descent]
\label{thm:stickelberger}
For $0 \le j < d$, set
\[
 s_j \coloneqq \sum_{\substack{1 \le a < \ell \\ \sigma_a^{-1}|_K = \sigma^j}} \left\lfloor \frac{2a}{\ell} \right\rfloor,
 \qquad
 a_j \coloneqq s_j - s_{j+m} \quad (0 \le j < m),
 \qquad
 \theta \coloneqq \sum_{j=0}^{m-1} a_j \sigma^j \in \calR.
\]
Then:
\begin{enumerate}[label=(\roman*)]
 \item For every odd prime $p \ne \ell$ that splits completely in $K$ and every prime ideal $\frakp \subset A$ above $p$, there exists $U_p \in A[1/p]^\times$ satisfying
 \begin{equation}
 \label{eq:stickelberger}
  U_p \bar U_p = 1, \qquad (U_p) = (\frakp / \bar\frakp)^\theta.
 \end{equation}
 \item The norm $N_{\mathrm{St}} \coloneqq |\Nm_{\calR/\Z}(\theta)|$ is a positive integer with $\ln N_{\mathrm{St}} = O(d\ln\ell)$, and $\max_j |a_j| \le w < \ell$.
\end{enumerate}
\end{theorem}

\begin{proof}
(i) Pick a prime ideal $\frakP \subset \Z[\zeta_\ell]$ above $\frakp$. Its decomposition group $D_p = \langle\sigma_p\rangle$ lies in $H_\ell$ because $p$ splits completely in $K$. Set $f' = |D_p|$ and $q_0 = p^{f'} = |\Z[\zeta_\ell]/\frakP|$. Let $\chi : \F_{q_0}^\times \to \langle\zeta_\ell\rangle$ be the character of order $\ell$ with $\chi(x) \equiv x^{-(q_0-1)/\ell} \pmod{\frakP}$, and define the Gauss sum
\[
 G \coloneqq \sum_{x \in \F_{q_0}^\times} \chi(x)\,\zeta_p^{\Tr_{\F_{q_0}/\F_p}(x)} \in \Q(\zeta_\ell, \zeta_p).
\]
Extending $\sigma_a$ to fix $\zeta_p$, the automorphism $\zeta_p \mapsto \zeta_p^b$ ($b \in \F_p^\times$) scales $G$ by $\chi(b)^{-1}$ and $\sigma_2(G)$ by $\chi(b)^{-2}$. Hence $\beta \coloneqq G^2 / \sigma_2(G)$ lies in $\Q(\zeta_\ell)$, and $G\bar G = q_0$ puts $\beta \in \Z[\zeta_\ell][1/p]^\times$.

Fix $1 \le a < \ell$, extend the $\sigma_a^{-1}\frakP$-adic valuation $v_{\sigma_a^{-1}\frakP}$ to $\Q(\zeta_\ell, \zeta_p)$ normalized by $v(p) = 1$, and write $c_i \coloneqq [a p^i]_\ell \in \{1, \dots, \ell - 1\}$, so $c_0 = c_{f'} = a$. The digits $d_i \coloneqq (p c_i - c_{i+1})/\ell \in \{0, \dots, p-1\}$ satisfy $\sum_{i=0}^{f'-1} p^{f'-1-i} d_i = a(q_0 - 1)/\ell$, so Stickelberger's valuation formula~\cite{Conrad1995,Washington1997} gives
\[
 v_{\sigma_a^{-1}\frakP}(G) = \frac{1}{p-1}\sum_{i=0}^{f'-1} d_i = \frac{1}{\ell}\sum_{i=0}^{f'-1} c_i.
\]
For $\sigma_2(G)$, replacing $c_i$ by $[2c_i]_\ell$ and subtracting yields
\[
 v_{\sigma_a^{-1}\frakP}(\beta) = \sum_{i=0}^{f'-1} \frac{2c_i - [2c_i]_\ell}{\ell} = \sum_{i=0}^{f'-1} \left\lfloor \frac{2c_i}{\ell} \right\rfloor.
\]
Since $x \mapsto x^p$ permutes $\F_{q_0}^\times$ while preserving trace, $\sigma_p(G) = G$, so $\beta$ is fixed by $D_p$. Thus $\alpha \coloneqq \prod_{\tau \in H_\ell/D_p} \tau(\beta)$ belongs to $K^\times \cap A[1/p]^\times$, and its valuation at $\sigma^j\frakp$ sums $\lfloor 2a/\ell\rfloor$ over $\{a : \sigma_a^{-1}|_K = \sigma^j\}$, which equals $s_j$. Setting $U_p \coloneqq \alpha/\bar\alpha$ gives~\eqref{eq:stickelberger}.

(ii) Clearly $|a_j| \le \max(s_j, s_{j+m}) \le w$. The eigenvalues of multiplication by $\theta$ on $\calR \otimes_\Z \C$ are indexed by the $m$ odd characters $\psi$ of $\Gal(K/\Q)$, where $\psi(\sigma^{j+m}) = -\psi(\sigma^j)$ gives
\[
 \psi(\theta) = \sum_{j=0}^{m-1}(s_j - s_{j+m})\psi(\sigma^j)
 = \sum_{a=1}^{\ell-1}\left\lfloor\frac{2a}{\ell}\right\rfloor\bar\psi(a)
 = (2 - \psi(2)) B_{1,\bar\psi},
\]
with $B_{1,\bar\psi} = \ell^{-1}\sum_{a=1}^{\ell-1} a\bar\psi(a)$. Every nontrivial character modulo the prime $\ell$ is primitive, so $B_{1,\bar\psi} \ne 0$ by $L(1, \psi) \ne 0$~\cite[Chapter~4]{Washington1997}, while $|2 - \psi(2)| \ge 1$. Hence $N_{\mathrm{St}} = \prod_{\psi\text{ odd}} |\psi(\theta)|$ is a positive integer, and $|\psi(\theta)| \le \sum_{j<m} |a_j| \le mw < \ell$ gives $\ln N_{\mathrm{St}} \le m\ln\ell = O(d\ln\ell)$.
\end{proof}

The coefficients $a_j$ of $\theta$ are computed during the coset scan of Section~\ref{sec:periods} in $\softO(\ell)$ bit operations.

\subsection{Single-Branch Quadratic Tower and Bit-Sliced Leaves}
\label{sec:leaves}

To build the ideal $(U_p) = (\frakp/\bar\frakp)^\theta$ without factoring polynomials modulo $p$, we compute the idempotents of $A/p^2 A$ along a single tower of subfields of $K$ and slice the binary expansion of $\theta$.

\begin{lemma}[Single-branch quadratic tower and bit-sliced leaves]
\label{lem:leaves}
Assuming GRH, let $p \ne \ell$ be an odd prime with $p \le X$ that splits completely in $K$, where $\ell = L^{O(1)}$. In $\softO(d^3)$ bit operations, we can construct:
\begin{enumerate}[label=(\roman*)]
 \item the orthogonal primitive idempotents $e_0, \dots, e_{d-1} \in A/p^2 A$ with $\sigma(e_j) \equiv e_{j+1 \bmod d} \pmod{p^2 A}$, corresponding to the primes $\sigma^j\frakp$ above $p$;
 \item for each bit position $k \ge 0$ of the signed binary expansions $a_j = \sum_{k \ge 0} \epsilon_{j,k} 2^k$ ($\epsilon_{j,k} \in \{-1, 0, 1\}$), an integral $\Z$-basis of $p\frakD_k$ with $O(\log(2p))$-bit period coordinates and two-generator representation $(p^2, y_k)_A = p\frakD_k$ ($y_k / p^2 \in [0, 1)^d$) for the polarized leaf ideal
 \[
  \frakD_k = \prod_{j=0}^{m-1} (\sigma^j\frakp / \sigma^{j+m}\frakp)^{\epsilon_{j,k}}.
 \]
\end{enumerate}
Evaluating $(U_p) = \prod_{k \ge 0} \frakD_k^{2^k}$ by Horner's rule takes $O(\ln\ell)$ polarized ideal products.
\end{lemma}

\begin{proof}
Let $\Q = K_0 \subset K_1 \subset \cdots \subset K_s = K$ be the subfield tower with $[K_i : \Q] = 2^i$ ($d = 2^s$). Each $A_i = \calO_{K_i}$ has integral basis given by the $2^i$ orbit sums of $\eta_0, \dots, \eta_{d-1}$ under $\langle\sigma^{2^i}\rangle$, and satisfies $A_i/pA_i \cong \F_p^{2^i}$.

Start with $e^{(0)} = 1_A \bmod p$, and inductively maintain one primitive idempotent $e^{(i)} \in A_i/pA_i$. At step $i$, the relative Galois generator $\tau = \sigma^{2^{i-1}}$ fixes $e^{(i-1)}$ and swaps the two $\F_p$-factors above it. Because $a \mapsto e^{(i-1)}(a - \tau(a))$ maps onto the antisymmetric line $\{(v, -v) : v \in \F_p\}$, scanning the $2^i$ orbit sums finds an $a$ with $z \coloneqq e^{(i-1)}(a - \tau(a)) \not\equiv 0 \pmod{pA}$. Then $z^2 = \lambda e^{(i-1)}$ for a scalar $\lambda \in \F_p^\times$, read from any nonzero period coordinate of $e^{(i-1)}$.

To extract square roots in $\F_p^\times$, find a single quadratic nonresidue $n_0 \in \F_p^\times$ once for $p$ by testing Euler's criterion over $2 \le a \le \min(p-1, 2b(p)^2)$: when $2b(p)^2 < p$, we have $b(p) \ge 7$ and $2\ln^2(4p) \le 2b(p)^2$, so Bach's bound under GRH~\cite[Theorem~2]{Bach1990} guarantees a nonresidue within the tested cap. At each tower level $i$, deterministic Tonelli--Shanks with $n_0$ computes $x \in \F_p^\times$ with $x^2 \equiv \lambda \pmod p$ in $O(\log^2(2p))$ field multiplications~\cite{vonZurGathenGerhard2013}, and $e^{(i)} \coloneqq (e^{(i-1)} + x^{-1} z)/2 \bmod pA$ splits the factor. At $i = s$ we obtain a primitive idempotent $e^{(s)} \in A/pA$.

Lift any integral representative of $e^{(s)}$ via $e_0 \coloneqq 3(e^{(s)})^2 - 2(e^{(s)})^3 \bmod p^2 A$. Because $e_0^2 - e_0 = ((e^{(s)})^2 - e^{(s)})^2(4(e^{(s)})^2 - 4e^{(s)} - 3) \equiv 0 \pmod{p^2 A}$, $e_0$ is an idempotent modulo $p^2 A$. It is unique because any difference $\delta_e \in pA/p^2 A$ between two lifts satisfies $(2e^{(s)} - 1)\delta_e \equiv 0 \pmod{p^2 A}$, where $2e^{(s)} - 1$ is a unit. Shifting yields $e_j = \sigma^j(e_0) \bmod p^2 A$.

For each bit position $k$, set $v_j = \epsilon_{j,k}$ ($0 \le j < m$) and $v_{j+m} = -v_j$, so $p^2 A \subset p\frakD_k \subset A$. In $A/p^2 A \cong \prod_{j=0}^{d-1} (\Z/p^2\Z) e_j$, the image of $p\frakD_k$ in factor $j$ is generated by $p^{1+v_j} e_j$, so taking $y_k \coloneqq \sum_{j=0}^{d-1} p^{1+v_j} e_j \bmod p^2 A$ with coordinates in $[0, p^2)$ gives $p\frakD_k = (p^2, y_k)_A$. Row-by-row extended gcd elimination on $[\Mat(y_k) \bmod p^2 \mid p^2 I_d]$---using the remaining grid column of row $i$ as anchor and reducing trailing coordinates modulo $p^2$ via untouched columns of $p^2 I_d$ in rows $j > i$---produces a triangular $\Z$-basis of $p\frakD_k$ with pivots in $[1, p^2]$ and trailing entries in $[0, p^2)$.

Reducing the $O(d^2)$ period-table entries modulo $p^2$ once for $p$ costs $\softO(d^2)$. The single nonresidue search costs $\softO(1)$. The $s = \log_2 d$ tower levels cost $\softO(d^3)$ each, and the $O(\log\ell)$ leaf eliminations cost $\softO(d^3)$ each. Since $p, \ell = L^{O(1)}$ and $d \ge 2$, summing all terms yields $\softO(d^3)$.
\end{proof}

\section{Analytic Lemmas under Dirichlet GRH}
\label{sec:analytic}

We establish four GRH estimates. Lemmas~\ref{lem:prefix}--\ref{lem:split-count} serve both main theorems; Lemma~\ref{lem:shared-modulus} builds the shared smooth modulus for Theorem~\ref{thm:near-cubic}.

\begin{lemma}[Strong Miller prefix]
\label{lem:prefix}
Assuming GRH, let $N \ge 3$ be an odd, non-perfect-power composite of bit length $L = b(N)$, and let $\kappa_0 \ge 2$ satisfy $L/\kappa_0 \ge 3$. If $N$ passes the strong Miller test for all bases
\[
 2 \le a \le \min\!\bigl(N - 1,\ \lfloor 16(L/\kappa_0)^2 \rfloor\bigr),
\]
then $\omega(N) < \kappa_0$. Running this prefix costs $\softO\bigl((L/\kappa_0)^2 L^2\bigr)$ bit operations.
\end{lemma}

\begin{proof}
Write $N - 1 = 2^v t$ with $t$ odd. Every base $a$ passing the strong Miller test satisfies $\gcd(a, N) = 1$, and $v_2(\ord_p(a))$ takes the same value for all primes $p \mid N$. Suppose $\omega(N) \ge \kappa_0$, and let $p_1 < p_2 < \cdots < p_{\omega(N)}$ be the distinct prime factors of $N$. Then $p_1 p_2 \le N^{2/\omega(N)} < 2^{2L/\kappa_0}$.

In $\F_p^\times$, non-squares have $2$-adic order valuation $v_2(p-1)$, whereas squares have strictly smaller valuation. Define a quadratic character $\chi$ modulo $p_1 p_2$ by $\chi(a) = (a/p_1)(a/p_2)$ if $v_2(p_1 - 1) = v_2(p_2 - 1)$, and $\chi(a) = (a/p_j)$ for the index $j \in \{1, 2\}$ with larger $v_2(p_j - 1)$ otherwise. Any unit with $\chi(a) = -1$ has $v_2(\ord_{p_1}(a)) \ne v_2(\ord_{p_2}(a))$ and fails the strong Miller test; any nonunit modulo $p_1 p_2$ fails as well.

Under GRH, Bach's bound~\cite[Theorem~2]{Bach1990} applied to the index-$2$ subgroup $\ker\chi \subset (\Z/p_1 p_2 \Z)^\times$ supplies a failing integer $a \le 2\ln^2(4 p_1 p_2)$. Writing $x = L/\kappa_0 \ge 3$, we have $\ln(4 p_1 p_2) < 2\ln 2 + 2x\ln 2 \le \frac{8}{3} x$, so $2\ln^2(4 p_1 p_2) \le \frac{128}{9} x^2 < 16 x^2$. If the cap is $N - 1$, then $p_1 \le N - 1$ itself fails. Each base takes one modular exponentiation in $\softO(L^2)$ bit operations.
\end{proof}

\begin{lemma}[Conductor or factor]
\label{lem:conductor}
Assuming GRH, let $N \ge 3$ be an odd non-square integer, and let $d = 2m = 2^j \ge 2$. Set
\[
 Y_{\mathrm{cond}}(d, N) \coloneqq \bigl(8d\, b(8dN) + 5d + 5\bigr)^2.
\]
There exists a prime $\ell \le Y_{\mathrm{cond}}(d, N)$ with $\ell \equiv d + 1 \pmod{2d}$ such that either $\ell \mid N$ or $(N/\ell) = -1$. For $d \le L^{O(1)}$, sieving up to $Y_{\mathrm{cond}}(d, N)$ and testing divisibility and Legendre symbols finds either a prime divisor of $N$ or the smallest such conductor $\ell$ in $\softO(d^2 L^2)$ bit operations.
\end{lemma}

\begin{proof}
Write $N = s_{\mathrm{sq}}^2 D_{\mathrm{sf}}$ with $D_{\mathrm{sf}} > 1$ odd and squarefree. Because $\Q(\sqrt{D_{\mathrm{sf}}})$ ramifies at an odd prime whereas $\Q(\zeta_{2d})$ ramifies only at $2$, the abelian compositum $K_{\mathrm{ab}} = \Q(\zeta_{2d}, \sqrt{D_{\mathrm{sf}}})$ has degree $2d$ and Galois group $(\Z/2d\Z)^\times \times \{\pm 1\}$. Since $d$ is a power of two, $|\Delta_{\Q(\zeta_{2d})}| = d^d$ while $|\Delta_{\Q(\sqrt{D_{\mathrm{sf}}})}| \le 4N$, so $|\Delta_{K_{\mathrm{ab}}}| \le d^{2d}(4N)^d \le (8dN)^{2d}$.

Since $K_{\mathrm{ab}}/\Q$ is abelian, GRH supplies the hypothesis of Bach and Sorenson~\cite[Theorem~5.1]{BachSorenson1996}. Prescribing the Frobenius element $(d + 1 \bmod 2d, -1)$ yields an unramified prime $\ell \equiv d + 1 \pmod{2d}$ with $(D_{\mathrm{sf}}/\ell) = -1$ and
\[
 \ell \le \bigl(4\ln|\Delta_{K_{\mathrm{ab}}}| + 2.5[K_{\mathrm{ab}}:\Q] + 5\bigr)^2 \le \bigl(8d\ln(8dN) + 5d + 5\bigr)^2 \le Y_{\mathrm{cond}}(d, N).
\]
If $\ell \mid s_{\mathrm{sq}}$, then $\ell \mid N$; otherwise $\ell \nmid N$ and $(N/\ell) = (D_{\mathrm{sf}}/\ell) = -1$. Sieving up to $Y_{\mathrm{cond}}(d, N) = O(d^2 L^2)$, computing $N \bmod \ell$ in batch via a remainder tree~\cite{vonZurGathenGerhard2013}, and evaluating Legendre symbols takes $\softO(d^2 L^2)$ bit operations.
\end{proof}

\begin{lemma}[Count of completely split primes]
\label{lem:split-count}
Assuming GRH, let $K \subset \Q(\zeta_\ell)$ be the cyclic subfield of degree $d$ and prime conductor $\ell$, and let $X \ge 4$. The number $P_0$ of primes $p \in [X/2, X]$ ($p \ne \ell$) splitting completely in $K$ satisfies
\begin{equation}
\label{eq:split-count}
 P_0 = \frac{\Li(X) - \Li(X/2)}{d} + O\!\left(\sqrt{X}\ln^2(\ell X) + \ln\ell\right),
\end{equation}
with an effective absolute implied constant.
\end{lemma}

\begin{proof}
Let $\Lambda$ be the von Mangoldt function. For any primitive Dirichlet character $\chi^*$ of conductor $f \ge 1$ and half-integer $x \ge 2$, the local zero count~\cite[Chapters~15--16]{Davenport2000} on $[x, x+1]$ and $[-(x+1), -x]$ lets us delete small intervals around the ordinates $|\operatorname{Im}\varrho|$ in those ranges and choose a height $T_0 \in [x + 1/4, x + 3/4]$ staying at distance $\ge c/\ln(fx + 2)$ from $|\operatorname{Im}\varrho|$ for every nontrivial zero $\varrho$ of $L(s, \chi^*)$. Summing $|\varrho|^{-1}$ over unit vertical intervals gives $\sum_{|\operatorname{Im}\varrho| \le T_0} |\varrho|^{-1} = O(\ln^2(fT_0 + 2))$. Applying the truncated explicit formula~\cite[Chapters~17 and~19]{Davenport2000} under GRH ($\operatorname{Re}\varrho = 1/2$) gives
\begin{equation}
\label{eq:explicit-psi}
 \sum_{a \le x} \Lambda(a)\chi^*(a) = \ind_{f=1}\, x + O\!\left(\sqrt{x}\ln^2(fx + 2)\right)
\end{equation}
with an effective absolute constant. Averaging~\eqref{eq:explicit-psi} over the primitive characters inducing the $d$ characters modulo $\ell$ trivial on $H_\ell$---taking half-integer endpoints just below $\lceil X/2\rceil$ and just above $\lfloor X\rfloor$, removing powers of $\ell$ and higher prime powers $p^j$ ($j \ge 2$), and applying partial summation with weight $1/\ln t$---yields~\eqref{eq:split-count}.
\end{proof}

\begin{lemma}[Shared smooth reconstruction modulus]
\label{lem:shared-modulus}
Assuming GRH, let $N \ge 2^{15}$ with $L = b(N) \ge 16$, $u = b(L - 1)$, $X = Lu^{12}$, $v = b(2u - 1)$, $k_{\mathrm{sh}} = \lfloor\sqrt{\lfloor u/v\rfloor}\rfloor$, $\xi = 8/k_{\mathrm{sh}}$, $\delta_{\mathrm{sh}} = (2 + \xi)/k_{\mathrm{sh}}$, and $F = \sqrt{\ln L\,\ln\ln L}$. Suppose $d = 2m$ satisfies $d^4 > L$ and $d \le 8 L^{1/2-\xi} u^4$, with prime conductor $\ell \le Y_{\mathrm{cond}}(d, N)$. For $L$ above an effective absolute threshold (Lemma~\ref{lem:cutoff}), $\calS_{k_{\mathrm{sh}}}$ below is nonempty; define
\begin{gather*}
 D_{\mathrm{sh}} \coloneqq d + b(2\ell X - 1), \qquad
 B_{\mathrm{sh}} \coloneqq b(2\ell D_{\mathrm{sh}} - 1), \qquad
 Y_{\mathrm{sm}} \coloneqq \lfloor D_{\mathrm{sh}}^{\delta_{\mathrm{sh}}} \rfloor, \qquad
 Y_{\mathrm{sh}} \coloneqq \lceil D_{\mathrm{sh}}^{4+\xi}\rceil B_{\mathrm{sh}}^{10}, \\
 C_{\mathrm{sm}} \coloneqq \prod_{\substack{r \le Y_{\mathrm{sm}},\ r \ne \ell \\ r\text{ prime}}} r, \qquad
 \calS_{k_{\mathrm{sh}}} \coloneqq \{ s \mid C_{\mathrm{sm}} : \omega(s) = k_{\mathrm{sh}} \}, \qquad
 R_{\mathrm{sh}} \coloneqq 1 + Y_{\mathrm{sh}} \max\calS_{k_{\mathrm{sh}}}.
\end{gather*}
Then there is a deterministic procedure running in $\softO(D_{\mathrm{sh}}^{6+2\xi} B_{\mathrm{sh}}^{12})$ bit operations (excluding divisibility tests against $N$). It either finds a prime divisor $r \mid N$, or outputs $m_0 \in [1, Y_{\mathrm{sh}}]$, $E = 2\ell m_0 C_{\mathrm{sm}}$, and a squarefree integer $Q_0$ such that:
\begin{enumerate}[label=(\roman*)]
 \item $2^{d+2}\ell R_{\mathrm{sh}} < Q_0 \le 2^{d+2}\ell R_{\mathrm{sh}}^2$, and every prime $r \mid Q_0$ splits completely in $K$, satisfies $r - 1 \mid E$, and satisfies $r \nmid N$;
 \item $\ln E = O(Y_{\mathrm{sm}})$ with $\frac{1}{2} F \le \ln Y_{\mathrm{sm}} \le 2F$, and $Q_0$ has $m_Q = O(D_{\mathrm{sh}}/\ln D_{\mathrm{sh}})$ prime factors;
 \item for every prime $p \in [X/2, X]$, setting $Q_p \coloneqq Q_0/\gcd(Q_0, p)$ yields $Q_p > 2^{d+2}\ell$, $\ln Q_p = O(D_{\mathrm{sh}})$, and $p \nmid Q_p$.
\end{enumerate}
\end{lemma}

\begin{proof}
Since $u \le (\ln L)/\ln 2 + 1$ and $v \ge (\ln\ln L + \ln(2/\ln 2))/\ln 2$, we have $u/v \le (\ln L)/\ln\ln L$ for effectively large $L$, so $k_{\mathrm{sh}} \le \sqrt{(\ln L)/\ln\ln L}$ and $k_{\mathrm{sh}} \sim \sqrt{(\ln L)/\ln\ln L}$. Because $d^4 > L$ and $d \le 8 L^{1/2-\xi} u^4$, we have $D_{\mathrm{sh}} = \Theta(d)$ and $\frac{1}{4}\ln L \le \ln D_{\mathrm{sh}} \le (\frac{1}{2} + o(1))\ln L$. Thus
\[
 \xi\ln D_{\mathrm{sh}} \ge \frac{2\ln L}{k_{\mathrm{sh}}} \ge 2F,
 \qquad
 \delta_{\mathrm{sh}}\ln D_{\mathrm{sh}} = \frac{2}{k_{\mathrm{sh}}}\ln D_{\mathrm{sh}} + \frac{8}{k_{\mathrm{sh}}^2}\ln D_{\mathrm{sh}} \ge \frac{1}{2} F + 2\ln\ln L,
\]
while $\delta_{\mathrm{sh}}\ln D_{\mathrm{sh}} \le (1 + o(1)) F$. The floor in $Y_{\mathrm{sm}} = \lfloor D_{\mathrm{sh}}^{\delta_{\mathrm{sh}}} \rfloor$ reduces $\ln Y_{\mathrm{sm}}$ by $O(1/Y_{\mathrm{sm}})$, absorbed by $+2\ln\ln L$, giving $\frac{1}{2} F \le \ln Y_{\mathrm{sm}} \le 2F$.

Let $P_{\mathrm{sm}} = \pi(Y_{\mathrm{sm}}) - \ind_{\ell \le Y_{\mathrm{sm}}}$. For $Y_{\mathrm{sm}} \ge 64$, Chebyshev's bounds $Y_{\mathrm{sm}}/(4\ln Y_{\mathrm{sm}}) \le P_{\mathrm{sm}} \le 7Y_{\mathrm{sm}}/\ln Y_{\mathrm{sm}}$ and $(P_{\mathrm{sm}}/k_{\mathrm{sh}})^{k_{\mathrm{sh}}} \le \binom{P_{\mathrm{sm}}}{k_{\mathrm{sh}}} \le (e P_{\mathrm{sm}}/k_{\mathrm{sh}})^{k_{\mathrm{sh}}}$ (once $P_{\mathrm{sm}} \ge 2 k_{\mathrm{sh}}$) yield
\[
 \ln |\calS_{k_{\mathrm{sh}}}| = k_{\mathrm{sh}}\ln Y_{\mathrm{sm}} - k_{\mathrm{sh}}\ln(k_{\mathrm{sh}}\ln Y_{\mathrm{sm}}) + O(k_{\mathrm{sh}})
 = (2 + \xi)\ln D_{\mathrm{sh}} - (1 + o(1)) F.
\]
Because $\xi\ln D_{\mathrm{sh}} \ge 2F$ and $d \le D_{\mathrm{sh}}$, we obtain $|\calS_{k_{\mathrm{sh}}}|/(d D_{\mathrm{sh}}) \ge \exp(F/2)$ for effectively large $L$.

For each $s \in \calS_{k_{\mathrm{sh}}}$, we have $s \le Y_{\mathrm{sm}}^{k_{\mathrm{sh}}} \le D_{\mathrm{sh}}^{2+\xi}$ and $\gcd(s, \ell) = 1$. Averaging the products of all $\varphi(s)$ characters modulo $s$ with the $d$ characters modulo $\ell$ trivial on $H_\ell$ detects $r \equiv 1 \pmod s$ and complete splitting in $K$. Applying~\eqref{eq:explicit-psi} to the primitive character inducing each product modulo $s\ell$ (with the same half-integer endpoint shift, losing $O((k_{\mathrm{sh}}+1)\ln(s Y_{\mathrm{sh}})) = o(\sqrt{s Y_{\mathrm{sh}}})$ from bad primes) gives
\[
 \sum_{\substack{s Y_{\mathrm{sh}}/2 \le r \le s Y_{\mathrm{sh}} \\ r \equiv 1 \bmod s,\ r\text{ split}}} \ln r
 = \frac{s Y_{\mathrm{sh}}}{2d\varphi(s)} + O\!\left(\sqrt{s Y_{\mathrm{sh}}}\ln^2(\ell s^2 Y_{\mathrm{sh}})\right).
\]
Since $\ln(\ell s^2 Y_{\mathrm{sh}}) = O(B_{\mathrm{sh}})$ and $Y_{\mathrm{sh}} \ge D_{\mathrm{sh}}^{4+\xi} B_{\mathrm{sh}}^{10}$, the relative error is $O((d/D_{\mathrm{sh}}) B_{\mathrm{sh}}^{-3}) \le 1/2$ for effectively large $L$. Using $s/\varphi(s) \ge 1$ and $\lfloor\log_2 r\rfloor \ge \frac{1}{2}\ln r$, each $s$ contributes bit weight at least $Y_{\mathrm{sh}}/(8d)$.

Write each counted prime as $r = 1 + m_0 s$ ($1 \le m_0 \le Y_{\mathrm{sh}}$). For fixed $m_0$, distinct $s$ yield distinct primes $r$. Averaging over $m_0 \in [1, Y_{\mathrm{sh}}]$, some $m_0$ has group weight at least $|\calS_{k_{\mathrm{sh}}}|/(8d) \ge \frac{1}{8} D_{\mathrm{sh}} \exp(F/2) > b(2^{d+2}\ell R_{\mathrm{sh}})$.

To construct $Q_0$, sieve primes up to $R_{\mathrm{sh}} = O(D_{\mathrm{sh}}^{6+2\xi} B_{\mathrm{sh}}^{10})$ (inclusive of the endpoint $R_{\mathrm{sh}}$) and retain the completely split primes $r \ne \ell$ by testing $r^w \equiv 1 \pmod{\ell}$, compute $C_{\mathrm{sm}}$, and generate the at most $Y_{\mathrm{sh}}\max\calS_{k_{\mathrm{sh}}} = R_{\mathrm{sh}} - 1$ pairs $(m_0, s) \in [1, Y_{\mathrm{sh}}] \times \calS_{k_{\mathrm{sh}}}$. Sorting the resulting $(r, m_0)$ records ($r = 1 + m_0 s$), merging with the sorted split-prime list, and regrouping by $m_0$ runs in $\softO(D_{\mathrm{sh}}^{6+2\xi} B_{\mathrm{sh}}^{12})$ deterministic bit operations. Select the smallest $m_0$ whose weight exceeds $b(2^{d+2}\ell R_{\mathrm{sh}})$, collect its qualifying primes in ascending order until their product $Q_0$ first exceeds $2^{d+2}\ell R_{\mathrm{sh}}$, and then batch-test $N \bmod r$ on those selected primes via a remainder tree (returning $r$ if $r \mid N$). Because the aggregate bit length of the selected primes is $O(D_{\mathrm{sh}})$, this divisibility check takes $\softO(L + D_{\mathrm{sh}})$ bit operations. Overshoot is at most $R_{\mathrm{sh}}$, so $(m_Q + 1)! \le Q_0 = 2^{O(D_{\mathrm{sh}})}$ gives $m_Q = O(D_{\mathrm{sh}}/\ln D_{\mathrm{sh}})$. Dividing out $\gcd(Q_0, p) \le R_{\mathrm{sh}}$ yields~(iii), and $\ln C_{\mathrm{sm}} = O(Y_{\mathrm{sm}})$ gives $\ln E = O(Y_{\mathrm{sm}} + \ln(\ell Y_{\mathrm{sh}})) = O(Y_{\mathrm{sm}})$.
\end{proof}

\section{Local Capacity, Norm Collisions, and the Counting Contradiction}
\label{sec:counting}

In this section we prove the counting contradiction shared by Theorems~\ref{thm:near-cubic} and~\ref{thm:soft-cubic}. Let $N$ be an odd, non-perfect-power composite with all prime factors $> X = Lu^{12}$, and suppose $N$ passes the Frobenius congruence at a layer $d = 2m$ with conductor $\ell < N$ satisfying $(N/\ell) = -1$ (so $\gcd(N, \ell) = 1$). Let $V = q^{\nu_q} \parallel N$ be the largest prime-power divisor of $N$, set $R \coloneqq N/V > 1$, and define $\rho \coloneqq \ln R / \ln V > 0$. Since $\gcd(N, \ell) = 1$ and $q \mid N$, we have $q \ne \ell$. Write $A_{(q)} \coloneqq A \otimes_\Z \Z_{(q)}$ for the localization at $q$, and for any modulus $N_0 \in \{V, q\}$ define
\[
 \calT_{N_0} \coloneqq \{ z \in (A/N_0 A)^\times : z\bar z = 1 \},
 \qquad
 H_{N_0}^- \coloneqq \{ z \in \calT_{N_0} : z^N = \sigma(z) \}.
\]

\subsection{Upper Bound on the Local Passing Subgroup}
\label{sec:capacity}

\begin{lemma}[Elimination of principal units]
\label{lem:principal-units}
Reduction modulo $qA$ induces an injective homomorphism $H_V^- \hookrightarrow H_q^-$.
\end{lemma}

\begin{proof}
Suppose $z \in H_V^-$ satisfies $z = 1 + q^j b$ with $1 \le j < \nu_q$ and $b \in A$. In the binomial expansion of $z^N$, the linear term $N q^j b$ lies in $q^{j+1} A$ because $q \mid N$, and every higher term carries $q^{2j}$ with $2j \ge j + 1$. Thus $\sigma(z) = z^N \equiv 1 \pmod{q^{j+1} A}$; applying $\sigma^{-1}$ gives $z \equiv 1 \pmod{q^{j+1} A}$. Induction on $j$ completes the proof.
\end{proof}

\begin{theorem}[Two-dimensional Minkowski box capacity bound]
\label{thm:capacity}
Let $b_0 \coloneqq \sqrt{\rho m / \nu_q}$. Then
\begin{equation}
\label{eq:capacity}
 |H_V^-| \le 2 V^{2 b_0}.
\end{equation}
\end{theorem}

\begin{proof}
By Lemma~\ref{lem:principal-units}, it suffices to bound $|H_q^-|$. Since $q \ne \ell$ is unramified in $K$, $A/qA \cong \F_{q^f}^g$ where $f$ is the residue degree of $q$ and $g = d/f$. Fix a projection $\mathrm{pr}_0 : A/qA \to \F_{q^f}$ and set $\mathrm{pr}_i \coloneqq \mathrm{pr}_0 \circ \sigma^i$. Any $z \in H_q^-$ satisfies $\mathrm{pr}_i(z) = \mathrm{pr}_0(z)^{N^i}$, so $z$ is uniquely determined by $\mathrm{pr}_0(z) \in \F_{q^f}^\times$.

If $f = 1$, then $\mathrm{pr}_0(z) \in \F_q^\times$ and $m$ steps reach the conjugate component $\mathrm{pr}_m(z) = \mathrm{pr}_0(z)^{-1}$, so $\mathrm{pr}_0(z)^{N^m + 1} = 1$. Since $N = q^{\nu_q} R \equiv R \pmod{q-1}$, the order of $\mathrm{pr}_0(z)$ divides both $q - 1$ and $R^m + 1$, giving
\[
 |H_q^-| \le \min(q - 1,\ R^m + 1) \le 2 V^{\min(1/\nu_q,\, \rho m)} \le 2 V^{b_0} \le 2 V^{2 b_0}.
\]

Now suppose $f > 1$, so $f$ is even (as $d$ is a power of two). The cyclic decomposition group $\langle\sigma^g\rangle$ fixes the chosen factor $\F_{q^f}$ and contains complex conjugation $\sigma^m$. On this factor, $\sigma^g$ acts as $x \mapsto x^{q^{s_0}}$ ($0 \le s_0 < f$) while $\sigma^m$ acts as $x \mapsto x^{q^{f/2}}$. Thus $\mathrm{pr}_0(z)$ satisfies $\mathrm{pr}_0(z)^{q^{f/2} + 1} = 1$ and $\mathrm{pr}_0(z)^{N^g - q^{s_0}} = 1$, so $|H_q^-| \le D_q \coloneqq \gcd(q^{f/2} + 1,\ N^g - q^{s_0})$.

Assume $D_q > 1$ (otherwise~\eqref{eq:capacity} is trivial), and consider the lattice $\calL_q \subset \R^2$ of points $(\rho g i,\, j/\nu_q)$ for $(i, j) \in \Z^2$ with $j \equiv (s_0 - \nu_q g)i \pmod{f/2}$. Its covolume is $(\rho g/\nu_q)(f/2) = \rho m/\nu_q = b_0^2$. By Minkowski's convex body theorem and discreteness of $\calL_q$, there is a nonzero pair $(i, j) \in \Z^2$ in the congruence lattice satisfying $|\rho g i| \le b_0$ and $|j/\nu_q| \le b_0$.

If $i = 0$, then $|j| \ge f/2$, giving $D_q \le q^{f/2} + 1 \le V^{|j|/\nu_q} + 1 \le 2 V^{b_0}$. Otherwise, negating $(i, j)$ if needed, assume $i > 0$. Since $\gcd(D_q, q) = 1$, combining $q^{f/2} \equiv -1 \pmod{D_q}$ with $q^{\nu_q g i} R^{gi} = N^{gi} \equiv q^{s_0 i} \pmod{D_q}$ yields
\[
 R^{gi} \equiv \varepsilon q^j \pmod{D_q}, \qquad \varepsilon = (-1)^{(s_0 i - \nu_q g i - j)/(f/2)} \in \{\pm 1\}.
\]
If $j \ge 0$, then $D_q \mid (R^{gi} - \varepsilon q^j)$, which is nonzero (as $R > 1$ and $q \nmid R$) and has magnitude at most $V^{\rho gi} + V^{j/\nu_q} \le 2 V^{b_0}$. If $j < 0$, then $D_q \mid (R^{gi} q^{-j} - \varepsilon)$, which is nonzero (as $R^{gi} q^{-j} > 1$) and has magnitude at most $V^{\rho gi - j/\nu_q} + 1 \le 2 V^{2 b_0}$.
\end{proof}

\subsection{CM Norm Collisions, Kernel Bounds, and Matching-Layer Contradiction}
\label{sec:collision}

Recall Minkowski's bound~\cite[Chapter~I, Section~6]{Neukirch1999}: in any number field $K_0$ of degree $s = r_1 + 2r_2$ and discriminant $\Delta_{K_0}$, every ideal class contains an integral ideal of norm at most $(4/\pi)^{r_2}(s!/s^s)\sqrt{|\Delta_{K_0}|} \le \sqrt{|\Delta_{K_0}|}$.

\begin{theorem}[CM norm-collision bound]
\label{thm:collision}
Let $\mathcal{P}$ be the $P_0$ completely split primes $p \in [X/2, X]$ ($p \ne \ell$). For each $p \in \mathcal{P}$, pick one prime ideal $\frakp_p \mid p$ and form the half-set $\{\sigma^j \frakp_p : 0 \le j < m,\ p \in \mathcal{P}\}$ of $m P_0$ prime ideals. Let $\mathcal{W}_{t_{\mathrm{ms}}}$ be the set of weight-$t_{\mathrm{ms}}$ ideal products over this half-set. Fix an ideal class $\mathcal{C}$ of $K$ and a representative $\frakW_* \in \mathcal{W}_{t_{\mathrm{ms}}} \cap \mathcal{C}$; for each $\frakW_i \in \mathcal{W}_{t_{\mathrm{ms}}} \cap \mathcal{C}$, write $\frakW_i/\frakW_* = (x_i)$ and set $z_i \coloneqq x_i/\bar x_i \in A_{(q)}^\times$. If
\begin{equation}
\label{eq:collision-threshold}
 2^d \ell^{m-1} X^{2t_{\mathrm{ms}}} < V^d,
\end{equation}
then the residues $z_i \bmod VA$ are pairwise distinct.
\end{theorem}

\begin{proof}
Since every $p \in \mathcal{P}$ satisfies $p \le X < q$, each $z_i \bmod VA \in \calT_V$ is well-defined. Suppose $z_i \equiv z_j \pmod{VA}$ for some $\frakW_i, \frakW_j \in \mathcal{W}_{t_{\mathrm{ms}}} \cap \mathcal{C}$.

The maximal real subfield $K^+ = K^{\langle\sigma^m\rangle}$ has degree $m$ and integral basis $\eta_t + \eta_{t+m}$ ($0 \le t < m$), whose trace Gram matrix has determinant $|\Delta_{K^+}| = \ell^{m-1}$ by the same computation as~\eqref{eq:gram-A}. By Minkowski's bound, choose an integral ideal $\frakc \subset \calO_{K^+}$ in the inverse class of $\Nm_{K/K^+}(\frakW_j)$ with $\Nm_{K^+/\Q}(\frakc) \le \ell^{(m-1)/2}$, and let $\gamma \in (K^+)^\times$ generate $\frakc \Nm_{K/K^+}(\frakW_j)$.

Set $\delta \coloneqq \gamma x_i / x_j$. Since $\Nm_{K/K^+}(\frakW_j) A = \frakW_j \bar\frakW_j$, we have $(\delta) = \frakW_i \bar\frakW_j \frakc A \subset A$, so $\delta, \bar\delta \in A$. Because $\bar\gamma = \gamma$, we have $\delta/\bar\delta = z_i/z_j$, and hence $\delta - \bar\delta = (z_i/z_j - 1)\bar\delta \in VA_{(q)} \cap A = VA$ (valid even if $q \mid \Nm(\frakc)$). At every embedding $\tau : K \hookrightarrow \C$, $|\tau(\bar\delta)| = |\tau(\delta)|$, so $|\tau(\delta - \bar\delta)| \le 2|\tau(\delta)|$. Taking norms and using $\Nm_{K/\Q}(\frakc A) \le \ell^{m-1}$ gives
\[
 |\Nm(\delta - \bar\delta)| \le 2^d |\Nm(\delta)| = 2^d \Nm(\frakW_i)\Nm(\bar\frakW_j)\Nm(\frakc A) \le 2^d \ell^{m-1} X^{2t_{\mathrm{ms}}} < V^d.
\]
Every nonzero element of $VA$ has absolute norm at least $V^d$, forcing $\delta = \bar\delta$. Thus $\frakW_i \bar\frakW_j \frakc A = \bar\frakW_i \frakW_j \frakc A$. Cancelling $\frakc A$ and comparing valuations on the chosen half-set (where $\bar\frakW_i, \bar\frakW_j$ have valuation $0$) gives $\frakW_i = \frakW_j$.
\end{proof}

\begin{lemma}[Cyclic $\calR$-module structure, kernel bound, and multiset lower bound]
\label{lem:kernel-class}
Let $E$ be a positive integer divisible by $2\ell$, and view $\calT_V$ as an $\calR$-module via $z^{\sum c_j\sigma^j} = \prod_j \sigma^j(z)^{c_j}$. Then:
\begin{enumerate}[label=(\roman*)]
 \item $\calT_V$ is a cyclic $\calR$-module, and $|\ker(E\theta : \calT_V \to \calT_V)| \le E^m N_{\mathrm{St}}$.
 \item The class number of $K$ satisfies $h_K \le \ell^{d-1}\zeta(2)^d$.
 \item Under the hypotheses of Theorem~\ref{thm:collision}, if every $p \in \mathcal{P}$ satisfies $(U_p^E)^N \equiv \sigma(U_p^E) \pmod{NA}$ (meaning in $A[1/p]/NA[1/p] \cong A/NA$), then $z_i^{E\theta} \bmod VA \in H_V^-$ for every $\frakW_i \in \mathcal{W}_{t_{\mathrm{ms}}} \cap \mathcal{C}$, giving $|H_V^-| \ge |\mathcal{W}_{t_{\mathrm{ms}}} \cap \mathcal{C}| / (E^m N_{\mathrm{St}})$. Choosing $\mathcal{C}$ to maximize $|\mathcal{W}_{t_{\mathrm{ms}}} \cap \mathcal{C}|$ yields
 \begin{equation}
 \label{eq:multiset-lower}
  |H_V^-| \ge \frac{\binom{m P_0 + t_{\mathrm{ms}} - 1}{t_{\mathrm{ms}}}}{h_K E^m N_{\mathrm{St}}}.
 \end{equation}
\end{enumerate}
\end{lemma}

\begin{proof}
(i) Modulo $q$, if $f = 1$ then $A/qA \cong (\F_q \times \F_q)^m$ with conjugation swapping pairs, so the norm-one pairs $\{(u, u^{-1})\}$ are generated over $\calR$ by placing a primitive root of $\F_q^\times$ in one pair and $1$ elsewhere. If $f > 1$, then $A/qA \cong \F_{q^f}^g$, and on each factor $\{u \in \F_{q^f}^\times : u^{q^{f/2}+1} = 1\} = \{b/\bar b : b \in \F_{q^f}^\times\}$ is cyclic, so placing a generator in one factor generates $\calT_q$ over $\calR$. Lifting $b$ to $(A/VA)^\times$ and taking $b/\bar b$ shows $\calT_V \twoheadrightarrow \calT_q$ is surjective.

For $\nu_q > 1$, let $\calT_V^{(1)} = \ker(\calT_V \to \calT_q)$ and set $w_0 \coloneqq (1 + q\eta_0)/(1 + q\eta_m) \in \calT_V^{(1)}$. Since $q$ is odd, induction gives $w_0^{q^{j-1}} \equiv 1 + q^j(\eta_0 - \eta_m) \pmod{q^{j+1} A}$ for $1 \le j < \nu_q$. Any $z \equiv 1 + q^j b \pmod{q^{j+1} A}$ in $\calT_V^{(1)}$ has $b + \bar b \equiv 0 \pmod{qA}$, and the shifts $\eta_i - \eta_{i+m}$ ($0 \le i < m$) span the anti-conjugation subspace of $A/qA$, so $w_0$ generates $\calT_V^{(1)}$ over $\calR$. Because $|\calT_V^{(1)}|$ is a $q$-power and $\gcd(|\calT_q|, q) = 1$, lifting an $\calR$-generator $\tilde g$ of $\calT_q$ and forming $\tilde g^{q^{\nu_q-1}} w_0$ gives a single $\calR$-generator of $\calT_V$. Thus $\calT_V \cong \calR/\frakI_0$ for a full-rank ideal $\frakI_0 \subset \calR$. Multiplication by $a_0 \coloneqq E\theta$ is injective on $\calR$ with $|\Nm_{\calR/\Z}(a_0)| = E^m N_{\mathrm{St}}$ (Theorem~\ref{thm:stickelberger}(ii)), and $x + \frakI_0 \mapsto a_0 x + a_0 \frakI_0$ embeds $\ker(a_0)$ into $\frakI_0/a_0\frakI_0$, giving $|\ker(a_0)| \le [\frakI_0 : a_0\frakI_0] = E^m N_{\mathrm{St}}$.

(ii) By Minkowski's bound, each ideal class contains an integral ideal $\frakb$ with $\Nm(\frakb) \le \sqrt{|\Delta_K|}$. Weighting by $|\Delta_K|\Nm(\frakb)^{-2} \ge 1$ gives $h_K \le |\Delta_K|\,\zeta_K(2) \le |\Delta_K|\,\zeta(2)^d = \ell^{d-1}\zeta(2)^d$.

(iii) For $\frakW_i \in \mathcal{W}_{t_{\mathrm{ms}}} \cap \mathcal{C}$, write $\frakW_i/\frakW_* = \prod_{p,j} (\sigma^j\frakp_p)^{c_{p,j}}$. By~\eqref{eq:stickelberger}, $z_i^\theta$ and $\prod_{p,j} \sigma^j(U_p)^{c_{p,j}}$ generate the same principal ideal, so their ratio $\zeta_0$ is a unit of $A$ with $|\tau(\zeta_0)| = 1$ at all embeddings, hence a root of unity in $\Q(\zeta_\ell)$. Since every root of unity in $\Q(\zeta_\ell)$ has order dividing $2\ell$~\cite[Chapter~2]{Washington1997} and $2\ell \mid E$, we have $z_i^{E\theta} \bmod VA = \prod_{p,j} \sigma^j(U_p^E)^{c_{p,j}} \bmod VA \in H_V^-$. Applying Theorem~\ref{thm:collision} and dividing by $|\ker(E\theta)|$ gives $|H_V^-| \ge |\mathcal{W}_{t_{\mathrm{ms}}} \cap \mathcal{C}| / (E^m N_{\mathrm{St}})$; choosing $\mathcal{C}$ of size at least $|\mathcal{W}_{t_{\mathrm{ms}}}|/h_K$ yields~\eqref{eq:multiset-lower}.
\end{proof}

\begin{corollary}[Matching-layer contradiction]
\label{cor:matching-contradiction}
Assuming GRH, let $u = b(L - 1)$, $X = Lu^{12}$, and let $N$ be an odd, non-perfect-power composite with all prime factors $> X$ and $\omega(N) < \kappa_0 \le \sqrt{L}/u^5$ (with $u \ge 4$). Suppose an algorithm doubles $m = 1, 2, 4, \dots$ until reaching or exceeding the first power of two $\ge \kappa_0 u^4$ (with every visited layer obeying $d = 2m \le 4\sqrt{L}/u$ and using a conductor $\ell \le Y_{\mathrm{cond}}(d, N)$ from Lemma~\ref{lem:conductor}), and suppose at every visited level $m$:
\begin{enumerate}[label=(\alph*)]
 \item $(U_p^{E_m})^N \equiv \sigma(U_p^{E_m}) \pmod{NA}$ holds for all split primes $p \in [X/2, X]$ ($p \ne \ell$), with $2\ell \mid E_m$;
 \item $m\ln E_m \le C_E L / u^2$ for a fixed effective constant $C_E > 0$.
\end{enumerate}
Then there is an effective threshold $L_{\mathrm{cnt}}(C_E)$ (independent of $N$ and $\kappa_0$) such that no such composite exists for $L \ge L_{\mathrm{cnt}}(C_E)$.
\end{corollary}

\begin{proof}
Since $V$ is the largest prime-power divisor of $N$, $\omega(N)\ln V \ge \ln N$, so $1 + \rho = (\ln N)/\ln V \le \omega(N) < \kappa_0$. Let $2^{j_0}$ be the smallest power of two $\ge \kappa_0 u^4$. Because $(1 + \rho)u^4 < \kappa_0 u^4 \le 2^{j_0}$, the unique power of two $m$ satisfying
\begin{equation}
\label{eq:matching-layer}
 (1 + \rho)u^4 \le m < 2(1 + \rho)u^4
\end{equation}
obeys $m \le 2^{j_0}$ and is visited. At this layer, $m\ln V \in [u^4\ln N,\ 2 u^4\ln N)$, so $t_{\mathrm{ms}} \coloneqq \lfloor m\ln V/(2\ln X)\rfloor = \Theta(Lu^3)$ (and $t_{\mathrm{ms}} \ge 1$ for effectively large $L$).

For~\eqref{eq:collision-threshold}, $2t_{\mathrm{ms}}\ln X \le m\ln V = (d/2)\ln V$, while $\ln V \ge (\ln N)/\kappa_0 \gg \sqrt{L}\, u^5$ and $\ln\ell = O(u)$ give $d\ln 2 + (m-1)\ln\ell = O(du) < (d/2)\ln V$. In Lemma~\ref{lem:split-count}, the relative error is $O(d\ln^3(\ell X)/\sqrt{X}) = O(u^{-4}) \le 1/2$, so $m P_0 = \Theta(X/\ln X) = \Theta(Lu^{11})$. Thus
\[
 \ln\binom{m P_0 + t_{\mathrm{ms}} - 1}{t_{\mathrm{ms}}} = \sum_{j=0}^{t_{\mathrm{ms}}-1} \ln\frac{m P_0 + j}{j + 1} \ge t_{\mathrm{ms}}\ln\frac{m P_0}{t_{\mathrm{ms}}} = \Omega(Lu^3\ln u).
\]
By Theorem~\ref{thm:capacity}, $\sqrt{\rho(1+\rho)} \le 1 + \rho$ and $(1 + \rho)\ln V = \ln N$ yield
\[
 \ln |H_V^-| \le \ln 2 + 2\sqrt{\frac{\rho m}{\nu_q}}\,\ln V \le \ln 2 + 2\sqrt{2}\, u^2 \ln N = O(Lu^2).
\]
Finally, $\ln(h_K E_m^m N_{\mathrm{St}}) = O(d\ln\ell) + m\ln E_m = O_{C_E}(L/u^2)$. For $L \ge L_{\mathrm{cnt}}(C_E)$,~\eqref{eq:multiset-lower} exceeds~\eqref{eq:capacity}, a contradiction.
\end{proof}

\section{Shared Polarized Ideal-Chain Framework and Endpoint Recovery}
\label{sec:shared}

Both Theorems~\ref{thm:near-cubic} and~\ref{thm:soft-cubic} evaluate the principal polarized ideal $\frakD_{\mathrm{end}} = (U_p)^E = zA$ ($z = U_p^E$) along a chain of polarized ideal multiplications, recover $z \bmod NA$ from a single short vector of $zA$, and test $z^N \equiv \sigma(z) \pmod{NA}$. This section develops the shared ideal representation, balanced star selection, exact arithmetic subroutines, centered recovery, and Frobenius test.

\subsection{Polarized Ideals and Standard Exact Subroutines}
\label{sec:subroutines}

Fix a layer $d = 2m$, conductor $\ell$, split prime $p \in [X/2, X]$ ($p \ne \ell$), and reconstruction parameters $(Q_p, E)$: either the \emph{direct modulus} $Q_p = Q = \ell^t$ with $E = 2\ell^t$ (setting $Q_{\mathrm{eff}} \coloneqq 1$), or the \emph{shared modulus} $Q_p = Q_0/\gcd(Q_0, p)$ with $E = 2\ell m_0 C_{\mathrm{sm}}$ from Lemma~\ref{lem:shared-modulus} (setting $Q_{\mathrm{eff}} \coloneqq Q_0$). Let $h_{\mathrm{ch}} \le 2b(\ell) + 2b(E)$ bound the chain depth (leaves have depth $0$; each product has depth $1 + \max$ of parent depths).

A fractional ideal $\frakD \subset K$ is \emph{polarized} if $\frakD\bar\frakD = A$. Every ideal in our chains is polarized and supported only above $p$. Using a uniform height parameter $H \coloneqq C_0(d\, b(d\ell) + b(X))$ and a layer-wide integer reset scale $M_*$ with $b(M_*) = O(H)$ (fixed in Sections~\ref{sec:proof-near-cubic} and~\ref{sec:proof-soft-cubic}), we represent $\frakD$ by:
\begin{enumerate}[label=(\roman*)]
 \item a nonzero \emph{star element} $a_{\frakD} \in \frakD$ that is a local unit modulo $Q_p$, together with an integer scale $M_{\frakD} \in \{1, p, M_*\}$ satisfying the \emph{balance invariant}
 \begin{equation}
 \label{eq:balance}
  \max_{\tau : K \hookrightarrow \C} \left|\ln\frac{|\tau(a_{\frakD})|}{M_{\frakD}}\right| < \frac{1}{4};
 \end{equation}
 \item an integral $\Z$-basis of $\frakB \coloneqq \frakD\bar a_{\frakD} \subset A$ with $O(H)$-bit period coordinates;
 \item the integral \emph{anchor} $a \coloneqq a_{\frakD}\bar a_{\frakD} \in \frakB$ (so $(a) = \frakB\bar\frakB$ and $\Nm(a) > 0$), together with the period-coordinate residues $a_{\frakD} \bmod Q_p A[1/p]$ and $a_{\frakD} \bmod NA[1/p]$.
\end{enumerate}
The empty chain ($a_{\frakD} = 1$, $M_{\frakD} = 1$, basis $I_d$, anchor $1_A$) and each leaf $\frakD_k$ from Lemma~\ref{lem:leaves} ($a_{\frakD_k} = p$, $M_{\frakD_k} = p$, anchor $p^2\cdot 1_A$, noting $p \nmid Q_p$) satisfy~(i)--(iii) with exact balance error $\epsilon_0 = 0$.

We collect three standard exact-integer subroutines in period coordinates.

\begin{lemma}[Standard exact subroutines]
\label{lem:subroutines}
For inputs with $O(H)$-bit period coordinates (with $d, H = L^{O(1)}$):
\begin{enumerate}[label=(\alph*)]
 \item \emph{Conjugate-product tree:} For any nonzero $a_0 \in A$, a balanced product tree over $\{\sigma^i(a_0) : 1 \le i < d\}$ computes the distinguished cofactor $\Nm(a_0)/a_0 = \prod_{\tau \ne 1} \tau(a_0) \in A$ and hence $\Nm(a_0) \in \Z$ in $\softO(d^3 H)$ bit operations. Multiplying a short element $v \in A$ by this cofactor yields the numerator $\Nm(a_0) v / a_0$ in $\softO(d^3 H)$ bit operations.
 \item \emph{Block Dixon rational solver~\cite{Dixon1982}:} Given a nonsingular matrix $A_{\mathrm{sys}} \in \Z^{d\times d}$ with known $|\det A_{\mathrm{sys}}| = 2^{O(dH)}$ and $v \in \Z^d$, pick a small prime $r \nmid |\det A_{\mathrm{sys}}|$ with $\log_2(r^{s_{\mathrm{D}}}) = \Theta(H)$ and lift $Y_{\mathrm{inv}} \equiv A_{\mathrm{sys}}^{-1} \pmod{r^{s_{\mathrm{D}}}}$ once via Newton iteration. Choose $t_{\mathrm{D}} = O(d)$ from a computable Hadamard upper bound so $(r^{s_{\mathrm{D}}})^{t_{\mathrm{D}}} > 2\|\adj(A_{\mathrm{sys}}) v\|_\infty$; computing $t_{\mathrm{D}}$ base-$r^{s_{\mathrm{D}}}$ digits of $x = A_{\mathrm{sys}}^{-1} v$ and centering $|\det A_{\mathrm{sys}}|\,x \bmod (r^{s_{\mathrm{D}}})^{t_{\mathrm{D}}}$ recovers the exact $O(dH)$-bit numerator $|\det A_{\mathrm{sys}}|\,x$ in $\softO(d^3 H)$ bit operations. Reusing $Y_{\mathrm{inv}}$ supports $O(\log(2dH))$ additional right-hand sides within the same bound.
 \item \emph{Two-stage multi-modular CRT writeback:} Given $S, T_* \in A$ with $S \ne 0$ and $d + 2$ elements $v_1, \dots, v_{d+2} \in A$ whose exact quotients $w_j \coloneqq v_j \bar T_* / S$ lie in $A$ with $|[w_j]_i| < 2^{C_{\mathrm{crt}} H}$ for a fixed constant $C_{\mathrm{crt}}$, sieve primes up to $O(dH)$ and discard divisors of $\Nm(S)$. Batch-reducing $\Mat(S)$, $\Mat(\bar T_*)$, and $[v_j]$ modulo an ascending good prefix with $\prod r_j > 2^{C_{\mathrm{crt}} H+1}$, precomputing CRT merge inverses and saving LU factorizations of $\Mat(S) \bmod r_j$, and solving $\Mat(S)[w_j] \equiv \Mat(\bar T_*)[v_j] \pmod{r_j}$ recovers all $w_j$ in $\softO(d^3 H)$ bit operations. Even when $v_{d+2}$ is formed after $w_1, \dots, w_{d+1}$ are recovered, batch-reducing $[v_{d+2}]$ and reusing the saved prime pool, CRT inverses, and factorizations preserves the $\softO(d^3 H)$ bound.
\end{enumerate}
\end{lemma}

\begin{proof}
(a) At tree level $j$, there are $O(d/2^j)$ period multiplications of $O(2^j H)$-bit elements, each costing $\softO(d^2\cdot 2^j H)$; summing over $O(\log d)$ levels gives $\softO(d^3 H)$. (b) Finding $r \nmid |\det A_{\mathrm{sys}}|$ by sieving up to $O(dH)$ and batch remainders uses Chebyshev's lower bound against $\ln|\det A_{\mathrm{sys}}| = O(dH)$. Newton lifting $Y_{\mathrm{inv}} \gets Y_{\mathrm{inv}}(2I - A_{\mathrm{sys}} Y_{\mathrm{inv}}) \bmod r^{s_{\mathrm{D}}}$ takes $O(\log H)$ matrix multiplications ($\softO(d^3 H)$). Each base-$r^{s_{\mathrm{D}}}$ digit keeps residuals of $O(H)$ bits and costs $\softO(d^2 H)$, and $t_{\mathrm{D}} = O(d)$ digits make the lifted modulus $(r^{s_{\mathrm{D}}})^{t_{\mathrm{D}}}$ exceed $2|\det A_{\mathrm{sys}}|\,\|A_{\mathrm{sys}}^{-1}v\|_\infty$ by Hadamard's bound~\cite{Dixon1982}, allowing exact centering of $|\det A_{\mathrm{sys}}|\,x$. (c) Computing $|\Nm(S)|$ via~(a) and sieving up to $C' dH$ (for a large absolute $C'$) supplies a good prime prefix of aggregate bit length $O(H)$: since any product of $k$ distinct primes is at least $(k+1)!$, the prefix has $O(H/\log(2H))$ primes of $O(\log(2dH))$ bits. Precomputing CRT merge inverses once for the pool, remainder-tree reductions, LU factorizations of $\Mat(S) \bmod r_j$, $d + 2$ triangular solves per prime, and centered CRT~\cite{vonZurGathenGerhard2013} total $\softO(d^3 H)$.
\end{proof}

\subsection{Balanced Local-Unit Star Selection and Writeback}
\label{sec:star-reset}

Consider a product node combining two scaled integral representatives $\frakB = \frakD_1 \bar a_1$ and $\frakC = \frakD_2 \bar a_2$ of polarized ideals satisfying invariants~(i)--(iii), with scales $M_1, M_2 \in \{1, p, M_*\}$ and anchors $a_1\bar a_1$, $a_2\bar a_2$. Set $s \coloneqq a_1 a_2 \in \frakD_1\frakD_2$, $M_{\mathrm{par}} \coloneqq M_1 M_2$, and $S \coloneqq s\bar s = (a_1\bar a_1)(a_2\bar a_2) \in \frakI \coloneqq \frakB\frakC = (\frakD_1\frakD_2)\bar s$ (with temporary star $s$ awaiting reset). By~\eqref{eq:balance} on both parents,
\begin{equation}
\label{eq:parent-balance}
 e^{-1/2} M_{\mathrm{par}} < |\tau(s)| = |\tau(\bar s)| < e^{1/2} M_{\mathrm{par}},
 \qquad
 \frac{|\Nm(s)|^{1/d}}{|\tau(\bar s)|} < e
\end{equation}
at every embedding $\tau : K \hookrightarrow \C$. The following lemma turns any short integral basis of $\frakI$ into a balanced updated node for both Theorems~\ref{thm:near-cubic} and~\ref{thm:soft-cubic}.

\begin{lemma}[Generic balanced star selection and writeback]
\label{lem:balanced-star}
Suppose $T = [T_1, \dots, T_d] \in \Z^{d\times d}$ is an integral $\Z$-basis of $\frakI = \frakB\frakC$ in period coordinates satisfying $\max_{1 \le i \le d} \Trnorm{T_i} \le \Gamma M_{\mathrm{par}}$, where $\Gamma = \Gamma(d, \ell)$ satisfies $\log_2 \Gamma = O(H)$ and depends only on the layer parameters. Let $M_*$ be a layer-wide integer scale with $\log_2 M_* = O(H)$ satisfying
\begin{equation}
\label{eq:Mstar-cond}
 M_* \ge 2^{2 h_{\mathrm{ch}} + 10}\left(\frac{d}{2} + 1\right) Q_{\mathrm{eff}}\,\Gamma.
\end{equation}
Compute $|\det T| = |\Nm(s)| = \sqrt{\Nm(S)}$ via Lemma~\ref{lem:subroutines}(a) and select $T_* \in \frakI$ as follows:
\begin{itemize}
 \item \emph{Direct modulus ($Q_p = \ell^t$, $Q_{\mathrm{eff}} = 1$):} Solve $T c = M_* M_{\mathrm{par}}\,[1_A]$ via Lemma~\ref{lem:subroutines}(b), set $T_*^{(0)} = \sum_{i=1}^d \operatorname{round}(c_i) T_i$, and set $T_* \coloneqq T_*^{(0)} + T_{j_0}$ if $T_*^{(0)} \equiv 0 \pmod{\frakl}$ (where $T_{j_0}$ is the first column nonzero modulo $\frakl$, tested via $\eta_j \equiv w \pmod{\frakl}$), else $T_* \coloneqq T_*^{(0)}$.
 \item \emph{Shared modulus ($Q_p \mid Q_0$, $Q_{\mathrm{eff}} = Q_0$):} For each of the $\omega(Q_p) \le m_Q$ primes $r \mid Q_p$, solve $T c^{(r)} \equiv [1_A] \pmod r$ over $\F_r$, combine via CRT into $0 \le c_i^{\mathrm{crt}} < Q_p$, and form $T_{\mathrm{crt}} \coloneqq \sum_{i=1}^d c_i^{\mathrm{crt}} T_i \in \frakI$. Solve $T\tilde c = M_* M_{\mathrm{par}}\,[1_A] - [T_{\mathrm{crt}}]$ via Lemma~\ref{lem:subroutines}(b) to get $N_{\tilde c} = |\det T|\,\tilde c \in \Z^d$, set $k_i \coloneqq \operatorname{round}\bigl((N_{\tilde c})_i / (|\det T|\cdot Q_p)\bigr)$, and set $T_* \coloneqq T_{\mathrm{crt}} + Q_p \sum_{i=1}^d k_i T_i \in \frakI$.
\end{itemize}
Then:
\begin{enumerate}[label=(\roman*)]
 \item $a_* \coloneqq T_*/\bar s \in \frakD_1\frakD_2$ is a nonzero local unit modulo $Q_p$, and resetting its scale to $M_{\frakD_1\frakD_2} \coloneqq M_*$ maintains the balance invariant~\eqref{eq:balance} across the entire chain ($0 \le j \le h_{\mathrm{ch}}$).
 \item The updated integral basis $B'_i \coloneqq T_i \bar T_*/S$ ($1 \le i \le d$) of $\frakJ \coloneqq (\frakD_1\frakD_2)\bar a_*$ and anchor $a' \coloneqq T_*\bar T_*/S = a_*\bar a_*$ satisfy $|\tau(a')| < e^{1/2} M_*^2$ and $|\tau(B'_i)| < e^{3/4} \Gamma M_*$ at every embedding $\tau$ (independent of $M_{\mathrm{par}}$ and node depth), and are recovered via Lemma~\ref{lem:subroutines}(c).
 \item Assuming $0 < \Nm(S) < N$, updating $a_* \equiv s T_* S^{-1}$ modulo $Q_p$ and modulo $N$ (checking $\gcd(|\Nm(S)|, N)$ before inverting modulo $N$, halting with $\COMPOSITE$ on a proper factor) preserves invariant~(iii).
 \item The bit cost is $\softO(d^3 H)$ in the direct case and $\softO(d^3 H + m_Q d^3 + d^2 D_{\mathrm{sh}})$ in the shared case, plus $\softO(d^2 L)$ for the mod-$N$ update.
\end{enumerate}
\end{lemma}

\begin{proof}
Because both parents are local units modulo $Q_p$ and $p \nmid Q_p$, $\frakI$ equals $A$ locally at every prime dividing $Q_p$. In the direct case, at least one column $T_{j_0}$ is nonzero modulo $\frakl$, so $T_* \not\equiv 0 \pmod{\frakl}$. In the shared case, $T \bmod r$ is invertible over $\F_r$ for every prime $r \mid Q_p$, so $T_* \equiv T_{\mathrm{crt}} \equiv 1_A \pmod{Q_p A}$. Thus $a_* = T_*/\bar s$ is a local unit modulo $Q_p$ in both regimes.

By construction and~\eqref{eq:Mstar-cond},
\[
 \Trnorm{T_* - M_* M_{\mathrm{par}}\cdot 1_A}
 \le \left(\frac{d}{2} + 1\right) Q_{\mathrm{eff}} \max_{1 \le i \le d} \Trnorm{T_i}
 \le M_* M_{\mathrm{par}}\cdot 2^{-2 h_{\mathrm{ch}} - 10}.
\]
In particular $|\tau(T_*)| \ge (1 - 2^{-2h_{\mathrm{ch}}-10}) M_* M_{\mathrm{par}} > 0$ at every embedding, so $T_* \ne 0$. Writing
\[
 \frac{|\tau(a_*)|}{M_*} = \frac{M_{\mathrm{par}}}{|\tau(\bar s)|}\left|1 + \frac{\tau(T_* - M_* M_{\mathrm{par}}\cdot 1_A)}{M_* M_{\mathrm{par}}}\right|
\]
and using $\bigl|\ln|1 + \zeta|\bigr| \le 2|\zeta|$ for $|\zeta| \le 1/2$, the maximum log-error $\epsilon_j$ over nodes of depth $\le j$ obeys $\epsilon_0 = 0$ and $\epsilon_j \le 2\epsilon_{j-1} + 2^{-2 h_{\mathrm{ch}} - 8}$, giving $\epsilon_j \le (2^j - 1) 2^{-2 h_{\mathrm{ch}} - 8} < 1/4$ for all $0 \le j \le h_{\mathrm{ch}}$.

For~(ii), $|\tau(a')| = |\tau(a_*)|^2 < e^{1/2} M_*^2$, and since $B'_i = (T_i/\bar s)\bar a_*$ with $|\tau(T_i)| \le \Gamma M_{\mathrm{par}}$ and $|\tau(\bar s)| > e^{-1/2} M_{\mathrm{par}}$, we obtain $|\tau(B'_i)| < e^{3/4}\Gamma M_*$. Both bounds give explicit $O(H)$-bit coordinate limits for Lemma~\ref{lem:subroutines}(c). For~(iii), $\gcd(\Nm(S), Q_p) = 1$ allows inverting $S \bmod Q_p$ via $\Nm(S)^{-1}(\Nm(S)/S)$, while $0 < \Nm(S) < N$ (Lemma~\ref{lem:cutoff}) makes $\gcd(\Nm(S), N) > 1$ a proper factor of $N$. For~(iv), by Hadamard's bound on $|\det T|\, T^{-1}$, the integers $\operatorname{round}(c_i)$ and $k_i$ have $O(dH)$ bits, so multiplying by the $O(H)$-bit vectors $T_i$ and summing costs $\softO(d^3 H)$; in the shared case, reducing $T$ modulo all $r \mid Q_p$ via a remainder tree, solving $\omega(Q_p) \le m_Q$ systems over $\F_r$, and applying CRT costs $\softO(m_Q d^3 + d^2(H + D_{\mathrm{sh}}))$.
\end{proof}

\subsection{Centered Endpoint Recovery and Power-Basis Frobenius Test}
\label{sec:endpoint}

\begin{lemma}[Auxiliary congruence and centered recovery]
\label{lem:centered-recovery}
Assume $\gcd(p, N) = 1$. For both the direct modulus ($Q_p = \ell^t$, $E = 2\ell^t$) and the shared modulus ($Q_p \mid Q_0$, $E = 2\ell m_0 C_{\mathrm{sm}}$ of Lemma~\ref{lem:shared-modulus}), $z = U_p^E \in A[1/p]^\times$ satisfies $z\bar z = 1$ and
\begin{equation}
\label{eq:z-congruence}
 z \equiv 1 \pmod{Q_p A[1/p]}.
\end{equation}
Suppose we are given a nonzero $x \in \frakD_{\mathrm{end}} = zA$ with $\Trnorm{x} < Q_p/2$, stored as $W_1 \coloneqq x\bar a_* \in A$ for a local unit $a_* \in \frakD_{\mathrm{end}}$ modulo $Q_p$. Assume we also have the anchor $a = a_*\bar a_* \in A$ ($0 < \Nm(a) < N$) and the residues $a_{*,Q} \equiv a_* \pmod{Q_p A[1/p]}$ and $a_{*,N} \equiv a_* \pmod{NA[1/p]}$. Then:
\begin{enumerate}[label=(\roman*)]
 \item $y \coloneqq x/z$ lies in $A$ and is the unique representative of $a_{*,Q} W_1 a^{-1} \bmod Q_p A$ with period coordinates in $(-Q_p/2, Q_p/2)^d$;
 \item $w_0 \coloneqq W_1/y = z\bar a_*$ lies in $A$ and is computed by exact division via Lemma~\ref{lem:subroutines}(a) in $\softO(d^3 H)$ bit operations;
 \item checking $\gcd(\Nm(a), N)$ either finds a proper factor of $N$ or verifies that $a$ is invertible modulo $NA$, yielding $z \equiv a_{*,N} w_0 a^{-1} \pmod{NA}$ in $\softO(d^2 L)$ bit operations.
\end{enumerate}
\end{lemma}

\begin{proof}
For~\eqref{eq:z-congruence} in the direct case, complex conjugation is trivial on $A/\frakl \cong \F_\ell$, so $U_p\bar U_p = 1$ gives $U_p^2 \equiv 1 \pmod{\frakl}$. Whenever $j \coloneqq v_{\frakl}(v - 1) \ge 1$, expanding $(1 + (v - 1))^\ell - 1$ gives $v_{\frakl}(v^\ell - 1) \ge \min(d + j, \ell j) = d + j$ (since $\ell - 1 \ge d$). Iterating $t$ times yields $v_{\frakl}(U_p^{2\ell^t} - 1) \ge dt + 1$, so $z \equiv 1 \pmod{\ell^t A[1/p]}$. In the shared case, each $r \mid Q_p$ splits completely with $r \ne p$ and $r - 1 \mid E$, so Fermat's little theorem in each $\F_r$ factor of $A/rA \cong \F_r^d$ and CRT give~\eqref{eq:z-congruence}.

Since $x \in zA$, $y = x/z \in A$. Multiplication by $z$ is a trace isometry, so~\eqref{eq:trace-bounds} gives $\|[y]\|_\infty \le \Trnorm{y} = \Trnorm{x} < Q_p/2$. Because $a$ is a unit modulo $Q_p$ and $p \nmid Q_p$, $a_{*,Q} W_1 a^{-1} \equiv x = zy \equiv y \pmod{Q_p A}$, so centering in $(-Q_p/2, Q_p/2)^d$ recovers $[y] \in \Z^d$. Since $a_* \in zA$ implies $\bar a_* \in z^{-1} A$, we have $w_0 = W_1/y = z\bar a_* \in A$, computed by multiplying $W_1$ by $\Nm(y)/y$ and dividing by $\Nm(y)$ (valid even if $\gcd(\Nm(y), N) > 1$). Finally, if $\gcd(\Nm(a), N) = 1$, then $\gcd(p, N) = 1$ identifies $A[1/p]/NA[1/p] \cong A/NA$ and $z \equiv a_{*,N} w_0 a^{-1} \pmod{NA}$.
\end{proof}

To run $z^N \bmod NA$ in $\softO(dL^2)$ bit operations instead of $\softO(d^2 L^2)$, we convert $z$ and $\sigma(z)$ once per prime to the power basis of $\eta_0$.

\begin{lemma}[Mod-$N$ basis conversion and Frobenius test]
\label{lem:frobenius}
Let $W \in \Z^{d\times d}$ have columns $[1_A], [\eta_0], \dots, [\eta_0^{d-1}]$ in period coordinates. Then
\begin{equation}
\label{eq:detW}
 0 < |\det W| \le \sqrt{d}\,\ell^{d(d-1)/4 - 1/2} \le \ell^{d(d-1)/4}.
\end{equation}
Assume $|\det W| < N$. Then:
\begin{enumerate}[label=(\roman*)]
 \item Ordinary Gaussian elimination on $[W \mid I_d] \bmod N$ (checking $\gcd(\text{pivot}, N)$ before each inversion) takes $\softO(d^3 L)$ bit operations and either finds a proper factor of $N$ or outputs $W^{-1} \bmod N$ and the monic polynomial $F_N(Z) = Z^d - \sum_{j=0}^{d-1} (W^{-1}[\eta_0^d])_j Z^j \pmod N$, giving $A/NA \cong (\Z/N\Z)[Z]/(F_N(Z))$.
 \item If $N$ is prime with $(N/\ell) = -1$, then $W \bmod N$ is invertible and every $z \in A/NA$ obeys
 \begin{equation}
 \label{eq:frobenius}
  z^N \equiv \sigma(z) \pmod{NA}.
 \end{equation}
 \item Given $z \bmod NA$ in period coordinates, converting $z$ and $\sigma(z)$ via $W^{-1} \bmod N$ costs $\softO(d^2 L)$ bit operations, and testing~\eqref{eq:frobenius} takes $\softO(d L^2)$ bit operations.
\end{enumerate}
\end{lemma}

\begin{proof}
Distinct conjugates $\eta_0, \dots, \eta_{d-1}$ imply $\det W \ne 0$. By~\eqref{eq:trace-bounds}, $\|[1_A]\|_2 = \sqrt{d}$, $\|[\eta_0]\|_2 = 1$, and $\|[\eta_0^j]\|_2 \le \ell^{j/2}$ ($j \ge 2$); Hadamard's inequality yields~\eqref{eq:detW} since $d < \ell$.

(i) An all-zero active column during elimination modulo $N$ would force $\det W \equiv 0 \pmod N$, contradicting $0 < |\det W| < N$. Hence every step either detects a proper factor of $N$ or finds a unit pivot, producing $W^{-1} \bmod N$ in $\softO(d^3 L)$ bit operations. (ii) When $N$ is prime with $(N/\ell) = -1$, $N$ is inert in $K$ and $\sigma$ acts as the Frobenius map $x \mapsto x^N$ on $A/NA \cong \F_{N^d}$; because $\{\eta_0, \dots, \eta_{d-1}\}$ reduces to an $\F_N$-basis of $A/NA$, its orbit $\{\eta_0, \eta_0^N, \dots, \eta_0^{N^{d-1}}\}$ consists of $d$ distinct elements, so $\eta_0 \bmod N$ has degree $d$ over $\F_N$ and $N \nmid \det W$. (iii) Matrix-vector conversion takes $\softO(d^2 L)$ bit operations; binary exponentiation modulo monic $F_N(Z)$ over $\Z/N\Z$ uses Kronecker multiplication and reversed-monic Newton remainder (requiring no divisions in $\Z/N\Z$) in $O(L)$ rounds of $\softO(dL)$ bit operations~\cite{vonZurGathenGerhard2013}.
\end{proof}

\section{Proof of Theorem~\ref{thm:near-cubic}: Near-Cubic Algorithm Under GRH}
\label{sec:proof-near-cubic}

We now instantiate the ideal-chain reduction engine for Theorem~\ref{thm:near-cubic} using classical matrix multiplication ($\wmm = 3$) and our power-of-two variant of Neumaier--Stehl\'e's recursive lattice reduction~\cite{NeumaierStehle2016} (Appendix~\ref{app:ns}). Each ideal $\frakD$ carries invariants~(i)--(iii) of Section~\ref{sec:subroutines} (with no two-generator compression). At low degrees ($d^4 \le L$) we use the direct modulus $Q_p = Q = \ell^t > 2^{d+2}\ell$ ($E = 2\ell^t$, $Q_{\mathrm{eff}} = 1$); at high degrees ($d^4 > L$) we use the shared smooth modulus $Q_p = Q_0/\gcd(Q_0, p)$ ($E = 2\ell m_0 C_{\mathrm{sm}}$, $Q_{\mathrm{eff}} = Q_0$) of Lemma~\ref{lem:shared-modulus}.

\subsection{Pivoted Fraction-Free Elimination and Denominator-LCM Basis}
\label{sec:lcm-pivots}

At the start of each layer $d = 2m$, we compute $\det W$ and $\adj W$ from $A^{(0)} = [W \mid I_d]$ by \emph{pivoted} fraction-free Gauss--Jordan elimination~\cite{Bareiss1968} with parity $\varepsilon_{\mathrm{sgn}} = +1$ and $\pi_0 = 1$. At step $k \in \{1, \dots, d\}$, pick the first row $i \in \{k, \dots, d\}$ with $A^{(k-1)}_{i, k} \ne 0$, swap rows $i$ and $k$ across all $2d$ columns (negating $\varepsilon_{\mathrm{sgn}}$ if $i > k$), and set $\pi_k \coloneqq A^{(k-1)}_{k, k}$. Then update every nonpivot row $j \ne k$ and column $c \in \{k+1, \dots, 2d\}$ via
\[
 A^{(k)}_{j, c} \coloneqq \frac{\pi_k A^{(k-1)}_{j, c} - A^{(k-1)}_{j, k} A^{(k-1)}_{k, c}}{\pi_{k-1}},
\]
setting column $k$ to $\pi_k e_k$, diagonal entries $A^{(k)}_{j, j} = \pi_k$ ($j < k$), and leaving row $k$ unchanged.

Let $\Pi_k$ be the accumulated row permutation through step $k$, and block-partition $\Pi_k [W \mid I_d] = \bigl(\begin{smallmatrix} W_{11} & W_{12} \\ W_{21} & W_{22} \end{smallmatrix}\bigr)$ at its first $k$ rows and columns (so $W_{12}$ and $W_{22}$ include the augmented identity columns). By induction, $\pi_k = \det W_{11} \ne 0$ and
\[
 A^{(k)} = \pi_k \begin{pmatrix} I_k & W_{11}^{-1} W_{12} \\ 0 & W_{22} - W_{21} W_{11}^{-1} W_{12} \end{pmatrix}.
\]
Because the Schur complement in $W$ is nonsingular, a nonzero pivot exists at every step $k$. Every nonstructural entry in columns $c > k$ is a signed order-$k$ Cramer minor ($j \le k$) or order-$(k+1)$ bordered minor ($j > k$) of $\Pi_k [W \mid I_d]$. Sylvester's identity guarantees exact division by $\pi_{k-1}$, and Hadamard's inequality applied to the columns of $[W \mid I_d]$ (whose Euclidean norms are at most $\sqrt{d}, 1, \ell^{s/2}$ on the left and $1$ on the right) bounds every minor by $\sqrt{d}\,\ell^{d(d-1)/4} = 2^{O(dH)}$. At $k = d$, multiplying $\pi_d$ and the right half by $\varepsilon_{\mathrm{sgn}} = \det \Pi_d$ recovers $\det W$ and $\adj W$ in $\softO(d^4 H)$ bit operations. The monic minimal polynomial $F_{\eta_0}(Z) = Z^d - \sum_{j=0}^{d-1} c_j Z^j \in \Z[Z]$ follows from $c = (c_0, \dots, c_{d-1})^\top = (\adj W)[\eta_0^d]/\det W$ in $\softO(d^3 H)$, with $O(H)$-bit coefficients (as $|\tau(\eta_0)| < \ell$).

\begin{lemma}[Product basis via denominator-LCM pivots]
\label{lem:lcm-pivots}
Given $O(H)$-bit bases of $\frakB, \frakC$ and $S \in \frakI = \frakB\frakC$ with parent balance~\eqref{eq:balance}, a deterministic procedure using classical arithmetic constructs an integral $\Z$-basis $T^{(0)} = [T_1^{(0)}, \dots, T_d^{(0)}] \in \Z^{d\times d}$ of $\frakI$ in period coordinates with column height $\beta_0 \coloneqq \max\{2, \lceil\log_2 \max_i \|[T_i^{(0)}]\|_2\rceil\} = O(H)$ in $\softO(d^4 H)$ bit operations.
\end{lemma}

\begin{proof}
Since $S \in \frakI$, the power-basis lattice $\calL \coloneqq \frakI/S \subset \Q^d$ contains $\Z^d$ with index $J_{\calL} = [A : \Z[\eta_0]]\cdot[\frakI : SA] \le |\det W|\,|\Nm(S)| = 2^{O(dH)}$.

Using $\Nm(S)/S$ (Lemma~\ref{lem:subroutines}(a)) and $\adj W$, express all $B_i$ and $C_j/S$ in power coordinates with positive $O(dH)$-bit denominators, multiply all $d^2$ pairs $B_i(C_j/S) \bmod F_{\eta_0}(Z)$ via Kronecker substitution and fast monic remainder ($\softO(d^4 H)$), and replace each coordinate by its fractional part in $[0, 1)$. Together with the unit grid $I_d$, these $m_{\mathrm{gen}} = d^2$ generator columns span $\calL$ over $\Z$.

Maintain an active row set $R_{\mathrm{act}} \subseteq \{1, \dots, d\}$, at most $m_{\mathrm{gen}}$ generator columns supported on $R_{\mathrm{act}}$ in $[0, 1)$, and the active grid $\{e_i : i \in R_{\mathrm{act}}\}$:
\begin{enumerate}[label=\arabic*.]
 \item For each $i \in R_{\mathrm{act}}$, compute the lcm $\mu_i \ge 1$ of the reduced denominators in row $i$, and choose $i_0 \in R_{\mathrm{act}}$ maximizing $\mu_i$ (set $\mu_{\max} \coloneqq \mu_{i_0}$).
 \item If $\mu_{\max} = 1$, output the remaining grid columns $\{e_i : i \in R_{\mathrm{act}}\}$ and stop.
 \item Otherwise, initialize $v_{\mathrm{piv}} \coloneqq e_{i_0}$ (row-$i_0$ entry $\mu_{\max}/\mu_{\max}$). For each generator $g$ with nonzero row-$i_0$ entry $a/\mu_{\max}$, write the current row-$i_0$ entry of $v_{\mathrm{piv}}$ as $b/\mu_{\max}$, find integers $u_1, u_2$ with $u_1 b + u_2 a = \gamma = \gcd(b, a)$ ($|u_1|, |u_2| \le \mu_{\max}$), and set
 \[
  v'_{\mathrm{piv}} \coloneqq u_1 v_{\mathrm{piv}} + u_2 g,
  \qquad
  g' \coloneqq -\frac{a}{\gamma} v_{\mathrm{piv}} + \frac{b}{\gamma} g.
 \]
 Reduce all rows $i \in R_{\mathrm{act}} \setminus \{i_0\}$ of $v'_{\mathrm{piv}}$ and $g'$ modulo $1$ into $[0, 1)$, update $v_{\mathrm{piv}} \gets v'_{\mathrm{piv}}$, and retain $g'$ (whose row-$i_0$ entry is $0$) for the next stage.
 \item Freeze $v_{\mathrm{piv}}$, remove $i_0$ from $R_{\mathrm{act}}$, and recurse on the remaining rows.
\end{enumerate}
Initializing $v_{\mathrm{piv}} = e_{i_0}$ includes $\mu_{\max}$ in the gcd, so $\gcd(\mu_{\max}, a_1, \dots) = 1$ and the frozen pivot has row-$i_0$ entry $1/\mu_{\max}$. Every two-column step is unimodular over $\Z$ and preserves denominators dividing $\mu_i \le \mu_{\max}$ in each remaining row $i$, keeping numerators in $[0, \mu_{\max})$ ($O(1 + \ln \mu_{\max})$ bits). Projection onto row $i_0$ maps $\calL_{\mathrm{act}}/G_{\mathrm{act}}$ onto $((1/\mu_{\max})\Z)/\Z$ with kernel $\calL_{\mathrm{next}}/G_{\mathrm{next}}$, dividing the index by $\mu_{\max}$. Hence $\prod \mu_{\max} = J_{\calL}$ and $\sum(1 + \ln \mu_{\max}) \le d + \ln J_{\calL} = O(dH)$, giving total pivot cost $\softO(m_{\mathrm{gen}} d^2 H)$ (i.e.\ $\softO(d^4 H)$, or $\softO(d^3 H)$ when $m_{\mathrm{gen}} = d$).

The resulting $\Z$-basis $u^{(1)}, \dots, u^{(d)}$ of $\calL$ has coordinates in $[0, 1]^d$ and $O(dH)$-bit denominators. Forming $[S\eta_0^j]$ ($0 \le j < d$) and $T_i^{(0)} = \sum_{j=0}^{d-1} u^{(i)}_j (S\eta_0^j) \in \frakI$ takes $\softO(d^4 H)$ bit operations. By~\eqref{eq:parent-balance}, $|\tau(S)| < e M_{\mathrm{par}}^2$, so $|\tau(T_i^{(0)})| < e d M_{\mathrm{par}}^2 \ell^{d-1}$ and $\beta_0 = O(H)$.
\end{proof}

\subsection{Explicit-Basis Neumaier--Stehl\'e Reduction and Length Reset}
\label{sec:ns-reset}

\begin{lemma}[Short vector and length reset via Neumaier--Stehl\'e]
\label{lem:ns-reset}
Applying the power-of-two Neumaier--Stehl\'e reduction of Proposition~\ref{prop:ns-pow2} (Appendix~\ref{app:ns}) to $T^{(0)} \in \Z^{d\times d}$ ($d = 2^j \ge 2$), followed by a denominator-LCM reset, produces an integral $\Z$-basis $T = [T_1, \dots, T_d]$ of $\frakI = \frakB\frakC$ satisfying
\begin{equation}
\label{eq:ns-reset-basis}
 \max_{1 \le i \le d} \Trnorm{T_i} \le \Gamma_2 M_{\mathrm{par}},
 \qquad
 \Gamma_2 \coloneqq e^{1/2} d 2^d \ell^{3/2},
\end{equation}
in $\softO(d^4 H \kNS)$ bit operations, where $\ln \kNS = O\bigl(\sqrt{\ln(2d)\,\ln\ln(4dH)}\bigr)$.
\end{lemma}

\begin{proof}
Since $\frakI = (\frakD_1\frakD_2)\bar s$ has $|\det T^{(0)}| = [A : \frakI] = |\Nm(s)|$ and height $\beta_0 = O(H)$, Proposition~\ref{prop:ns-pow2} runs in $\softO(d^4 H \kNS)$ bit operations (with $\ln\kNS = O(\sqrt{\ln(2d)\,\ln\ln(4dH)})$) and outputs a reduced basis of $\frakI$ whose first column $v_1 \in \frakI \setminus \{0\}$ obeys $\|[v_1]\|_2 < 2(4/3)^{(d-1)/4} |\Nm(s)|^{1/d}$. Setting $x \coloneqq v_1/\bar s \in \frakD_1\frakD_2 \setminus \{0\}$,~\eqref{eq:trace-bounds} and~\eqref{eq:parent-balance} give
\begin{equation}
\label{eq:ns-short}
 \Trnorm{x} \le e\, |\Nm(s)|^{-1/d}\sqrt{\ell}\,\|[v_1]\|_2 < 2 e\left(\frac{4}{3}\right)^{(d-1)/4}\sqrt{\ell} < 2^d \ell
\end{equation}
for all $d \ge 2$ and $\ell \ge 3$ (at $d = 2, \ell = 3$, $2e(4/3)^{1/4}\sqrt{3} < 10.2 < 12$, and the ratio to $2^d\ell$ shrinks with $d$ and $\ell$).

The vector $v_1$ has $O(H)$-bit coordinates and $v_1 A \subset \frakI$ has index $[\frakI : v_1 A] = |\Nm(x)| \le (\Trnorm{x}/\sqrt{d})^d = 2^{O(dH)}$. Expressing $T_i^{(0)}$ relative to $\{v_1\eta_j\}$ via Lemma~\ref{lem:subroutines}(a) ($\softO(d^4 H)$), running the pivot routine of Lemma~\ref{lem:lcm-pivots} with $m_{\mathrm{gen}} = d$ ($\softO(d^3 H)$), and reconstructing $T_i = \sum_{j=0}^{d-1} w^{(i)}_j (v_1\eta_j)$ ($\softO(d^4 H)$) yields a $\Z$-basis $T$ of $\frakI$ with coordinates $w^{(i)} \in [0, 1]^d$. Writing $u'_i = T_i/\bar s = x \sum_{j=0}^{d-1} w^{(i)}_j \eta_j$, we get $\Trnorm{u'_i} \le d\sqrt{\ell}\,\Trnorm{x} < d 2^d \ell^{3/2}$, and $|\tau(\bar s)| < e^{1/2} M_{\mathrm{par}}$ gives~\eqref{eq:ns-reset-basis}.
\end{proof}

Define the layer-wide reset scale $M_* \coloneqq 2^{15 d + 3 h_{\mathrm{ch}}} Q_{\mathrm{eff}} \ell^2$. For all $d \ge 2$, $(\frac{d}{2} + 1) e^{1/2} d 2^d < 2^{15 d - 10}$, so $M_*$ satisfies~\eqref{eq:Mstar-cond} for $\Gamma = \Gamma_2$. Since $h_{\mathrm{ch}} \le d$ at high degrees ($d^4 > L$) for $L \ge L_0$ (Lemma~\ref{lem:cutoff}), we have $\log_2 M_* = O(H)$ in both regimes. Invoking Lemma~\ref{lem:balanced-star} on $T$ completes the balanced star selection, writeback, and modular updates within $\softO(d^4 H \kNS)$ short-integer bit operations per node (plus $\softO(d^2 L)$ mod $N$), fixing $C_0$ in $H$ from these layer-wide bounds.

At the endpoint $\frakD_{\mathrm{end}} = zA$, running Proposition~\ref{prop:ns-pow2} once on the stored explicit basis matrix $B \in \Z^{d\times d}$ of $\frakD_{\mathrm{end}}\bar a_*$ ($|\det B| = |\Nm(a_*)|$, height $O(H)$, cost $\softO(d^4 H \kNS)$) returns a nonzero element $W_1 \in \frakD_{\mathrm{end}}\bar a_*$ (the first column of the reduced basis). Writing $x \coloneqq W_1/\bar a_* \in zA$,~\eqref{eq:balance} gives $|\Nm(a_*)|^{1/d}/|\tau(\bar a_*)| < e^{1/2}$, so
\[
 \Trnorm{x} \le 2 e^{1/2}\left(\frac{4}{3}\right)^{(d-1)/4}\sqrt{\ell} < 2^d \ell < \frac{Q_p}{2},
\]
which is the input required by Lemma~\ref{lem:centered-recovery}.

\subsection{Algorithm~1 and Proof of Theorem~\ref{thm:near-cubic}}
\label{sec:algo1}

\begin{algbox}{Near-cubic deterministic primality test under GRH}{alg:near-cubic}
\noindent\textbf{Input:} Integer $N \ge 2$ of bit length $L = b(N)$.\quad
\textbf{Output:} \PRIME{} or \COMPOSITE{}.
\begin{enumerate}[label=\arabic*:, ref=\arabic*, leftmargin=2.2em, itemsep=1.5pt, topsep=3pt]
 \item \textbf{if} $N = 2$ \textbf{then return} \PRIME; \textbf{if} $2 \mid N$ \textbf{then return} \COMPOSITE.
 \item \textbf{if} $L < L_0$ (Lemma~\ref{lem:cutoff}) \textbf{then} decide primality by trial division up to $\lfloor\sqrt{N}\rfloor$ and \textbf{return}.
 \item \textbf{if} $N$ is a $j$-th power for any prime exponent $j \le L$ (by binary search on $2 \le a \le 2^{\lceil L/j\rceil}$) \textbf{then return} \COMPOSITE.
 \item Set $u \gets b(L - 1)$, $X \gets Lu^{12}$, $v \gets b(2u - 1)$, $k_{\mathrm{sh}} \gets \lfloor\sqrt{\lfloor u/v\rfloor}\rfloor$. Compute $A_{\mathrm{pre}} \gets \lfloor(16^{k_{\mathrm{sh}}} L^{k_{\mathrm{sh}}+16})^{1/k_{\mathrm{sh}}}\rfloor$ and $m_{\mathrm{top}} \gets \lceil(L^{k_{\mathrm{sh}}-16})^{1/(2k_{\mathrm{sh}})}\rceil u^4$ by integer binary search.
 \item Run strong Miller tests for $2 \le a \le \min(N - 1, A_{\mathrm{pre}})$ (\textbf{return} \COMPOSITE{} on any witness), then batch trial division by primes $r \le X$ (\textbf{return} \PRIME{} if $r = N$ else \COMPOSITE{} on a zero residue).
 \item \textbf{for} $m = 1, 2, 4, \dots$ until first reaching $m \ge m_{\mathrm{top}}$ \textbf{do}:
 \item \quad Set $d \gets 2m$. Run Lemma~\ref{lem:conductor} up to $Y_{\mathrm{cond}}(d, N)$; \textbf{if} $\ell \mid N$ \textbf{then return} \COMPOSITE.
 \item \quad Build the period table, Stickelberger element $\theta$, and list of split primes $p \in [X/2, X]$ ($p \ne \ell$).
 \item \quad Compute $W$, $\det W$, $\adj W$, $F_{\eta_0}(Z)$ by pivoted Bareiss (Section~\ref{sec:lcm-pivots}); \textbf{if} $\gcd(|\det W|, N) > 1$ \textbf{then return} \COMPOSITE; compute $(\det W)^{-1} \bmod N$ via extended gcd and reduce $(\det W)^{-1}\adj W$ and $F_{\eta_0}(Z)$ modulo $N$.
 \item \quad \textbf{if} $d^4 \le L$ \textbf{then} set $Q \gets \ell^t > 2^{d+2}\ell$ (minimal $t$), $E \gets 2\ell^t$, $Q_{\mathrm{eff}} \gets 1$.
 \item \quad \textbf{else} set $D_{\mathrm{sh}} \gets d + b(2\ell X - 1)$, $B_{\mathrm{sh}} \gets b(2\ell D_{\mathrm{sh}} - 1)$, $Y_{\mathrm{sm}} \gets \lfloor(D_{\mathrm{sh}}^{2k_{\mathrm{sh}}+8})^{1/k_{\mathrm{sh}}^2}\rfloor$, $Y_{\mathrm{sh}} \gets \lceil(D_{\mathrm{sh}}^{4k_{\mathrm{sh}}+8})^{1/k_{\mathrm{sh}}}\rceil B_{\mathrm{sh}}^{10}$, run Lemma~\ref{lem:shared-modulus} to get $(E, Q_0)$ (returning \COMPOSITE{} if $r \mid N$), and set $Q_{\mathrm{eff}} \gets Q_0$.
 \item \quad Set $h_{\mathrm{ch}} \gets 2b(\ell) + 2b(E)$ and $M_* \gets 2^{15 d + 3 h_{\mathrm{ch}}} Q_{\mathrm{eff}} \ell^2$.
 \item \quad \textbf{for each} split prime $p \in [X/2, X]$ ($p \ne \ell$) \textbf{do}:
 \item \quad\quad Set $Q_p \gets Q$ if $d^4 \le L$ else $Q_0/\gcd(Q_0, p)$. Prepare leaves $\frakD_k$ (Lemma~\ref{lem:leaves}) and evaluate $\frakD_{\mathrm{end}} = (U_p)^E$ by Horner's rule and binary powering.
 \item \quad\quad At each product node: compute $T^{(0)}$ (Lemma~\ref{lem:lcm-pivots}), reset to $T$ via the power-of-two Neumaier--Stehl\'e reduction (Lemma~\ref{lem:ns-reset}), and update star, basis, and residues via Lemma~\ref{lem:balanced-star} (returning \COMPOSITE{} on a proper factor).
 \item \quad\quad Reduce the stored endpoint basis $B$ via Proposition~\ref{prop:ns-pow2} (Appendix~\ref{app:ns}) to get $W_1$; recover $z \bmod NA$ via Lemma~\ref{lem:centered-recovery} (returning \COMPOSITE{} on a proper factor); test~\eqref{eq:frobenius} (Lemma~\ref{lem:frobenius}(iii)) and \textbf{if} it fails \textbf{then return} \COMPOSITE.
 \item \textbf{return} \PRIME.
\end{enumerate}
\end{algbox}

\begin{table}[!htbp]
\centering
\small
\caption{Cost breakdown of Algorithm~\ref{alg:near-cubic} (Theorem~\ref{thm:near-cubic}), verified in Appendix~\ref{app:costs}. Here $F = \sqrt{\ln L\,\ln\ln L}$ and $\ln\kNS \le K_{\mathrm{NS}} F$.}
\label{tab:cost-near-cubic}
\begin{tabularx}{\textwidth}{@{}Yl@{}}
\toprule
Operation & Worst-case bit complexity \\
\midrule
Perfect-power check and strong Miller prefix (Lines~3--5) & $L^3\exp\bigl((16 + o(1)) F\bigr)$ \\
Frobenius congruences~\eqref{eq:frobenius} (Line~16) & $\softO(L^3)$ \\
Conductor search, period table, and pivoted Bareiss $W$ (Lines~7--9) & $L^3\exp\bigl((-16 + o(1)) F\bigr)$ \\
Shared smooth modulus sieve (Line~11) & $L^3\exp\bigl((-40 + o(1)) F\bigr)$ \\
Leaves, short ideal chains, and final reductions (low / high) & $L^{9/4}\exp(O(F))$ / $L^3\exp\bigl((K_{\mathrm{NS}} - 31 + o(1)) F\bigr)$ \\
Mod-$N$ propagation, endpoint division, and basis change (Lines~15--16) & $L^{5/2}\exp(O(F))$ \\
\bottomrule
\end{tabularx}
\end{table}

\begin{proof}[Proof of Theorem~\ref{thm:near-cubic}]
We trace correctness first and then bit complexity. Below the effective cutoff $L_0$ of Lemma~\ref{lem:cutoff}, Line~2 decides primality by trial division in $O(1)$ time. Assume now $L \ge L_0$, and write $\xi = 8/k_{\mathrm{sh}}$ and $\eta = 1/2 - \xi = (k_{\mathrm{sh}} - 16)/(2 k_{\mathrm{sh}})$. The integer roots in Line~4 give $A_{\mathrm{pre}} = \lfloor 16 L^{2-2\eta}\rfloor$ and $m_{\mathrm{top}} = \lceil L^\eta\rceil u^4$, so setting $\kappa_0 \coloneqq L^\eta \le \sqrt{L}/u^5$ satisfies the prefix and degree bounds of Lemma~\ref{lem:cutoff}(a)--(b). Every checked norm, $|\det W|$, and modulus sieve bound $R_{\mathrm{sh}}$ lies strictly below $N$; the conductor search (Line~7) succeeds by Lemma~\ref{lem:conductor}; and at high degrees ($d^4 > L$), Lemma~\ref{lem:shared-modulus} supplies a valid shared smooth modulus $Q_0$ and exponent $E = 2\ell m_0 C_{\mathrm{sm}}$ (or returns a proper prime factor of $N$).

Along each ideal chain (Lines~14--15), Lemma~\ref{lem:leaves} builds the bit-sliced leaves $\frakD_k$, while Lemmas~\ref{lem:lcm-pivots}, \ref{lem:ns-reset}, and~\ref{lem:balanced-star} maintain invariants~(i)--(iii) at every product node with $O(H)$-bit coordinates. At the endpoint $\frakD_{\mathrm{end}} = (U_p)^E = zA$, the explicit-basis reduction in Line~16 yields $W_1 \in \frakD_{\mathrm{end}}\bar a_*$ with $\Trnorm{W_1/\bar a_*} < 2^d\ell < Q_p/2$, so Lemma~\ref{lem:centered-recovery} recovers $z \equiv U_p^E \pmod{NA}$ (or detects a proper factor of $N$). Every prime $N$ therefore passes Lines~1--16 by Lemma~\ref{lem:frobenius}(ii) and returns \PRIME. Conversely, any composite surviving Lines~1--16 has $\omega(N) < \kappa_0$ by Lemma~\ref{lem:prefix}, visits every power of two up to the first power of two at least $m_{\mathrm{top}} \ge \kappa_0 u^4$, and obeys $m\ln E_m \le L/u^2$ at every layer by Lemma~\ref{lem:cutoff}(b), violating Corollary~\ref{cor:matching-contradiction} (with $C_E = 1$).

For bit complexity, each row of Table~\ref{tab:cost-near-cubic} is verified in Appendix~\ref{app:costs}. Summing over the $O(\log L)$ layers yields $L^3\exp\bigl((\max\{16, K_{\mathrm{NS}} - 31\} + o(1)) F\bigr) = L^3\exp\bigl(O(\sqrt{\ln L\,\ln\ln L})\bigr)$, which is $o(L^{3+\varepsilon})$ for every fixed $\varepsilon > 0$.
\end{proof}

\section{Proof of Theorem~\ref{thm:soft-cubic}: Soft-Cubic Algorithm via \texorpdfstring{$\OLR$}{O\_LR}}
\label{sec:proof-soft-cubic}

We now instantiate the ideal-chain reduction engine for Theorem~\ref{thm:soft-cubic} using the direct modulus $Q = \ell^t$ ($E = 2Q$, $Q_{\mathrm{eff}} = 1$) at every degree layer. Alongside invariants~(i)--(iii) of Section~\ref{sec:subroutines}, each scaled integral representative $\frakB = \frakD\bar a_{\frakD}$ carries a two-generator representation $\frakB = (b_1, b_2)_A$ where $b_1 = a_{\frakD}\bar a_{\frakD}$ is the anchor and $b_2/b_1$ lies in the unit box $[0, 1)^d$ in period coordinates (satisfied by the empty chain $(1, 0)_A$ and the leaves $(p^2, y_k)_A$ of Lemma~\ref{lem:leaves}).

\subsection{Short Four-Generator Kernels and Unified Projection Isolation}
\label{sec:syzygy}

\begin{lemma}[Short integer kernel of a four-generator product]
\label{lem:syzygy}
Let $\frakB = \frakD_1 \bar a_1 = (b_1, b_2)_A$ and $\frakC = \frakD_2 \bar a_2 = (c_1, c_2)_A$ be scaled integral representatives of polarized fractional ideals $\frakD_1, \frakD_2$, where $b_1 = a_1\bar a_1$ and $c_1 = a_2\bar a_2$ are the anchors (so $(b_1) = \frakB\bar\frakB$ and $(c_1) = \frakC\bar\frakC$), with stored $O(H)$-bit bases and unit-box generator ratios $b_2/b_1, c_2/c_1 \in [0, 1)^d$. Let $G : A^4 \to A$ have period matrix
\[
 G = \bigl[\, \Mat(b_1 c_1)\ \ \Mat(b_1 c_2)\ \ \Mat(b_2 c_1)\ \ \Mat(b_2 c_2) \,\bigr] \in \Z^{d \times 4d},
\]
formed by horizontally concatenating four $d\times d$ multiplication matrices, with image $\frakI = \frakB\frakC$. Then $\operatorname{rank}\ker_\Z(G) = 3d$ and $\lambda_{3d}(\ker_\Z(G)) \le 2^{O(H)}$.
\end{lemma}

\begin{proof}
Set $\fraka \coloneqq (b_2)\frakB^{-1} \subset A$. From $(b_1) = \frakB\bar\frakB$ and $(b_1, b_2)_A = \frakB$, cancelling $\frakB$ gives $\bar\frakB + \fraka = A$. If $b_2 \ne 0$, then at every prime ideal $\frakq$, $v_{\frakq}(b_2/b_1) = v_{\frakq}(\fraka) - v_{\frakq}(\bar\frakB)$ with at least one term zero, so $v b_2 / b_1 \in A$ if and only if $v \in \bar\frakB$. Thus $\ker_A(b_1, b_2) = \{(-v b_2/b_1,\, v) : v \in \bar\frakB\}$ (also valid when $b_2 = 0$, as $\bar\frakB = A$). Identically, $\ker_A(c_1, c_2) = \{(-v c_2/c_1,\, v) : v \in \bar\frakC\}$.

Write $G(x_1, x_2, x_3, x_4) = b_1 y_1 + b_2 y_2$ with $y_1 = c_1 x_1 + c_2 x_2$ and $y_2 = c_1 x_3 + c_2 x_4$. Using the stored short bases of $\bar\frakC$ and $\bar\frakB$, the vectors $(-v c_2/c_1, v, 0, 0)$ and $(0, 0, -v c_2/c_1, v)$ ($v \in \bar\frakC$) map to $(y_1, y_2) = (0, 0)$, while $(-v b_2/b_1, 0, v, 0)$ ($v \in \bar\frakB$) maps to $y_2 = c_1 v$ spanning the rank-$d$ sublattice $c_1\bar\frakB \subset \frakC$. These $3d$ integer kernel relations are linearly independent, and because $b_2/b_1, c_2/c_1 \in [0, 1)^d$ have trace norm at most $\sqrt{d\ell}$, all $3d$ relations have norm $2^{O(H)}$.
\end{proof}

We extract reduced image and kernel bases of any full-row-rank $G \in \Z^{d\times a}$ ($a = 4d$ for ideal products; $a = 2d + 1$ for unit indicators) by embedding $G$ into one square integer matrix.

\begin{lemma}[Projection isolation in $\calM_{a+d}$]
\label{lem:projection-isolation}
Let $G \in \Z^{d\times a}$ ($d < a$ with $a + d = O(H)$) have full row rank $d$ and $O(H)$-bit entries, and set $\kappa_{\mathrm{ker}} \coloneqq a - d$. Suppose $\lambda_{\kappa_{\mathrm{ker}}}(\ker_\Z(G)) \le R_1 = 2^{O(H)}$. Let $\beta \coloneqq 2^{c_0(a+d)}$ dominate the successive-minima and forward-spread factors of both textbook LLL and $\OLR$ (for a fixed integer $c_0 \ge \max(c_{\mathrm{LR}}, 1)$). Let $K_1, K_2$ be the least powers of two exceeding computable $2^{O(H)}$ integer upper bounds on the right-hand sides of
\[
 K_1 > \max(\ell,\ \beta R_1),
 \qquad
 K_2 > \max\!\bigl(1,\ 2 K_1 \|G\|_2,\ 2\beta R_2 \max(1, K_1 \|G\|_2)\bigr),
\]
where $R_2 = 2^{O(H)}$ bounds the Euclidean norms of $\binom{K_1 G e_j}{e_j}$ ($1 \le j \le a$), and set
\begin{equation}
\label{eq:M-square}
 \calM_{a+d} \coloneqq \begin{pmatrix} K_1 G & K_2 I_d \\ I_a & 0 \end{pmatrix} \in \Z^{(a+d)\times (a+d)},
\end{equation}
with block sizes $d\times a$, $d\times d$, $a\times a$, and $a\times d$. Then $\calM_{a+d}$ has $O(H)$-bit entries, $\sigma_{\min}(\calM_{a+d}) \ge 1/4$, and $\log_2 \kcol(\calM_{a+d}) = O(H)$. Moreover, for any $U \in \GL_{a+d}(\Z)$ whose output $C = \calM_{a+d} U$ has QR factorization $C = Q_C R$ (with $Q_C$ orthogonal and $R$ upper triangular with positive diagonal entries $r_i = R_{ii}$) satisfying $r_i \le \beta \lambda_i(\calL(\calM_{a+d}))$ for all $i$, partitioning the columns of $U$ as $\binom{x_i}{w'_i}$ guarantees that:
\begin{enumerate}[label=(\roman*)]
 \item the first $a$ columns have $w'_i = 0$ and span the sublattice $\{w' = 0\}$;
 \item the first $\kappa_{\mathrm{ker}}$ top blocks $x_1, \dots, x_{\kappa_{\mathrm{ker}}}$ form a $\Z$-basis of $\ker_\Z(G)$;
 \item $t_j \coloneqq G x_{\kappa_{\mathrm{ker}} + j}$ ($1 \le j \le d$) form a $\Z$-basis of $\operatorname{im}_\Z(G) = \{Gu : u \in \Z^a\}$.
\end{enumerate}
\end{lemma}

\begin{proof}
Since $\calM_{a+d}^{-1}(v_1, v_2) = (v_2, (v_1 - K_1 G v_2)/K_2)$ and $K_2 \ge \max(1, 2 K_1 \|G\|_2)$, $\|\calM_{a+d}^{-1}\|_2 \le 5/2 < 4$, so $\sigma_{\min}(\calM_{a+d}) \ge 1/4$ and $\kcol(\calM_{a+d}) \le 4\|\calM_{a+d}\|_2 = 2^{O(H)}$.

If $i \le a$ were the first column with $w'_i \ne 0$, projecting column $i$ of $C$ off the preceding columns leaves $w'_i \in \Z^d \setminus \{0\}$ fixed, giving $(K_1 G\tilde x + K_2 w'_i,\, \tilde x)$ for some $\tilde x \in \R^a$. Either $\|\tilde x\|_2 > K_2 / (2\max(1, K_1\|G\|_2))$ or $\|K_1 G\tilde x + K_2 w'_i\|_2 \ge K_2/2$; both yield $r_i > \beta R_2 \ge \beta \lambda_a \ge \beta \lambda_i$, a contradiction. Thus $w'_1 = \cdots = w'_a = 0$. Similarly, if $i \le \kappa_{\mathrm{ker}}$ were the first column with $G x_i \ne 0$, its projection has top block $K_1 G x_i \ne 0$, giving $r_i \ge K_1 > \beta R_1 \ge \beta \lambda_i$, a contradiction. Since any prefix of a unimodular basis is primitive, the first $a$ columns span $\{w' = 0\}$, the first $\kappa_{\mathrm{ker}}$ columns span $\ker_\Z(G)$, and passing to the quotient proves~(iii).
\end{proof}

We reduce $\calM_{a+d}$ using textbook exact-integer LLL~\cite[Proposition~1.26]{LenstraLenstraLovasz1982} (parameter $3/4$, cost $\softO(d^5 H^2)$) when $d^4 \le L$, and $\OLR$ (cost $O(d^4\operatorname{polylog}(2d))$) when $d^4 > L$. For textbook LLL, size reduction and Lov\'asz forward spread $r_i/r_j \le 2^{(j-i)/2}$ give $\log_2 \kcol(C) = O(d)$. In both regimes, $\|C_i\|_2 \le \kcol(C) r_i \le 2^{O(H)}$ and $\|\calM_{a+d}^{-1}\|_2 \le 4$ keep the entries of $U$ within $O(H)$ bits.

\subsection{Quotient Metric Bounds and Constant Ordering}
\label{sec:quotient-metric}

Apply Lemma~\ref{lem:projection-isolation} to $G = [\,\Mat(b_1 c_1)\ \ \Mat(b_1 c_2)\ \ \Mat(b_2 c_1)\ \ \Mat(b_2 c_2)\,] \in \Z^{d\times 4d}$ ($a = 4d$, $\kappa_{\mathrm{ker}} = 3d$). Let $T = [[T_1], \dots, [T_d]] \in \Z^{d\times d}$ be the resulting basis matrix of $\frakI = \frakB\frakC$ (with $[T_j] = G x_{3d+j}$ for $1 \le j \le d$) and $R_{\mathrm{mid}}$ the middle $d\times d$ principal diagonal subblock of $R$ in the QR factorization $C_{\mathrm{red}} = \calM_{5d} U = Q_{\mathrm{red}} R$.

\begin{lemma}[Quotient metric bounds]
\label{lem:quotient-metric}
There exist effective constants $C_2$ (depending only on $c_0$) and $C_{\mathrm{b}}$ (depending only on $c_0$ and $C_{\mathrm{out}}$) such that:
\begin{enumerate}[label=(\roman*)]
 \item $\Trnorm{T_1/\bar s} \le 2^{C_2 d}\sqrt{\ell}$;
 \item $\max_{1 \le i \le d} \Trnorm{T_i} \le \Gamma_1 M_{\mathrm{par}}$ where $\Gamma_1 \coloneqq 2^{C_{\mathrm{b}} d\, b(2d)} \ell^{3/2}$, and $\|T^{-1}\|_2 \le 2^{C_{\mathrm{b}} d\, b(2d)}$.
\end{enumerate}
\end{lemma}

\begin{proof}
Projecting $(K_1 [y], z)$ ($[y] = Gz$ for $y \in \frakI$, $z \in \Z^{4d}$) off the $3d$-dimensional kernel subspace yields the quotient norm
\[
 q(y)^2 \coloneqq K_1^2 \|[y]\|_2^2 + \min_{\substack{\tilde z \in \R^{4d} \\ G\tilde z = [y]}} \|\tilde z\|_2^2.
\]
Using the real lift $\tilde z_0 = ([y/S], 0, 0, 0)$ with $|\tau(S)| > e^{-1} M_{\mathrm{par}}^2 \ge e^{-1}$ and~\eqref{eq:trace-bounds} gives $\|[y/S]\|_2 \le e\sqrt{\ell}\|[y]\|_2$. Since $K_1 > \ell$, we obtain $K_1\|[y]\|_2 \le q(y) \le (1 + e) K_1\|[y]\|_2$.

(i) The diagonal entries $r_{3d+1}, \dots, r_{4d}$ of $R_{\mathrm{mid}}$ have product equal to the $q$-covolume of $\frakI$, which is at most $((1 + e)K_1)^d |\Nm(s)|$ since $\Nm(\frakD_1\frakD_2) = 1$. Forward spread $r_{3d+1} \le \beta r_{3d+j}$ gives $r_{3d+1} \le (1 + e)\beta K_1 |\Nm(s)|^{1/d}$, hence $\|[T_1]\|_2 \le (1 + e)\beta |\Nm(s)|^{1/d}$. Combining~\eqref{eq:trace-bounds} with $|\Nm(s)|^{1/d}/|\tau(\bar s)| < e$ from~\eqref{eq:parent-balance} yields $\Trnorm{T_1/\bar s} \le e(1 + e)\beta\sqrt{\ell} \le 2^{C_2 d}\sqrt{\ell}$ (e.g.\ $C_2 = 5c_0 + 2$).

(ii) Among the $d$ independent elements $T_1 \eta_j \in \frakI$, at least one has a nonzero $d$-th coordinate in $T$, so $r_{4d} \le (1 + e) K_1 \max_j \Trnorm{T_1\eta_j} \le K_1 M_{\mathrm{par}}\, 2^{O_{c_0}(d)}\ell$. Forward spread bounds all $r_{3d+j} \le \beta r_{4d}$. Because $R_{\mathrm{mid}}$ and $R_{\mathrm{mid}}^{-1}$ are principal blocks of $R$ and $R^{-1}$, $\log_2 \kcol(R_{\mathrm{mid}}) \le \log_2 \kcol(C_{\mathrm{red}}) \le O_{C_{\mathrm{out}}}(d\log_2(2d))$, bounding every column norm of $R_{\mathrm{mid}}$ by $\kcol(R_{\mathrm{mid}}) r_{3d+j}$ and giving $\Trnorm{T_j} \le \Gamma_1 M_{\mathrm{par}}$. Finally, $r_{3d+1} \ge K_1$ and forward spread give $r_{3d+j} \ge K_1/\beta$, so $\|T v\|_2 \ge \|R_{\mathrm{mid}} v\|_2 / ((1+e)K_1) \ge \|v\|_2 / ((1+e)\beta\kcol(R_{\mathrm{mid}}))$, bounding $\|T^{-1}\|_2$.
\end{proof}

\begin{remark}[Acyclic order of effective constants]
\label{rem:constants}
Given upper bounds $\widehat c_{\mathrm{LR}} \ge c_{\mathrm{LR}}$ and $\widehat C_{\mathrm{out}} \ge C_{\mathrm{out}}$ on the constants of Definition~\ref{def:olr}, set $c_0 \coloneqq \max(1, \lceil\widehat c_{\mathrm{LR}}\rceil)$ and fix integer upper bounds for $C_2$ and $C_{\mathrm{b}}$ in Lemma~\ref{lem:quotient-metric} (from $c_0$ and $\widehat C_{\mathrm{out}}$). Next, pick the smallest positive integer $t$ with $Q = \ell^t > 2^{C_2 d + 2}\ell$ (an exact integer comparison), set $E = 2Q$ and $h_{\mathrm{ch}} \coloneqq 2b(\ell) + 2b(E)$, and fix an integer $C$ (from $c_0, \widehat C_{\mathrm{out}}$) so that $M_* \coloneqq 2^{C d\, b(2d) + 3 h_{\mathrm{ch}}}\,\ell^2$ satisfies~\eqref{eq:Mstar-cond} with $\Gamma = \Gamma_1$. Lemma~\ref{lem:balanced-star} then bounds all updated node heights in terms of these layer parameters, fixing an integer $C_0$ in $H = C_0(d\, b(d\ell) + b(X))$ and hence the input-height constant $C_{\mathrm{in}}$ passed to $\OLR$ at high degrees ($d^4 > L$, where $H = O(d\log_2(2d))$).
\end{remark}

At each product node, we apply Lemma~\ref{lem:balanced-star} (direct case) to $T$ to select $T_*$, recover $B'_1, \dots, B'_d$ and $a'$ via Stage~1 of Lemma~\ref{lem:subroutines}(c) (sizing the CRT cap $2^{C_{\mathrm{crt}} H}$ to cover $B'_i$, $a'$, and the upcoming $O(H)$-bit generator $y^{(0)}$ below, while retaining the prime pool and mod-$r_j$ LU factorizations of $\Mat(S)$), and form the conjugate basis $V_{\frakJ} \coloneqq [\bar B'_1, \dots, \bar B'_d]$ of $\bar\frakJ$. Because $\bar B'_i = \bar T_i T_* / \bar S$ (with $\bar S = S$ and $|\tau(T_*/\bar S)| = \Theta(M_*/M_{\mathrm{par}})$), Lemma~\ref{lem:quotient-metric} yields $\|V_{\frakJ}\|_2, \|V_{\frakJ}^{-1}\|_2 \le 2^{O(H)}$.

\subsection{Four-Call Local Unit Indicator and Two-Generator Compression}
\label{sec:2gen}

\begin{lemma}[Local unit indicator in $A/\bar\frakJ$]
\label{lem:unit-indicator}
Let $V_{\frakJ} \in \Z^{d\times d}$ be the recovered basis of $\bar\frakJ$ with $\|V_{\frakJ}\|_2, \|V_{\frakJ}^{-1}\|_2 \le 2^{O(H)}$, and let $r_0 = O(dH)$ satisfy $r_0 > \log_2 \Nm(a')$. Given an $O(H)$-bit element $h_0 \in A$, compute $b \equiv h_0^{r_0} \pmod{\bar\frakJ}$ and $g \equiv b^2 \pmod{\bar\frakJ}$, reduced to the fundamental box of $V_{\frakJ}$. Then:
\begin{enumerate}[label=(\roman*)]
 \item $gz \equiv b \pmod{\bar\frakJ}$ has a solution $z \in A$, and $\phi(h_0) \coloneqq bz \bmod \bar\frakJ$ is independent of $z$, equaling $1 \pmod{\frakq^v}$ if $v_{\frakq}(h_0) = 0$ and $0 \pmod{\frakq^v}$ if $v_{\frakq}(h_0) > 0$ at every primary factor $\frakq^v \parallel \bar\frakJ$;
 \item applying Lemma~\ref{lem:projection-isolation} to $G_0 \coloneqq [\,\Mat(g)\ \ V_{\frakJ}\ \ -[b]\,] \in \Z^{d\times (2d+1)}$ (block widths $d, d, 1$, embedded in $\calM_{3d+1}$) computes a fundamental-box representative of $\phi(h_0)$ in one lattice-reduction call plus $\softO(d^3 H)$ bit operations.
\end{enumerate}
\end{lemma}

\begin{proof}
If $\bar\frakJ = A$, $A/\bar\frakJ = 0$ and~(i) holds vacuously. Otherwise, every prime-power exponent in $\bar\frakJ$ satisfies $v \le \log_2 \Nm(\bar\frakJ) = \frac{1}{2}\log_2 \Nm(a') < r_0$. At $\frakq^v \parallel \bar\frakJ$, if $v_{\frakq}(h_0) > 0$ then $b \equiv g \equiv 0$, giving $bz \equiv 0$; if $v_{\frakq}(h_0) = 0$ then $b$ and $g = b^2$ are units, so $z \equiv b^{-1}$ solves $gz \equiv b$ and $bz \equiv 1$. CRT proves~(i). Computing $b$ and $g$ takes $O(\log r_0)$ multiplications and box reductions $v \gets v - V_{\frakJ}\lfloor V_{\frakJ}^{-1} v\rfloor$ via Lemma~\ref{lem:subroutines}(b) (reusing a single lifted inverse $Y_{\mathrm{inv}}$ of $V_{\frakJ}$ across all $O(\log r_0)$ reductions and all four unit indicators, costing $\softO(d^3 H)$).

For~(ii), let $z_0 \in A$ be a fundamental-box solution to $g z_0 \equiv b \pmod{\bar\frakJ}$. The $d + 1$ independent kernel vectors $((V_{\frakJ})_i, -V_{\frakJ}^{-1}\Mat(g)(V_{\frakJ})_i, 0)$ ($1 \le i \le d$) and $([z_0], V_{\frakJ}^{-1}[b - g z_0], 1)$ lie in $\ker_\Z(G_0)$ and have norm $2^{O(H)}$. Reducing $\calM_{3d+1}$ (via LLL for $d^4 \le L$ or $\OLR$ for $d^4 > L$) yields a $\Z$-basis $u^{(1)}, \dots, u^{(d+1)}$ of $\ker_\Z(G_0)$ with $O(H)$-bit entries whose last coordinates $t_1, \dots, t_{d+1}$ have $\gcd = 1$. Picking a nonzero $t_j$ as anchor and running extended gcd over $i \ne j$ while reducing non-anchor multipliers modulo $|t_j|$ gives $O(H)$-bit integers $c_i$ with $\sum_i c_i t_i = 1$. The first $d$ coordinates of $\sum_i c_i u^{(i)}$ give $[z]$, and reducing $bz$ modulo $V_{\frakJ}$ returns $\phi(h_0)$.
\end{proof}

Applying Lemma~\ref{lem:unit-indicator} to $b_1, \bar b_2, c_1, \bar c_2$, we form the fundamental-box representatives modulo $V_{\frakJ}$
\[
 f_{\frakB} \coloneqq 1 - (1 - \phi(b_1))(1 - \phi(\bar b_2)) \bmod \bar\frakJ,
 \qquad
 g_{\frakB} \coloneqq f_{\frakB} b_1 + (1 - f_{\frakB}) b_2,
\]
and analogously $f_{\frakC}, g_{\frakC}$ (all of $O(H)$ bits). Stage~2 of Lemma~\ref{lem:subroutines}(c) (batch-reducing $[g_{\frakB} g_{\frakC}]$ and reusing the saved prime pool and LU factorizations of $\Mat(S)$) recovers $y^{(0)} \coloneqq g_{\frakB} g_{\frakC} \bar T_* / S \in \frakJ$ in $\softO(d^3 H)$ bit operations.

\begin{lemma}[Two-generator compression]
\label{lem:2gen-correct}
We have $\frakJ = (a', y^{(0)})_A$. Setting $y \coloneqq y^{(0)} - a'\lfloor y^{(0)} / a'\rfloor$ (computed in $\softO(d^3 H)$ via Lemma~\ref{lem:subroutines}(a) since $\Nm(a') > 0$) preserves $\frakJ = (a', y)_A$ and restores $y/a' \in [0, 1)^d$.
\end{lemma}

\begin{proof}
Away from $\bar\frakJ$, $(a') = \frakJ\bar\frakJ$ already gives $v_{\frakq}(a') = v_{\frakq}(\frakJ)$. At any $\frakq^v \parallel \bar\frakJ$, since $(b_1, \bar b_2)_A = \bar\frakB$ (with the convention $v_{\frakq}(0) = +\infty$), $f_{\frakB} \equiv 1 \pmod{\frakq^v}$ if $v_{\frakq}(\bar\frakB) = 0$ (where $v_{\frakq}(b_1) = v_{\frakq}(\frakB)$) and $f_{\frakB} \equiv 0 \pmod{\frakq^v}$ if $v_{\frakq}(\bar\frakB) > 0$ (where $v_{\frakq}(b_2) = v_{\frakq}(\frakB)$). In both cases $v_{\frakq}(g_{\frakB}) = v_{\frakq}(\frakB)$, and similarly $v_{\frakq}(g_{\frakC}) = v_{\frakq}(\frakC)$. Hence $v_{\frakq}(y^{(0)}) = v_{\frakq}(\frakB\frakC\bar T_*/S) = v_{\frakq}(\frakJ)$, proving $\frakJ = (a', y^{(0)})_A$.
\end{proof}

\subsection{Algorithm~2 and Proof of Theorem~\ref{thm:soft-cubic}}
\label{sec:algo2}

\begin{algbox}{Soft-cubic deterministic primality test via $\OLR$}{alg:soft-cubic}
\noindent\textbf{Input:} Integer $N \ge 2$ of bit length $L = b(N)$.\quad
\textbf{Output:} \PRIME{} or \COMPOSITE{}.
\begin{enumerate}[label=\arabic*:, ref=\arabic*, leftmargin=2.2em, itemsep=1.5pt, topsep=3pt]
 \item \textbf{if} $N = 2$ \textbf{then return} \PRIME; \textbf{if} $2 \mid N$ \textbf{then return} \COMPOSITE.
 \item \textbf{if} $L < L_0$ (Lemma~\ref{lem:cutoff}) \textbf{then} decide primality by trial division up to $\lfloor\sqrt{N}\rfloor$ and \textbf{return}.
 \item \textbf{if} $N$ is a $j$-th power for any prime exponent $j \le L$ (by binary search on $2 \le a \le 2^{\lceil L/j\rceil}$) \textbf{then return} \COMPOSITE.
 \item Set $u \gets b(L - 1)$, $\kappa_0 \gets \lfloor\lfloor\sqrt{L}\rfloor / u^5\rfloor$, $X \gets Lu^{12}$.
 \item \textbf{for} $a = 2, \dots, \min(N - 1, \lfloor 16(L/\kappa_0)^2\rfloor)$ \textbf{do}: \textbf{if} $a$ fails the strong Miller test \textbf{then return} \COMPOSITE.
 \item Sieve primes $r \le X$ and batch-test $N \bmod r$: \textbf{if} $r \mid N$ \textbf{then return} \PRIME{} if $r = N$ else \COMPOSITE.
 \item \textbf{for} $m = 1, 2, 4, \dots$ until first reaching $m \ge \kappa_0 u^4$ \textbf{do}:
 \item \quad Set $d \gets 2m$. Run Lemma~\ref{lem:conductor} up to $Y_{\mathrm{cond}}(d, N)$; \textbf{if} a factor $\ell \mid N$ is found \textbf{then return} \COMPOSITE.
 \item \quad Build the period table, Stickelberger element $\theta$, direct modulus $Q = \ell^t > 2^{C_2 d + 2}\ell$ (minimal $t$), $E \gets 2Q$, $h_{\mathrm{ch}} \gets 2b(\ell) + 2b(E)$, reset scale $M_*$, and list of split primes $p \in [X/2, X]$ ($p \ne \ell$).
 \item \quad Form $W = [[1_A], \dots, [\eta_0^{d-1}]]$ and run Lemma~\ref{lem:frobenius}(i) to get $W^{-1} \bmod N$ and $F_N(Z)$ (returning \COMPOSITE{} on a proper factor).
 \item \quad \textbf{for each} split prime $p \in [X/2, X]$ ($p \ne \ell$) \textbf{do}:
 \item \quad\quad Prepare leaves $\frakD_k$ (Lemma~\ref{lem:leaves}); evaluate $\frakD_{\mathrm{end}} = (U_p)^E$ by Horner's rule and binary powering.
 \item \quad\quad At each product node: reduce $\calM_{5d}$ (LLL if $d^4 \le L$, $\OLR$ if $d^4 > L$); run Lemma~\ref{lem:balanced-star} (Stage~1 CRT, returning \COMPOSITE{} on a proper factor); compress to two generators via Lemmas~\ref{lem:unit-indicator}--\ref{lem:2gen-correct} (four $\calM_{3d+1}$ calls + Stage~2 CRT).
 \item \quad\quad Apply Lemma~\ref{lem:centered-recovery} to $W_1 \coloneqq B'_1$ to recover $z \bmod NA$ (returning \COMPOSITE{} on a proper factor); test~\eqref{eq:frobenius} via Lemma~\ref{lem:frobenius}(iii) and \textbf{if} it fails \textbf{then return} \COMPOSITE.
 \item \textbf{return} \PRIME.
\end{enumerate}
\end{algbox}

\begin{table}[!htbp]
\centering
\small
\caption{Cost breakdown of Algorithm~\ref{alg:soft-cubic} (Theorem~\ref{thm:soft-cubic}), verified in Appendix~\ref{app:costs}. Here $d \le 4\sqrt{L}/u$ and $P_0 = \softO(L/d)$.}
\label{tab:cost-soft-cubic}
\begin{tabularx}{\textwidth}{@{}Yl@{}}
\toprule
Operation & Worst-case bit complexity \\
\midrule
Perfect-power check and strong Miller prefix (Lines~3--5) & $\softO((L/\kappa_0)^2 L^2) = \softO(L^3)$ \\
Sieve, conductor, period table, and layer setup (Lines~6--9) & $\softO(X + d^2 L^2) \subseteq \softO(L^3)$ \\
Leaves, ideal chains, star selection, and compression (Lines~12--13) & $\softO(L^{11/4} + L d^4) \subseteq \softO(L^3)$ \\
Power-basis matrix $W$ and mod-$N$ elimination (Line~10) & $\softO(d^3 L) \subseteq \softO(L^{5/2})$ \\
Mod-$N$ propagation, centered recovery, and basis change (Lines~13--14) & $\softO(L^2 d^2) \subseteq \softO(L^3)$ \\
Frobenius congruences~\eqref{eq:frobenius} (Line~14) & $\softO(P_0 d L^2) = \softO(L^3)$ \\
\bottomrule
\end{tabularx}
\end{table}

\begin{proof}[Proof of Theorem~\ref{thm:soft-cubic}]
We trace correctness first and then bit complexity. Below the effective cutoff $L_0$ of Lemma~\ref{lem:cutoff}, Line~2 decides primality by trial division in $O(1)$ time. Assume now $L \ge L_0$, and fix the input-height constant $C_{\mathrm{in}}$ of $\OLR$ via Remark~\ref{rem:constants} from the supplied upper bounds on $c_{\mathrm{LR}}$ and $C_{\mathrm{out}}$. By Lemma~\ref{lem:cutoff}(a) and~(c), every checked norm ($|\Nm(S)|$, $|\Nm(a)|$) and $|\det W|$ is strictly smaller than $N$, every prime $p \le X$ satisfies $p < N$ and hence $\gcd(p, N) = 1$ past Line~6, and the conductor search in Line~8 succeeds by Lemma~\ref{lem:conductor}.

Across each ideal chain (Lines~12--13), Lemma~\ref{lem:leaves} initializes the bit-sliced leaves $\frakD_k$, while Lemmas~\ref{lem:syzygy}--\ref{lem:quotient-metric}, \ref{lem:balanced-star}, \ref{lem:unit-indicator}, and~\ref{lem:2gen-correct} maintain invariants~(i)--(iii) and the two-generator representation at every product node without exceeding the input-height bound $C_{\mathrm{in}} n\log_2(2n)$ of $\OLR$ when $d^4 > L$. At the endpoint $\frakD_{\mathrm{end}} = (U_p)^E = zA$, the first basis vector $W_1 = B'_1 = (T_1/\bar s)\bar a_*$ satisfies $\Trnorm{T_1/\bar s} \le 2^{C_2 d}\sqrt{\ell} < Q/2$ by Lemma~\ref{lem:quotient-metric}(i), so Lemma~\ref{lem:centered-recovery} recovers $z \equiv U_p^E \pmod{NA}$ (or detects a proper factor of $N$). If $N$ is prime, then no check produces a proper divisor, $W \bmod N$ is invertible, and every congruence~\eqref{eq:frobenius} holds by Lemma~\ref{lem:frobenius}(ii), so Algorithm~\ref{alg:soft-cubic} returns \PRIME. Conversely, any composite surviving Lines~1--14 is odd, non-perfect-power, free of prime factors $\le X$, and satisfies $\omega(N) < \kappa_0$ by Lemma~\ref{lem:prefix}; together with $m\ln E_m \le C_E L/u^2$ from Lemma~\ref{lem:cutoff}(c), it satisfies every hypothesis of Corollary~\ref{cor:matching-contradiction}, contradicting $L \ge L_0 \ge L_{\mathrm{cnt}}(C_E)$.

For bit complexity, each row of Table~\ref{tab:cost-soft-cubic} is verified in Appendix~\ref{app:costs}. Summing all six rows over the $O(\log L)$ degree layers gives worst-case bit complexity $\softO(L^3)$.
\end{proof}

\clearpage
\section{Conclusion}
\label{sec:conclusion}

We have established subquartic deterministic primality testing under GRH in two regimes. The first achieves worst-case bit complexity $L^3\exp\bigl(O(\sqrt{\ln L\,\ln\ln L})\bigr)$ relying only on GRH, classical matrix multiplication, and our power-of-two variant of the explicit-basis lattice-reduction algorithm of Neumaier and Stehl\'e~\cite{NeumaierStehle2016} (Theorem~\ref{thm:near-cubic}). 
The second yields the refined bound $\softO(L^3)$ by means of the lattice-reduction oracle $\OLR$ (Theorem~\ref{thm:soft-cubic}), 
which is instantiated in Corollary~\ref{cor:zww} using the preprint~\cite{ZhouWangWang2026}.

Our bounds leave two natural open problems. First, obtaining strict $\softO(L^3)$ without preprint dependencies could come from a published deterministic lattice-reduction algorithm realizing $\OLR$ in $O(n^4\operatorname{polylog}(2n))$ time, or from pairing a shared smooth modulus with polylogarithmic chain length (and $\softO(D_{\mathrm{sh}}^6)$ construction cost) with a published $\softO(d^5)$ lattice reduction supporting explicit-basis reset and writeback. Second, the displayed prefix cost scale $(L/\kappa_0)^2 L^2$ and top-layer conductor scale $d_{\mathrm{top}}^2 L^2$ have product $\Theta(L^6 u^8)$ at $d_{\mathrm{top}} = \Theta(\kappa_0 u^4)$, so rebalancing $\kappa_0$ alone cannot certify a fixed subcubic exponent from these estimates; breaking the cubic barrier in this framework would require sharpening at least one of them together with the aggregate Frobenius cost $\softO(P_0 d L^2)$.

\section*{Declaration of AI Assistance}
The main results, proof arguments, consistency checks, and drafting of this manuscript were developed with substantial assistance from Gemini~4~Neon and OpenAI GPT-6.2-sol. The authors retain full responsibility for all claims, and have examined the overall structure, definitions, main theorems, and high-level proof strategy. We are working to attain a full understanding of the arguments and to verify all their technical details. Formal verification of these results, for example in Lean, is a direction for future investigation and has not yet been completed.

\appendix
\section{Power-of-Two Adaptation of Neumaier--Stehl\'e Reduction}
\label{app:ns}

Theorem~2 of Neumaier and Stehl\'e~\cite{NeumaierStehle2016} states a bit-complexity bound with the subpolynomial factor $2^{O(\sqrt{(\log n)\log\log(n\beta)})}\log^2(n\beta)$. To make Theorem~\ref{thm:near-cubic} self-contained on our power-of-two lattice dimensions $d = 2^j$, we adapt \texttt{Reduce}/\texttt{RecursiveReduce}~\cite[Figures~1--2]{NeumaierStehle2016} with two targeted modifications:
\begin{enumerate}[label=(\arabic*)]
 \item \emph{Power-of-two recursion ladder matching $d$:} Choosing an explicit power-of-two ladder $2 = n_1 \mid n_2 \mid \cdots \mid n_{r_{\mathrm{NS}}} = d$ ensures that \texttt{Reduce}~\cite[Figure~1]{NeumaierStehle2016} makes a single full-dimensional call to \texttt{RecursiveReduce}, so we never need to analyze the outer loop for $n > n_{r_{\mathrm{NS}}}$.
 \item \emph{Uniform modulus bound and end-of-tour size-reduction:} Enlarging the modulus parameter to $\beta_{\mathrm{NS}} = 4d(2 + \beta_0 + b(d))$ and appending a 2D size-reduction step at $n_1 = 2$ (if needed) together with a full $n_k$-column size-reduction (and mod-$2^{\beta_{\mathrm{NS}}}$ update of $U$) at the end of each tour ensures that every active ambient and projected sub-block is size-reduced at entry and exit. This gives a uniform Cramer bound covering projected sub-blocks (whose covolumes can be smaller than $1$) and keeps all intermediate GSO rationals within $O(\beta_{\mathrm{NS}}) = O(d(\beta_0 + \log d))$ bits.
\end{enumerate}
Because every appended size-reduction applies an upper-unitriangular integer transformation (adding integer multiples of earlier basis columns to later ones), it leaves every Gram--Schmidt orthogonal vector $b_i^*$ and squared length $d_i = \|b_i^*\|_2^2$ strictly unchanged. Thus~\cite[Lemma~2]{NeumaierStehle2016} (non-increase of $\max_i d_i$) and~\cite[Lemmas~4--6 and eq.~(7)]{NeumaierStehle2016} (which depend only on the squared lengths $d_i$) remain valid verbatim, while updating $U$ modulo $2^{\beta_{\mathrm{NS}}}$ during the appended size-reductions preserves~\cite[Lemma~3]{NeumaierStehle2016}.

\begin{proposition}[Power-of-two Neumaier--Stehl\'e reduction]
\label{prop:ns-pow2}
Let $d = 2^j \ge 2$ and let $B \in \Z^{d\times d}$ be a nonsingular integer basis matrix with column height $\beta_0 \coloneqq \max\{2, \lceil\log_2 \max_i \|B_i\|_2\rceil\}$. Using only classical matrix multiplication, the adapted \texttt{Reduce}/\texttt{RecursiveReduce} procedure computes a reduced basis of $\calL(B)$ whose first column $v_1 \in \calL(B) \setminus \{0\}$ obeys
\[
 \|v_1\|_2 < 2\left(\frac{4}{3}\right)^{(d-1)/4} |\det B|^{1/d},
\]
in $O\bigl(d^4 \beta_0\,\exp\bigl(O(\sqrt{\ln(2d)\,\ln\ln(4d\beta_0)})\bigr)\log^{O(1)}(4d\beta_0)\bigr)$ deterministic bit operations (in a local $\operatorname{poly}(d\beta_0)$-bit workspace).
\end{proposition}

\begin{proof}
Set $R_{\mathrm{in}} \coloneqq \max_i \|B_i\|_2 \le 2^{\beta_0}$, $\eta_{\mathrm{NS}} \coloneqq 1/(3d)$, $\beta_{\mathrm{NS}} \coloneqq 4d(2 + \beta_0 + b(d)) = O(d(\beta_0 + \log d))$, and $a_{\mathrm{NS}} \coloneqq b(b(8\beta_{\mathrm{NS}} d)) \ge 3$. If $j = 1$, set $r_{\mathrm{NS}} \coloneqq 1$ and $n_1 \coloneqq 2$. If $j \ge 2$, set
\[
 r_{\mathrm{NS}} \coloneqq 1 + \min\!\left\{j - 1,\ \left\lceil\sqrt{\frac{2j}{a_{\mathrm{NS}}}}\right\rceil\right\} \in [2, j],
\]
partition $j - 1$ into $r_{\mathrm{NS}} - 1$ positive integers $\Delta_2, \dots, \Delta_{r_{\mathrm{NS}}} \in \{\lfloor(j-1)/(r_{\mathrm{NS}}-1)\rfloor, \lceil(j-1)/(r_{\mathrm{NS}}-1)\rceil\}$ summing to $j - 1$, put $h_1 \coloneqq 1$ and $h_k \coloneqq h_{k-1} + \Delta_k$ ($2 \le k \le r_{\mathrm{NS}}$), and define $n_k \coloneqq 2^{h_k}$. Then $n_1 = 2$, $n_{k-1} \mid n_k$ with $n_k / n_{k-1} = 2^{\Delta_k} \ge 2$ for every $k \ge 2$, and $n_{r_{\mathrm{NS}}} = d$.

Run \texttt{Reduce}~\cite[Figure~1]{NeumaierStehle2016} with parameters $\eta_{\mathrm{NS}}$, $\beta_{\mathrm{NS}}$, and $(n_k)_{1 \le k \le r_{\mathrm{NS}}}$ together with modification~(2). Because $n_{r_{\mathrm{NS}}} = d$, \texttt{Reduce} first size-reduces $B$ to $B_{\mathrm{sr}}$ and then makes a single full-dimensional call to \texttt{RecursiveReduce} returning $U_{\mathrm{rec}} \in \GL_d(\Z)$, outputting $B_{\mathrm{sr}} U_{\mathrm{rec}}$.

By~\cite[Lemma~2]{NeumaierStehle2016}, the GSO squared lengths never exceed $R_{\mathrm{in}}^2$, so every ambient integral prefix of length $i$ has squared covolume $D_i \in [1, R_{\mathrm{in}}^{2i}]$, keeping every $d_i = D_i/D_{i-1}$ within $O(\beta_{\mathrm{NS}})$ bits. Inside any recursive call on a projected block of width $n_k$ starting at ambient offset $t_0 \ge 0$, every GSO entry $m'_{u,v} = \mu_{t_0+u, t_0+v}$ ($1 \le v < u \le n_k$) satisfies $D_{t_0+v}\, m'_{u,v} \in \Z$ (a Gram minor of the ambient integral basis $b_1, \dots, b_d \in \calL(B)$). Because $b_{t_0+v}^*$ is orthogonal to $\operatorname{span}(b_1, \dots, b_{t_0})$, we have $\langle b_{t_0+u}, b_{t_0+v}^* \rangle = \langle b_{t_0+u}^{(t_0)}, b_{t_0+v}^* \rangle$ and hence
\[
 |D_{t_0+v}\, m'_{u,v}| \le \sqrt{D_{t_0+v} D_{t_0+v-1}}\,\|b_{t_0+u}^{(t_0)}\|_2 \le R_{\mathrm{in}}^{2d-1}\,\|b_{t_0+u}^{(t_0)}\|_2,
\]
independently of any unreduced component of $b_{t_0+u}$ along $\operatorname{span}(b_1, \dots, b_{t_0})$. At the start of each tour, all $n_k$ projected columns $b_{t_0+u}^{(t_0)}$ are size-reduced against earlier columns in the block, so $\|b_{t_0+u}^{(t_0)}\|_2 \le \sqrt{d}\, R_{\mathrm{in}}$. During a backward sweep step on sub-block $I = [t+1, t+n_{k-1}]$, columns $u > t + n_{k-1}$ are untouched (so $\|b_{t_0+u}^{(t_0)}\|_2 \le \sqrt{d}\, R_{\mathrm{in}}$ persists even when earlier columns change, keeping $|D_{t_0+v} m'_{u,v}| \le \sqrt{d}\, R_{\mathrm{in}}^{2d} < 2^{\beta_{\mathrm{NS}}}$), columns $u \le t$ remain untouched and size-reduced, and columns $u \in I$ temporarily satisfy $\|b_{t_0+u}^{(t_0)}\|_2 \le d^{3/2} R_{\mathrm{in}} 2^{\beta_{\mathrm{NS}}}$ immediately after Step~8. During Step~9, size-reducing a column $u \in I$ against $v = u - 1, \dots, 1$ inside the projected block subtracts integer multiples of earlier size-reduced columns $b_{t_0+v}^{(t_0)}$ (where $|m'_{v,r}| \le 1/2$, so $\max_r |m'_{u,r}|$ grows by at most a factor of $2$ per index, hence at most $2^{n_k} \le 2^d$ across the column as in~\cite[eq.~(4)]{NeumaierStehle2016}); since $|m'_{u,v}| \le |D_{t_0+v} m'_{u,v}| \le d^{3/2} R_{\mathrm{in}}^{2d} 2^{\beta_{\mathrm{NS}}}$ at entry to Step~9 and $D_{t_0+v} \le R_{\mathrm{in}}^{2d}$, all intermediate Step~9 GSO numerators and denominators stay within $O(\beta_{\mathrm{NS}})$ bits until Step~9 restores $\|b_{t_0+u}^{(t_0)}\|_2 \le \sqrt{d}\, R_{\mathrm{in}}$. Every projected sub-block of width $s$ after ambient prefix $t'$ ($t' + s \le d$) is therefore size-reduced at both entry and exit with column norms $\le \sqrt{d}\, R_{\mathrm{in}}$ and covolume $\sqrt{D_{t'+s}/D_{t'}} \ge R_{\mathrm{in}}^{-t'}$. By~\cite[eq.~(2)]{NeumaierStehle2016}, every entry of the \emph{returned} unimodular transform $U_{\mathrm{blk}} = B_{\mathrm{blk}}^{-1} C_{\mathrm{blk}}$ of any call has magnitude at most $(\sqrt{d}\, R_{\mathrm{in}})^s / R_{\mathrm{in}}^{-t'} \le d^{d/2} R_{\mathrm{in}}^d < 2^{\beta_{\mathrm{NS}} - 1}$, so accumulating intermediate updates of $U$ modulo $2^{\beta_{\mathrm{NS}}}$ and decoding centered residues at return recovers exact unimodular transforms throughout~\cite[Lemma~3]{NeumaierStehle2016}. Moreover, for every projected call at level $k$ ($\ell_k \coloneqq 2n_k/n_{k-1} \ge 4$), the tour potential of~\cite[Lemmas~4--5]{NeumaierStehle2016} with $g_p = \ln(D_{t_0 + p n_{k-1}/2}/D_{t_0})$ obeys $g_p/p \le n_{k-1}\ln R_{\mathrm{in}}$ (by~\cite[Lemma~2]{NeumaierStehle2016}) and $g_{\ell_k} = \ln(D_{t_0+n_k}/D_{t_0}) \ge -2t_0\ln R_{\mathrm{in}}$, giving
\[
 \mu = \max_{1 \le p < \ell_k} \frac{1}{\ell_k - p}\left(\frac{g_p}{p} - \frac{g_{\ell_k}}{\ell_k}\right)
 \le \left(n_{k-1} + \frac{2 t_0}{\ell_k}\right)\ln R_{\mathrm{in}}
 \le d\ln R_{\mathrm{in}} < \beta_{\mathrm{NS}},
\]
discharging~\cite[Lemma~5]{NeumaierStehle2016} uniformly across all projected calls. Thus all operands have $O(\beta_{\mathrm{NS}}) = O(d(\beta_0 + \log d))$ bits, so each scalar multiplication takes $T_{\mathrm{mul}} = O(\beta_{\mathrm{NS}}\log\beta_{\mathrm{NS}}) = O(d\beta_0\log^2(4d\beta_0))$ bit operations~\cite{HarveyVanDerHoeven2021}.

The convergence analysis of \texttt{RecursiveReduce} in~\cite[Lemmas~1--6 and eq.~(7)]{NeumaierStehle2016} requires only that $n_1 = 2$, each $2 n_k / n_{k-1} \ge 4$ is an even integer, and $\sum_{k=1}^{r_{\mathrm{NS}}} n_k^{-2} \le \pi^2/6$ (here $\le 1/3$). Its output basis $B_{\mathrm{sr}} U_{\mathrm{rec}}$ therefore has first column $v_1 \in \calL(B) \setminus \{0\}$ obeying~\cite[eq.~(7)]{NeumaierStehle2016}:
\[
 \|v_1\|_2 \le e^{\eta_{\mathrm{NS}}(d-1)}\left(\frac{4}{3}\right)^{(d-1)/4} |\det B|^{1/d}
 < 2\left(\frac{4}{3}\right)^{(d-1)/4} |\det B|^{1/d}.
\]

For the runtime, the GSO initialization, initial size-reduction, and final basis update $B_{\mathrm{sr}} U_{\mathrm{rec}}$ cost $O(d^3 T_{\mathrm{mul}})$ scalar bit operations (with local RAM addressing absorbed into $\log^{O(1)}(4d\beta_0)$). Inside \texttt{RecursiveReduce}, appending one full $n_k$-column size-reduction per tour costs $O(n_k^3 T_{\mathrm{mul}})$ per tour, matching the existing $O((n_k/n_{k-1})\cdot n_{k-1} n_k^2 T_{\mathrm{mul}})$ tour cost of Step~9. Thus~\cite[Lemma~9]{NeumaierStehle2016} bounds the bit cost $\Psi_k$ at level $k$ via $\Phi_k \coloneqq \Psi_k / (n_k^3 L_{\mathrm{NS}} T_{\mathrm{mul}})$ with $L_{\mathrm{NS}} = c_{\mathrm{NS}}\ln(8\beta_{\mathrm{NS}}/\eta_{\mathrm{NS}}) = \Theta(\ln(4d\beta_0))$ (for an absolute constant $c_{\mathrm{NS}} \ge 1$): namely $\Phi_1 \le 1$ and $\Phi_k \le L_{\mathrm{NS}} \Phi_{k-1} + (n_k/n_{k-1})^2$ for $k \ge 2$. Unrolling for $j \ge 2$ gives
\[
 \Phi_{r_{\mathrm{NS}}} \le L_{\mathrm{NS}}^{r_{\mathrm{NS}} - 1} + \sum_{k=2}^{r_{\mathrm{NS}}} L_{\mathrm{NS}}^{r_{\mathrm{NS}} - k} 2^{2\Delta_k}
 \le 4 r_{\mathrm{NS}} L_{\mathrm{NS}}^{r_{\mathrm{NS}} - 1}\cdot 2^{2(j-1)/(r_{\mathrm{NS}} - 1)}.
\]
Since $\ln L_{\mathrm{NS}} = O(a_{\mathrm{NS}})$ and $a_{\mathrm{NS}} = O(\ln\ln(4d\beta_0))$, when $j \ge a_{\mathrm{NS}}$ we obtain $\ln \Phi_{r_{\mathrm{NS}}} = O(\sqrt{j a_{\mathrm{NS}}}) = O(\sqrt{\ln(2d)\,\ln\ln(4d\beta_0)})$ in both branches of $\min$; when $j < a_{\mathrm{NS}}$, we have $r_{\mathrm{NS}} \le 3$ and $d = 2^j \le b(8\beta_{\mathrm{NS}} d) = O(\log(4d\beta_0))$, so $L_{\mathrm{NS}}^{r_{\mathrm{NS}}} \cdot d^2$ is polylogarithmic in $4d\beta_0$. Combining all cases (including $j = 1$) yields the stated bound.
\end{proof}
\section{Effective Cutoffs and Detailed Bit-Complexity Accounting}
\label{app:costs}

\begin{lemma}[Choice of the uniform effective cutoff $L_0$]
\label{lem:cutoff}
There is an effectively selectable integer threshold $L_0 = 2^{u_0}$ (absolute for Algorithm~\ref{alg:near-cubic}, and depending only on the supplied upper bounds on $c_{\mathrm{LR}}, C_{\mathrm{out}}$ for Algorithm~\ref{alg:soft-cubic}) such that for all $L = b(N) \ge L_0$, with $u = b(L - 1)$ and $F = \sqrt{\ln L\,\ln\ln L}$:
\begin{enumerate}[label=(\alph*)]
 \item \emph{Shared bounds:} $u \ge 4$, $2 < X/2 < X < N$, $Y_{\mathrm{cond}}(d, N) < N$, the relative error in Lemma~\ref{lem:split-count} is $\le 1/2$, and every layer norm or determinant ($|\Nm(S)|$, $|\Nm(a)|$, $|\det W|$) has bit length $\le L - 2$ (hence strictly $< N$).
 \item \emph{Algorithm~\ref{alg:near-cubic}} (with $\xi = 8/k_{\mathrm{sh}}$ and $\eta = 1/2 - \xi$):
 \begin{enumerate}[label=(\roman*)]
  \item $k_{\mathrm{sh}} > 24$, $L^\eta \ge 2$, $L^{1-\eta} \ge 3$, $L^\xi \ge 2 u^5$, and $8 L^{1/2-\xi} u^4 \le 4\sqrt{L}/u$; hence $\kappa_0 \coloneqq L^\eta \le \sqrt{L}/u^5$ satisfies Lemma~\ref{lem:prefix}, $m_{\mathrm{top}} = \lceil L^\eta\rceil u^4 \ge \kappa_0 u^4$ visits the matching layer, and every visited degree obeys $d \le 8 L^\eta u^4 \le 4\sqrt{L}/u$.
  \item At every high degree ($d^4 > L$), all thresholds of Lemma~\ref{lem:shared-modulus} hold ($Y_{\mathrm{sm}} \ge 64$, $P_{\mathrm{sm}} \ge 2 k_{\mathrm{sh}}$, relative error $\le 1/2$, and $|\calS_{k_{\mathrm{sh}}}|/(8d) > b(2^{d+2}\ell R_{\mathrm{sh}})$), together with $R_{\mathrm{sh}} < N$ and $h_{\mathrm{ch}} \le d$.
  \item At every visited layer $m\ln E_m \le L/u^2$, and $L \ge L_{\mathrm{cnt}}(1)$ holds in Corollary~\ref{cor:matching-contradiction}.
 \end{enumerate}
 \item \emph{Algorithm~\ref{alg:soft-cubic}:} $\sqrt{L}/u^5 \ge 2$ and $L/\kappa_0 \ge 3$, so $\kappa_0 = \lfloor\lfloor\sqrt{L}\rfloor/u^5\rfloor \ge 2$ satisfies Lemma~\ref{lem:prefix} and every visited degree obeys $d \le 4\sqrt{L}/u$. Moreover, minimal $t$ gives $E_m = 2\ell^t \le 2^{C_2 d + 3}\ell^2$ and hence $m\ln E_m \le C_E L/u^2$ for an explicit constant $C_E$ depending only on $C_2$, and $L \ge L_{\mathrm{cnt}}(C_E)$ holds in Corollary~\ref{cor:matching-contradiction}.
\end{enumerate}
\end{lemma}

\begin{proof}
All inequalities reduce to explicit monotone envelopes in $u$ or $\ln L$ of the form $u^{-a}$, $(\ln L)^C e^{-c F}$, or $(\ln L)^C e^{-c \ln L}$ with effective constants. Specifically:
\begin{itemize}
 \item Since $X = Lu^{12}$, $Y_{\mathrm{cond}} = O(d^2 L^2)$, and $R_{\mathrm{sh}} = O(D_{\mathrm{sh}}^{6+2\xi} B_{\mathrm{sh}}^{10})$ are polynomial in $L$ up to polylogs while $N \ge 2^{L-1}$, all three stay strictly below $N$.
 \item Because $d H = O(L^{1-2\xi} u^9) = o(L)$ in Algorithm~\ref{alg:near-cubic} and $d H = O(L/u)$ in Algorithm~\ref{alg:soft-cubic}, all $O(dH)$-bit norms and $|\det W|$ stay $\le L - 2$.
 \item In Algorithm~\ref{alg:near-cubic}, $u/v \le (\ln L)/\ln\ln L$ gives $k_{\mathrm{sh}} \le \sqrt{(\ln L)/\ln\ln L}$, $\xi\ln L \ge 8F$, and $L^\xi \ge e^{8F} \ge 2 u^5$. At $d^4 > L$, $h_{\mathrm{ch}} = O(Y_{\mathrm{sm}})$ with $\ln Y_{\mathrm{sm}} \le 2F$ while $d > L^{1/4}$, so $h_{\mathrm{ch}} \le d$ eventually. Finally, $m\ln E_m = O(\sqrt{L} + L^{1/4}\ln L)$ for $d^4 \le L$ and $m\ln E_m = O(d Y_{\mathrm{sm}}) = O(\sqrt{L}\exp((-7 + o(1))F))$ for $d^4 > L$, both $o(L/u^2)$ and hence $\le L/u^2$.
 \item In Algorithm~\ref{alg:soft-cubic}, $d \le 4\sqrt{L}/u$ and $\ln\ell \le C_\ell u$ give $m\ln E_m \le \frac{d}{2}((C_2 d + 3)\ln 2 + 2\ln\ell) \le C_E L/u^2$ with explicit constant $C_E \coloneqq 8 C_2\ln 2 + 6\ln 2 + 4 C_\ell$ once $\sqrt{L} \ge u^2$, fixing $C_E$ before $L_{\mathrm{cnt}}(C_E)$.
\end{itemize}
Taking $u_0$ past the largest of these effective monotone thresholds fixes $L_0 = 2^{u_0}$.
\end{proof}

\subsection{Verification of Table~\ref{tab:cost-near-cubic} (Algorithm~\ref{alg:near-cubic})}

Write $F = \sqrt{\ln L\,\ln\ln L}$. Since $d \le 8 L^{1/2-\xi} u^4$ with $\xi\ln L = (8 + o(1)) F$ and $\ln(4dH) = O(\ln L)$, an effective constant $K_{\mathrm{NS}} > 0$ bounds $\ln\kNS \le K_{\mathrm{NS}} F$ uniformly, and all $(\ln L)^{O(1)}$ factors and $O(\ln L)$ layers are absorbed into $\exp(o(F))$.
\begin{enumerate}[label=\arabic*.]
 \item \emph{Prefix and perfect powers:} Testing whether $N = a^j$ for each prime exponent $j \le L$ by binary search on $2 \le a \le 2^{\lceil L/j\rceil}$ uses $O(1 + L/j)$ probes per $j$ and takes $\softO(L^2)$ bit operations. Testing $O(L^{2-2\eta}) = O(L^{1+2\xi})$ Miller bases at $\softO(L^2)$ each gives $\softO(L^{3+2\xi}) = L^3\exp((16 + o(1)) F)$.
 \item \emph{Frobenius tests:} $P_0 = \softO(L/d)$ primes at $\softO(dL^2)$ each total $\softO(L^3)$.
 \item \emph{Conductor, table, and pivoted Bareiss:} $\softO(X + d^2 L^2 + d^4 H) \subseteq \softO(L^{3-2\xi}) = L^3\exp((-16 + o(1)) F)$.
 \item \emph{Shared smooth modulus sieve ($d^4 > L$):} By Lemma~\ref{lem:shared-modulus}, sieving and grouping cost $\softO(D_{\mathrm{sh}}^{6+2\xi} B_{\mathrm{sh}}^{12})$. With $D_{\mathrm{sh}} = \Theta(d) = O(L^{1/2-\xi} u^4)$, the $L$-exponent is $(6 + 2\xi)(1/2 - \xi) = 3 - 5\xi - 2\xi^2$, giving $L^3\exp((-40 + o(1)) F)$ (as $\xi^2\ln L = O(\ln\ln L) = o(F)$). Divisibility checks on $Q_0$ take $\softO(L + D_{\mathrm{sh}})$.
 \item \emph{Leaves, short chains, and final reductions:} Leaves cost $\softO(Ld^2) \subseteq \softO(L^2)$. At low degrees ($d^4 \le L$), $\softO(L)$ product and endpoint reductions at $\softO(d^4 H \kNS)$ each total $\softO(L d^5 \kNS) \le L^{9/4}\exp(O(F))$ (since $H = \softO(d)$ globally). At high degrees ($d^4 > L$), each chain has $O(Y_{\mathrm{sm}})$ nodes plus one final reduction, giving $\softO(L Y_{\mathrm{sm}}/d)$ calls at $\softO(d^4 H \kNS) = \softO(d^5 \kNS)$ each (plus $\softO(m_Q d^3 + d^2 D_{\mathrm{sh}}) = \softO(d^4)$ per node for Lemma~\ref{lem:balanced-star}). This totals $\softO(L d^4 Y_{\mathrm{sm}} \kNS)$; since $\ln Y_{\mathrm{sm}} \le (1 + o(1)) F$ and $4\xi\ln L = (32 + o(1)) F$, we have $\ln(d^4 Y_{\mathrm{sm}}) \le 2\ln L - (31 + o(1)) F$, giving $L^3\exp((K_{\mathrm{NS}} - 31 + o(1)) F)$.
 \item \emph{Mod-$N$ propagation, division, and basis change:} Mod-$N$ updates cost $\softO(L^2 d^2) \le \softO(L^{5/2})$ for $d^4 \le L$ and $\softO(L^2 d Y_{\mathrm{sm}}) \le L^{5/2}\exp(O(F))$ for $d^4 > L$. Given $W_1$, centered division (Lemma~\ref{lem:centered-recovery}) and basis change across $P_0$ primes cost $\softO(L d^2 H + L^2 d) \le L^{5/2}\exp(O(F))$.
\end{enumerate}
Summing all six rows over $O(\log L)$ layers yields $L^3\exp\bigl((\max\{16, K_{\mathrm{NS}} - 31\} + o(1)) F\bigr)$.

\subsection{Verification of Table~\ref{tab:cost-soft-cubic} (Algorithm~\ref{alg:soft-cubic})}

At each layer $d = 2^j \le 4\sqrt{L}/u$, Lemma~\ref{lem:split-count} and Lemma~\ref{lem:cutoff}(a) give $P_0 = \softO(L/d)$ split primes in $[X/2, X]$, and $\ell \le Y_{\mathrm{cond}}(d, N) = O(d^2 L^2)$ gives $\ln\ell = O(u)$. Each direct-modulus chain performs $O(\ln\ell)$ Horner steps and $O(b(E)) = O(d + u)$ binary-powering steps, giving $O(P_0(d + u)) = \softO(L)$ product nodes per layer.
\begin{enumerate}[label=\arabic*.]
 \item \emph{Prefix and perfect powers:} The perfect-power check takes $\softO(L^2)$ bit operations as above. With $\kappa_0 = \Theta(\sqrt{L}/u^5)$, Lemma~\ref{lem:prefix} tests $O((L/\kappa_0)^2) = \softO(L)$ bases at $\softO(L^2)$ bit operations each, totaling $\softO(L^3)$.
 \item \emph{Sieve, conductor, and period table:} Sieving primes up to $Z \in \{X, Y_{\mathrm{cond}}\}$ runs in $\softO(Z)$ bit operations. Batch divisibility via a remainder tree, Jacobi symbols (Lemma~\ref{lem:conductor}), coset labeling, period-table construction (Section~\ref{sec:periods}), parameter setup for $Q, E, h_{\mathrm{ch}}, M_*$ (cost $\softO((d + u)^2 + H) \subseteq \softO(d^2 L^2)$), and split-prime filtering ($p^w \equiv 1 \pmod{\ell}$) take $\softO(X + d^2 L^2) \subseteq \softO(L^3)$ bit operations.
 \item \emph{Leaves and short-integer chains:} Leaves (Lemma~\ref{lem:leaves}) cost $\softO(d^3)$ per prime, totaling $\softO(P_0 d^3) = \softO(L d^2) \subseteq \softO(L^2)$ per layer. Across the $\softO(L)$ product nodes per layer, $H = O(du)$ gives:
 \begin{itemize}
  \item at low degrees ($d^4 \le L$), five textbook LLL calls~\cite[Proposition~1.26]{LenstraLenstraLovasz1982} at $\softO(d^5 H^2) = \softO(d^7)$ bit operations per node, totaling $\softO(L d^7) \subseteq \softO(L^{11/4})$;
  \item at high degrees ($d^4 > L$), five $\OLR$ calls on dimensions $\le 5d$ at $O(d^4 \operatorname{polylog}(2d)) = \softO(d^4)$ bit operations per node, totaling $\softO(L d^4) \subseteq \softO(L^3)$;
  \item in both regimes, exact arithmetic via Lemmas~\ref{lem:subroutines}, \ref{lem:balanced-star}, \ref{lem:unit-indicator}, and~\ref{lem:2gen-correct} at $\softO(d^3 H) = \softO(d^4)$ bit operations per node, totaling $\softO(L d^4) \subseteq \softO(L^3)$.
 \end{itemize}
 \item \emph{Power-basis $W$ and elimination:} Forming $[\eta_0^j]$ ($0 \le j \le d$) and running Lemma~\ref{lem:frobenius}(i) cost $\softO(d^3 H + d^3 L) = \softO(d^3 L) \subseteq \softO(L^{5/2})$ bit operations per layer.
 \item \emph{Mod-$N$ propagation, recovery, and basis change:} In Lemma~\ref{lem:balanced-star}(iii), each node's mod-$N$ update costs $\softO(d^2 L)$ bit operations, totaling $\softO(L^2 d^2) \subseteq \softO(L^3)$ per layer. Across $P_0 = \softO(L/d)$ endpoints, centered recovery (Lemma~\ref{lem:centered-recovery}) and basis change (Lemma~\ref{lem:frobenius}(iii)) cost $\softO(P_0(d^3 H + d^2 L)) = \softO(L d^3 + L^2 d) \subseteq \softO(L^{5/2})$.
 \item \emph{Frobenius tests:} By Lemma~\ref{lem:frobenius}(iii), testing~\eqref{eq:frobenius} takes $\softO(d L^2)$ bit operations per split prime, totaling $\softO(P_0 d L^2) = \softO(L^3)$ per layer.
\end{enumerate}
Summing all six rows over the $O(\log L)$ layers yields $\softO(L^3)$.

\section{Instantiating \texorpdfstring{$\OLR$}{O\_LR} via Zhou--Wang--Wang and Fast Matrix Multiplication}
\label{app:zww}

We verify Corollary~\ref{cor:zww} in the deterministic bit-cost RAM model of~\cite[Section~2.2 and Appendix~F.2]{ZhouWangWang2026}: for every fixed constant $C_{\mathrm{in}} > 0$, running the deterministic \texttt{Root} algorithm~\cite{ZhouWangWang2026} (revision of November~11, 2026, 17:40:37~UTC) with any normwise-stable subcubic fast matrix multiplication algorithm ($\wmm < 3$)~\cite{DemmelDumitriuHoltzKleinberg2007,DemmelDumitriuHoltz2007}---for concreteness, Strassen's algorithm ($\wmm = \log_2 7$)~\cite{Strassen1969}---realizes $\OLR$ (Definition~\ref{def:olr}) with $c_{\mathrm{LR}}$ and $C_{\mathrm{out}}$ independent of $C_{\mathrm{in}}$ (any $\wmm < 3$ already gives $n^{\wmm+1+o(1)} = o(n^4)$, and lowering $\wmm$ further does not improve the overall $\softO(L^3)$ bound of Theorem~\ref{thm:soft-cubic}). Table~\ref{tab:zww-contract} summarizes the interface mapping.

\begin{table}[!htbp]
\centering
\small
\caption{Verification of Definition~\ref{def:olr} from Theorems~2, 6, and~7 of Zhou, Wang, and Wang~\cite{ZhouWangWang2026} at fixed $\delta = \varepsilon_{\mathrm{out}} = 1/8$, with $H_{\mathrm{in}} = C_{\mathrm{in}} n\log_2(2n)$.}
\label{tab:zww-contract}
\begin{tabularx}{\textwidth}{@{}lY@{}}
\toprule
Result in~\cite{ZhouWangWang2026} & Instantiation and verification \\
\midrule
Theorem~7 (primitives) & Normwise-stable fast matrix multiplication ($\wmm < 3$, e.g., Strassen with $\wmm = \log_2 7$), column-equilibrated QR, and inversion~\cite{Strassen1969,DemmelDumitriuHoltzKleinberg2007,DemmelDumitriuHoltz2007}; $O(\log_2(2n))$ guard bits for MM/QR, precision $b_{\mathrm{w}} \ge \lceil\log_2(\mu_{\mathrm{inv}}(n, K_2)/\varepsilon_{\mathrm{inv}})\rceil$ for inversion. \\
Theorem~6 (\texttt{Root} output) & Returns exact unimodular $U \in \GL_n(\Z)$ (dyadic $\tilde z\cdot 2^\alpha$) and approximate $\widetilde{C}$ obeying~\cite[eq.~(3.15)]{ZhouWangWang2026}; the QR factorization $C = BU = QR$ obeys $r_i/r_j \le 2^{c_{\mathrm{LR}}(n-1)}$ and $\kcol(C) \le 2^{O(n\log_2(2n))}$ with $c_{\mathrm{LR}} = \frac{1}{2}\log_2(4/3) + \frac{1}{4}$. \\
Theorem~2 (minima) \& eq.~(3.27) & Implies $r_i \le 2^{c_{\mathrm{LR}} n}\lambda_i(\calL(B))$ (completing~\eqref{eq:olr-contract} with $c_{\mathrm{LR}}, C_{\mathrm{out}}$ independent of $C_{\mathrm{in}}$); worst-case bit cost $n^{\wmm}(1 + \log_2\kcol(B))\cdot n^{o(1)} \le n^{\wmm+1+o(1)} = o(n^4)$. \\
\bottomrule
\end{tabularx}
\end{table}

\begin{proof}[Proof of Corollary~\ref{cor:zww}]
Fix $C_{\mathrm{in}} > 0$, set $H_{\mathrm{in}} \coloneqq C_{\mathrm{in}} n\log_2(2n)$, and let $B \in \Z^{n\times n}$ be a nonsingular input with entry bit lengths and $\log_2\kcol(B)$ at most $H_{\mathrm{in}}$. Converting explicit $B$ into the sign--exponent--significand format of~\cite[Sections~2.1--2.2]{ZhouWangWang2026} costs $O(n^2 H_{\mathrm{in}}\operatorname{polylog}(2n))$ bit operations (including RAM addressing). By~\cite[Lemma~6 and Appendix~F.2]{ZhouWangWang2026}, all intermediate and output dyadic exponents fit in $O(\log_2(2n))$ bits, so $b_{\mathrm{w}}$-bit dyadic operations and directed logarithms run in $O((b_{\mathrm{w}} + \log_2(2n))\operatorname{polylog}(2n b_{\mathrm{w}}))$ and $O(b_{\mathrm{w}}\operatorname{polylog}(2n b_{\mathrm{w}}))$ bit operations, respectively.

For concreteness, we instantiate Theorem~7's multiplication primitive with Strassen's algorithm ($\wmm = \log_2 7$): at accuracy $2^{-b_{\mathrm{w}}}$ on nonzero dyadic matrices $A_1, A_2$, pick minimal power-of-two scales $s_i \ge n\|A_i\|_{\max}$ and $g = \lceil 4\log_2(2n)\rceil + 4$ guard bits, align entries to spacing $s_i 2^{-b_{\mathrm{w}}-g}$, multiply by exact recursive Strassen in $O(n^{\wmm}(b_{\mathrm{w}} + \log_2(2n))\operatorname{polylog}(2n b_{\mathrm{w}}))$ bit operations, and round once to spacing $s_1 s_2 2^{-b_{\mathrm{w}}-g}$. This incurs error at most $(4n^2 + n^3) 2^{-b_{\mathrm{w}}-g} < 2^{-b_{\mathrm{w}}}$ times $\|A_1\|_{\max}\|A_2\|_{\max}$ in $\|\cdot\|_{\max}$, and $(3n^2 + 2n^3) 2^{-b_{\mathrm{w}}-g} < 2^{-b_{\mathrm{w}}}$ times $\|A_1\|_2\|A_2\|_2$ in spectral norm. Column-equilibrated QR and two-sided residual inversion via~\cite{DemmelDumitriuHoltzKleinberg2007,DemmelDumitriuHoltz2007} satisfy parts~(2)--(3) of Theorem~7: for part~(3) at target accuracy $0 < \varepsilon_{\mathrm{inv}} \le 1/2$ and condition bound $K_2 \ge \kappa_2(X)$, working precision $b_{\mathrm{w}} \ge \lceil\log_2(\mu_{\mathrm{inv}}(n, K_2)/\varepsilon_{\mathrm{inv}})\rceil$ with $\log_2\mu_{\mathrm{inv}}(n, K_2) = O(\log^2(2n) + \log(2n)\log(2 + K_2))$ controls both residuals via $\|X\|_2\|Y - X^{-1}\|_2$ and is already charged in~\cite[Theorem~7, Appendix~D, and eq.~(3.27)]{ZhouWangWang2026}. Inside \texttt{Root}, all scale-dependent grids and tie rules of~\cite{ZhouWangWang2026} are retained intact.

Calling \texttt{Root} at $\delta = \varepsilon_{\mathrm{out}} = 1/8$ establishes~\eqref{eq:olr-contract} by~\cite[Theorems~2 and~6]{ZhouWangWang2026} (Table~\ref{tab:zww-contract}). To bound explicit output conversion, set $D_r = \diag(r_1, \dots, r_n)$ and $D_c = \diag(\|B_i\|_2^{-1})$ (so $\|D_c\|_2 \le 1$). Comparing diagonal entries of $RD$ and $(RD)^{-1}$ against their spectral norms gives $\|R D_r^{-1}\|_2 \le \kcol(C)$ and $\|C_i\|_2 \le \kcol(C) r_i \le \kcol(C) 2^{c_{\mathrm{LR}} n}\|B\|_2 = 2^{O(H_{\mathrm{in}})}$. Likewise, $\|D_c^{-1} D\|_2 = \max_i D_{ii}\|B_i\|_2 \le \|BD\|_2$ and $(B D_c)^{-1} = (D_c^{-1} D)(BD)^{-1}$ yield $\|B^{-1}\|_2 \le \|(B D_c)^{-1}\|_2 \le \kcol(B) = 2^{O(H_{\mathrm{in}})}$. Hence $\|U\|_2 = \|B^{-1} C\|_2 \le 2^{O(H_{\mathrm{in}})}$, and since \texttt{Root}'s peak working precision satisfies $p_{\max} = O(H_{\mathrm{in}}\operatorname{polylog}(2n))$~\cite[Appendix~D]{ZhouWangWang2026}, expanding dyadic $U$ to explicit $O(H_{\mathrm{in}})$-bit integers costs $O(n^2(H_{\mathrm{in}} + p_{\max})\operatorname{polylog}(2n)) = n^{3+o(1)}$ bit operations. Together with~\cite[eq.~(3.27)]{ZhouWangWang2026}, total bit complexity is at most $n^{\wmm+1+o(1)} = o(n^4)$ (for any $\wmm < 3$; in particular $3 - \log_2 7 > 0.19$), realizing Definition~\ref{def:olr} and yielding Corollary~\ref{cor:zww} via Theorem~\ref{thm:soft-cubic}.
\end{proof}

\begingroup
\raggedright
\bibliographystyle{plainnat}
\bibliography{references}
\endgroup
\end{document}